\documentclass[11pt]{article}
\makeatletter
\RequirePackage{iftex}
\ifPDFTeX
  \RequirePackage[utf8]{inputenc}
  \InputIfFileExists{glyphtounicode-cmex.tex}{}{}
\fi
\RequirePackage[T1]{fontenc}
\RequirePackage[letterpaper,margin=1in]{geometry}
\RequirePackage{charter}
\RequirePackage[square,comma,sort&compress]{natbib}
\RequirePackage{tabularx,url,booktabs,amsfonts}
\ifXeTeX
  \RequirePackage[protrusion=true,expansion=false]{microtype}
\else
  \ifPDFTeX
    \ifnum\pdfoutput>0
      \PassOptionsToPackage{expansion=true}{microtype}
    \else
      \PassOptionsToPackage{expansion=false}{microtype}
    \fi
  \else
    \PassOptionsToPackage{expansion=true}{microtype}
  \fi
  \RequirePackage[protrusion=true,tracking=true]{microtype}
\fi
\RequirePackage{nicefrac,xspace,bm,amsmath,amsthm,amssymb,mathtools}
\RequirePackage{tikz}
\usetikzlibrary{calc,decorations.pathreplacing}
\RequirePackage{xparse,enumitem,xcolor,aliascnt,hyperref}
\RequirePackage[capitalize,nameinlink,noabbrev]{cleveref}

\definecolor{darkblue}{rgb}{0.0,0.0,0.45}
\hypersetup{colorlinks=true,linkcolor=darkblue,citecolor=darkblue,urlcolor=darkblue}

\numberwithin{equation}{section}
\AddToHook{cmd/appendix/after}{\crefalias{section}{appendix}}
\theoremstyle{plain}
\newtheorem{theorem}{Theorem}[section]
\newcommand{\pp@alias}[3]{%
  \newaliascnt{#1}{theorem}%
  \newtheorem{#1}[#1]{#2}%
  \aliascntresetthe{#1}%
  \AtBeginDocument{\crefname{#1}{#2}{#3}\Crefname{#1}{#2}{#3}}}
\AtBeginDocument{\crefname{theorem}{Theorem}{Theorems}\Crefname{theorem}{Theorem}{Theorems}}
\pp@alias{lemma}{Lemma}{Lemmas}
\pp@alias{proposition}{Proposition}{Propositions}
\pp@alias{corollary}{Corollary}{Corollaries}
\newcommand{\restatedname}{}
\newtheorem*{restatedthm}{\restatedname}
\newenvironment{restated}[1]{\renewcommand{\restatedname}{\Cref*{#1}}\restatedthm}{\endrestatedthm}
\theoremstyle{definition}
\pp@alias{definition}{Definition}{Definitions}
\pp@alias{remark}{Remark}{Remarks}
\pp@alias{example}{Example}{Examples}

\DeclareRobustCommand{\leanverified}{\mbox{\normalfont\footnotesize\hyperref[sec:verification]{[\textsc{Lean}]}}}
\DeclareRobustCommand{\leanverifiedfor}[1]{\mbox{\normalfont\footnotesize\hyperref[sec:verification]{[\textsc{Lean}, #1]}}}
\providecommand{\doi}[1]{doi: \begingroup\urlstyle{rm}\hypersetup{urlcolor=black}%
  \href{https://doi.org/#1}{\nolinkurl{#1}}\endgroup}
\makeatother
\hypersetup{pdfauthor={Nico Pelleriti and Sebastian Pokutta}}
\author{Nico Pelleriti\\
Zuse Institute Berlin, Germany and\\
Institute of Mathematics, Technische Universit\"at Berlin\\
\texttt{pelleriti@zib.de}\\
\and
Sebastian Pokutta\\
Zuse Institute Berlin, Germany and\\
Institute of Mathematics, Technische Universit\"at Berlin\\
\texttt{pokutta@zib.de}}
\date{December 21, 2026}

\newcommand{\R}{\mathbb R}
\newcommand{\F}{\mathbb F}
\newcommand{\E}{\mathbb E}
\newcommand{\ind}{\mathbf 1}
\newcommand{\eps}{\varepsilon}
\newcommand{\OPT}{\operatorname{OPT}}
\newcommand{\wt}{\operatorname{wt}}
\newcommand{\tr}{\operatorname{tr}}
\newcommand{\rankp}{\operatorname{rank}_{+}}
\newcommand{\psdr}{\operatorname{rank}_{\rm psd}}
\newcommand{\xc}{\operatorname{xc}}
\newcommand{\ham}{d_{\rm H}}
\newcommand{\ip}[2]{\langle #1,#2\rangle}
\newcommand{\nm}[1]{\lVert #1\rVert}
\newcommand{\trans}{^{\mathsf T}}
\newcommand{\op}{\mathrm{op}}
\newcommand{\frob}{\mathrm F}
\newcommand{\psd}{\mathbb S_+}
\newcommand{\heat}{\mathcal T}
\newcommand{\sq}[1]{[#1]}
\newcommand{\id}{\mathrm{Id}}
\newcommand{\code}[1]{\texttt{#1}}
\allowdisplaybreaks[1]
 \hypersetup{pdftitle={Exponential lower bounds for linear and semidefinite formulations and their approximations via bounded independence}}
\newcommand{\stab}{\operatorname{STAB}}
\newcommand{\fc}{\operatorname{fc}}
\newcommand{\xcS}{\operatorname{xc}_{\mathrm{SDP}}}
\newcommand{\bases}{\mathcal B}
\newcommand{\indep}{\mathcal I}
\newcommand{\budget}{\mathcal L}
\newcommand{\osc}{\operatorname{osc}}
\newcommand{\val}{\operatorname{val}}
\newcommand{\rankLP}{\operatorname{rank}_{\rm LP}}
\newcommand{\rankSDP}{\operatorname{rank}_{\rm SDP}}
\theoremstyle{plain}
\newtheorem{mainthm}{Main Theorem}
\crefname{mainthm}{Main Theorem}{Main Theorems}
\Crefname{mainthm}{Main Theorem}{Main Theorems}
\title{Exponential lower bounds for linear and semidefinite\\formulations and their approximations\\via bounded independence}
\begin{document}
\maketitle
\begin{abstract}
A linear or semidefinite formulation of an optimization problem represents every feasible solution by one fixed point of a convex set and every instance by an affine function that takes the exact objective value at these points. We give a new lower bounding technique for the size of such formulations, exact or approximate. It bounds the nonnegative and the positive semidefinite rank of slack matrices simultaneously and rests on a local-versus-global phenomenon. We encode the instances and a subset of selected solutions by strings that look uniformly random on every small set of coordinates. Nevertheless, the slack of each selected solution, a low-degree polynomial in the instance's string, is negative at the solution's own string, even under small noise, and small factorizations cannot reproduce such a global feature from local information. Instances of Max-E3-LIN-2 with one fixed sparse system matrix and varying right-hand sides provide such encodings.

As applications we obtain size bounds $\exp(\Omega(N))$ for linear and semidefinite formulations of: symmetric $(1,2)$-TSP within factor $1.0088$, and graphic TSP within $1.00588$ on subcubic and $1.00353$ on cubic graphs; maximum-weight stable set within any fixed factor on one bounded-degree graph per order, with $0/1$ weights; and Max-E3-LIN-2 below factor $2$ and Max-3-SAT below $8/7$ with one fixed system matrix per size. At factor one the stable-set result proves the Sparse Graph Conjecture of Braun, Fiorini and Pokutta. It gives, to our knowledge, the first explicit $0/1$-polytopes whose linear and semidefinite extension complexities are exponential in the dimension: stable-set polytopes of bounded-degree graphs and knapsack polytopes. We also construct matroids with polynomial-time independence oracles whose formulations within any fixed factor below two have size $\exp(\Omega(N/((\log N)^{5/2}(\log\log N)^3)))$.
\end{abstract}

\section{Introduction}\label{sec:intro}
In many combinatorial optimization problems the feasible solutions are fixed and only the objective varies. For the traveling salesman problem on $N$ cities the solutions are the cyclic orders of the cities and an instance is a metric. For maximum-weight stable set in a fixed graph the solutions are the stable sets and an instance is a weight vector. How large must a single linear or semidefinite program be if it is to certify good bounds for \emph{every} instance at once?

A \emph{linear programming (LP) formulation} fixes one polyhedron $P$, one point $p_w\in P$ for every feasible solution $w$, and for every instance $f$ an affine function $L_f$ such that
\begin{equation}\label{eq:formulation}
 L_f(p_w)=\val_f(w)\qquad\text{for all solutions $w$},
\end{equation}
where $\val_f(w)$ is the objective value of $w$ on $f$. What the formulation must certify is described by two real functions of the instance, a \emph{completeness guarantee} $C$ and a \emph{soundness guarantee} $S$ \citep*{BraunFioriniPokuttaSteurer2015,BraunPokuttaZink2019}. For a maximization problem we require $L_f(p)\le C(f)$ for all $p\in P$, but only for the \emph{sound} instances, those with $\OPT_f\le S(f)$; for minimization we require $L_f(p)\ge C(f)$ on the instances with $\OPT_f\ge S(f)$. The size of the formulation is the number of inequalities defining $P$. A \emph{semidefinite programming (SDP) formulation} replaces $P$ by the set of points at which an affine matrix-valued map is positive semidefinite, and its size is the order of that matrix. Equations are free, coefficients are real, and $L_f$ may depend on $f$ in any way. Several positive semidefinite blocks may be placed on a diagonal. All semidefinite programs in this paper are over real symmetric matrices, and we simply speak of semidefinite formulations.

Approximation factors are a special case. A formulation of a maximization problem within factor $\alpha\ge1$, that is, with $L_f\le\alpha\OPT_f$ on $P$ for all instances, has the guarantees $(C,S)$ whenever $C\ge\alpha S$, because $\alpha\OPT_f\le\alpha S(f)$ on sound instances. For minimization, $L_f\ge\OPT_f/\alpha$ gives the guarantees $(C,S)$ whenever $C\le S/\alpha$. A lower bound for one pair $(C,S)$ therefore applies to all factors $\alpha\le C/S$, respectively $\alpha\le S/C$. The exact case $C=S=\OPT$, that is, factor one, is the traditional setting of exact optimization and of extended formulations. For constraint satisfaction problems we write $(c,s)$ for $C(f)=c|f|$ and $S(f)=s|f|$, where $|f|$ is the number of constraints of $f$: on every instance of which at most a fraction $s$ of the constraints can be satisfied, the formulation must certify that at most a fraction $c$ can.

This is the model of \citet*{BraunFioriniPokuttaSteurer2015} and \citet*{ChanLeeRaghavendraSteurer2016}, in the form of \citet*{BraunPokuttaZink2019}. The points $p_w$ do not depend on the instance, and the objective values at these points are exact; only the guarantee over all of $P$ is approximate. An extended formulation of a polytope gives a formulation with $C=S=\OPT$ for linear objectives, by choosing one preimage of each vertex. The questions here concern the size of such a program.

The starting point for lower bounds is the factorization theorem of \citet*{Yannakakis1991}, extended to semidefinite programs by \citet*{GouveiaParriloThomas2013} and to guarantees by \citet*{BraunPokuttaZink2019}. The \emph{slack matrix} has a row for every sound instance and a column for every solution, with entries $C(f)-\val_f(w)$ for maximization and $\val_f(w)-C(f)$ for minimization. It is well known that a formulation of size $q$ bounds the nonnegative rank of every submatrix of the slack matrix by $q+1$, and in the semidefinite case its positive semidefinite rank by $q+1$ (\cref{thm:factorization}). Recall that the nonnegative rank $\rankp M$ is the least number of nonnegative rank-one matrices summing to $M$, and the positive semidefinite rank $\psdr M$ is the least order $r$ of real positive semidefinite matrices $A_x,B_y$ with $M_{xy}=\tr(A_xB_y)$.

\subsection{The running example: shifted Hamming distances}\label{sec:running}
Our technique is best explained on one matrix, which we use as a running example; all our applications reduce to (a variant of) it.

\begin{example}\label{ex:hamming}
Let $X$ and $Y$ be finite sets, let $u_x\in\{-1,1\}^m$ for $x\in X$ and $v_y\in\{-1,1\}^m$ for $y\in Y$ be strings, and let $0<\eta\le1$. The \emph{shifted Hamming matrix} is
\begin{equation}\label{eq:shifted}
 M_{xy}=\frac{\ham(u_x,v_y)}{m}-\eta ,
\end{equation}
where the Hamming distance $\ham(u,v)$ is the number of coordinates in which $u$ and $v$ differ. We assume that all entries are nonnegative, that is, all distances are at least $\eta m$.
\end{example}

Without the shift, at $\eta=0$, the matrix has nonnegative rank at most $2m$: in each coordinate $u_x$ and $v_y$ can disagree in two ways, and each way contributes a nonnegative rank-one matrix. Its ordinary rank is at most $m+1$ for every $\eta$, since $\ham(u,v)=(m-\ip uv)/2$ is affine in $u$. Nevertheless, subtracting the constant $\eta$ can make both the nonnegative rank and the positive semidefinite rank exponential, and hence force exponential size on linear and on semidefinite formulations alike. If $\eta$ is smaller than every normalized distance, no entry is zero, so bounds that depend only on the pattern of zero entries give nothing.

The reason for the large ranks is visible in a single column. We fix $y$ and replace $u_x$ by a variable string $z$. The function $z\mapsto\ham(z,v_y)/m-\eta$ is a polynomial of degree one in $z$, and it takes the negative value $-\eta$ at $z=v_y$. So $v_y$ is not among the row strings, and column $y$ of $M$ is the restriction to the row strings of a polynomial that becomes negative at a point that the rows do not see. A small factorization cannot reproduce this, provided the row strings and the column strings look random on small sets of coordinates. \Cref{thm:intro-rank} below makes this precise; \cref{ex:hamming-poly} carries out the computation.

Shifted Hamming matrices are slack matrices of linear equations over $\F_2$. If $u_x$ is the right-hand side of a system of equations with system matrix $A$ and $v_y=Ay$ is the left-hand side evaluated at an assignment $y$, then $\ham(u_x,v_y)$ is the number of equations that $y$ violates (\cref{sec:intro-base}). Our base instance has exactly this form, and the applications in the appendices use variants of it.

\subsection{A rank lower bound from bounded independence}\label{sec:intro-main}
To formulate the condition on the strings, we choose $x\in X$ and $y\in Y$ independently and uniformly at random. Maps $\phi:X\to\{-1,1\}^m$ and $\psi:Y\to\{-1,1\}^m$, the \emph{row encoding} and the \emph{column encoding}, turn $x$ and $y$ into random strings, the \emph{row strings} $\phi(x)$ and the \emph{column strings} $\psi(y)$. The encodings need not be injective, so a string may occur with any multiplicity. A random string is \emph{$t$-wise uniform} if its restriction to every set of at most $t$ coordinates is uniformly distributed. In the following, we refer to $t$-wise uniformity as \emph{bounded independence}. For example, a uniformly chosen string of length three with an even number of entries $-1$ is pairwise uniform but not uniform. We view functions on $\{-1,1\}^m$ as multilinear polynomials (\cref{sec:cube}). For $0<\rho<1$ the \emph{noise operator} $T_\rho$ maps a function $F$ to the function whose value at $z$ is the expectation of $F$ at the string obtained from $z$ by flipping each coordinate independently with probability $(1-\rho)/2$. Applying $T_\rho$ and then $T_{\rho'}$ gives $T_{\rho\rho'}$. The theorem uses $T_{\rho^2}=T_\rho T_\rho$: in its proof, noise $T_\rho$ is applied once to the row factors and once to the column factors of a factorization.

\begin{mainthm}[Rank lower bound; full details in \cref{thm:signed}]\label{thm:intro-rank}
There are absolute constants $c_1,c_2>0$ with the following property. Let the row strings $\phi(x)$ and the column strings $\psi(y)$ both be $2d$-wise uniform, where $d\ge1$. Let $M$ be the matrix with entries $M_{xy}=F_y(\phi(x))\in[0,1]$, where each $F_y$ is a polynomial on $\{-1,1\}^m$ of degree at most $d$. If $\E_y(T_{\rho^2}F_y)(\psi(y))\le-\delta$ for some $0<\rho<1$ and $\delta>0$, then
\[
 \delta\exp\{c_1d(1-\rho)^{3/2}\}\le c_2\min\{\rankp M,\ (\psdr M)^2\}.
\]
\end{mainthm}
We prove the theorem in \cref{sec:test}. The first matrix to which we apply it is the shifted Hamming matrix of \cref{ex:hamming}, for strings $u_x$ and $v_y$ with bounded independence; the next example checks the remaining hypotheses.

\begin{example}\label{ex:hamming-poly}
In \cref{ex:hamming} we put $F_y(z)=\tfrac12-\eta-\ip z{v_y}/(2m)$. This is the normalized shifted Hamming distance from $v_y$, written as a polynomial of degree one, so $F_y(u_x)=M_{xy}$. The noise operator $T_{\rho^2}$ multiplies the linear part by $\rho^2$, and $\ip{v_y}{v_y}=m$, so
\[
 (T_{\rho^2}F_y)(v_y)=\tfrac12-\eta-\tfrac{\rho^2}{2}.
\]
For $\rho=1-\eta/2$ this equals $-\eta/2-\eta^2/8\le-\eta/2$, for every column. If the strings $u_x$ and $v_y$ are $2d$-wise uniform, \cref{thm:intro-rank} applies with $\delta=\eta/2$ and $1-\rho=\eta/2$, and gives
\[
 \eta\exp(c_1d\,\eta^{3/2})\le c_2\min\{\rankp M,\ (\psdr M)^2\}
\]
with new absolute constants (\cref{cor:distance}). The polynomials have degree one; in particular, the large parameter $d$ comes from the independence of the two families of strings, not from the degree needed to express the polynomials.
\end{example}

\begin{remark}\label{rem:hypotheses}
Column $y$ of $M$ is the restriction of $F_y$ to the row strings, a vector indexed by $x$. Outside the row strings $F_y$ may take any values, and it may depend on $y$ in any way; the degree bound concerns only the variable $z$. The negative value is required at the column's own string $\psi(y)$, which need not be a row string, after noise, and only on average over $y$. The constants are absolute, so for fixed $\rho$ and $\delta$ the theorem gives $\exp(\Omega(d))$ for both ranks; the sources in \cref{sec:xor} have $d$ linear in $m$. Bounded independence alone does not suffice: at $\eta=0$ the noisy value in \cref{ex:hamming-poly} is $(1-\rho^2)/2>0$, and indeed the matrix then has nonnegative rank at most $2m$.
\end{remark}

In applications the three hypotheses of \cref{thm:intro-rank} differ in difficulty. The polynomials $F_y$ are typically sums of $k$-juntas for a constant $k$, which is easy to arrange, and the negative noisy value usually comes from the shift, as in \cref{ex:hamming-poly}, and is also easy to check. The crucial part is the bounded independence: both the row strings and the column strings must be $2d$-wise uniform, with $d$ as large as possible, and at the same time they must fit the problem. Constructing such encodings is where the work lies.

For LP and SDP formulations the slack matrix has a column for every solution, and the slack of an arbitrary solution may depend on the instance in a complicated way. \Cref{thm:chosen} needs the hypothesis of \cref{thm:intro-rank} only for one selected solution per column string; the remaining solutions are unrestricted. In other words, we bound the ranks of a submatrix of the slack matrix: its rows are sound instances, one for every row string, and its columns are solutions, one selected solution for every column string. It suffices that the slack of each selected solution is a sum of \emph{$k$-juntas}, functions that depend on at most $k$ coordinates of the instance's string. This is what allows us to treat problems that are not constraint satisfaction problems: a tour, a stable set or a basis of a matroid can be chosen with the column string in mind, while its value on the other instances is evaluated unchanged.

\subsection{A hard base instance: Max-E3-LIN-2 with a fixed system matrix}\label{sec:intro-base}
\Cref{thm:intro-rank} needs encodings with bounded independence. We call their constructions \emph{sources}: they provide the bounded independence from which the hardness arises. The simplest source is a sparse linear map over $\F_2$: if no nonempty set of at most $2d$ rows of a binary matrix $A$ sums to zero, then $Ay$ is $2d$-wise uniform for uniform $y$, and so is every translate $b+Ay$ (\cref{lem:linear-maps}). \Cref{sec:xor} collects the sources we use: random and explicit sparse matrices, and polynomial interpolation over finite fields.

Applying \cref{thm:intro-rank} to the first source gives our hard base instance, a family of instances of Max-E3-LIN-2. Let $A$ be a binary matrix with $m$ rows, $3n$ columns and exactly three ones in every row. Row $j$ is the left-hand side of an equation $y_i+y_{i'}+y_{i''}=b_j$ over $\F_2$ in exactly three variables. An instance of Max-E3-LIN-2 with system matrix $A$ is a right-hand side $b\in\F_2^m$, and an assignment $y$ violates $\wt(b+Ay)=\ham(b,Ay)$ of the equations. We keep $A$ fixed and let only $b$ vary. If $b$ ranges over a translate of the image of $A$ that is far from the image itself, the slack matrix for certifying many violated equations is the shifted Hamming matrix of \cref{ex:hamming}, with $u_x=b_x$ and $v_y=Ay$, and \cref{thm:intro-rank} applies.

\begin{mainthm}[Max-E3-LIN-2 with a fixed system matrix; full details in \cref{thm:seed,cor:linked}]\label{thm:intro-xor}
For every $0<\Delta<1/2$ there are $L$ and, for every sufficiently large $n$, a binary matrix $A$ with $m=Ln$ distinct rows and $3n$ columns, with exactly three ones in every row and $L$ ones in every column, with the following property. Some right-hand side $b$ is violated by every assignment in more than $\Delta m$ equations. For every fixed $0<\eta\le\Delta$, every linear or semidefinite formulation of the minimum number of violated equations that certifies the lower bound $\eta m$ on all right-hand sides $b+Ax$, that is, with the guarantees $(C,S)=(\eta m,\Delta m)$ on these instances, has size $\exp(\Omega(m))$.
\end{mainthm}
The full version is \cref{thm:seed}, which also gives the dependence on $\eta$ and allows $\eta\to0$; we prove it in \cref{sec:base}. In the language of constraint satisfaction, every instance $b+Ax$ has at most a fraction $1-\Delta$ of satisfiable equations, while certifying that at most a fraction $1-\eta$ can be satisfied requires exponential size. For $\Delta=\frac12-\eps$ and $\eta=\eps$ this is the extended formulation counterpart of the optimal inapproximability theorem of \citet*{Hastad2001} for Max-E3-LIN-2: it is NP-hard to distinguish instances in which a fraction $1-\eps$ of the equations can be satisfied from instances in which at most a fraction $\frac12+\eps$ can. Our statement is unconditional, but it concerns the size of formulations rather than all algorithms, and it holds for instances with one fixed system matrix. The analogous statement for the sum-of-squares hierarchy, for random instances, is due to \citet*{Grigoriev2001} and \citet*{Schoenebeck2008}; the earlier bounds for LP and SDP formulations are discussed in \cref{sec:earlier}.

\subsection{Applications}\label{sec:intro-applications}
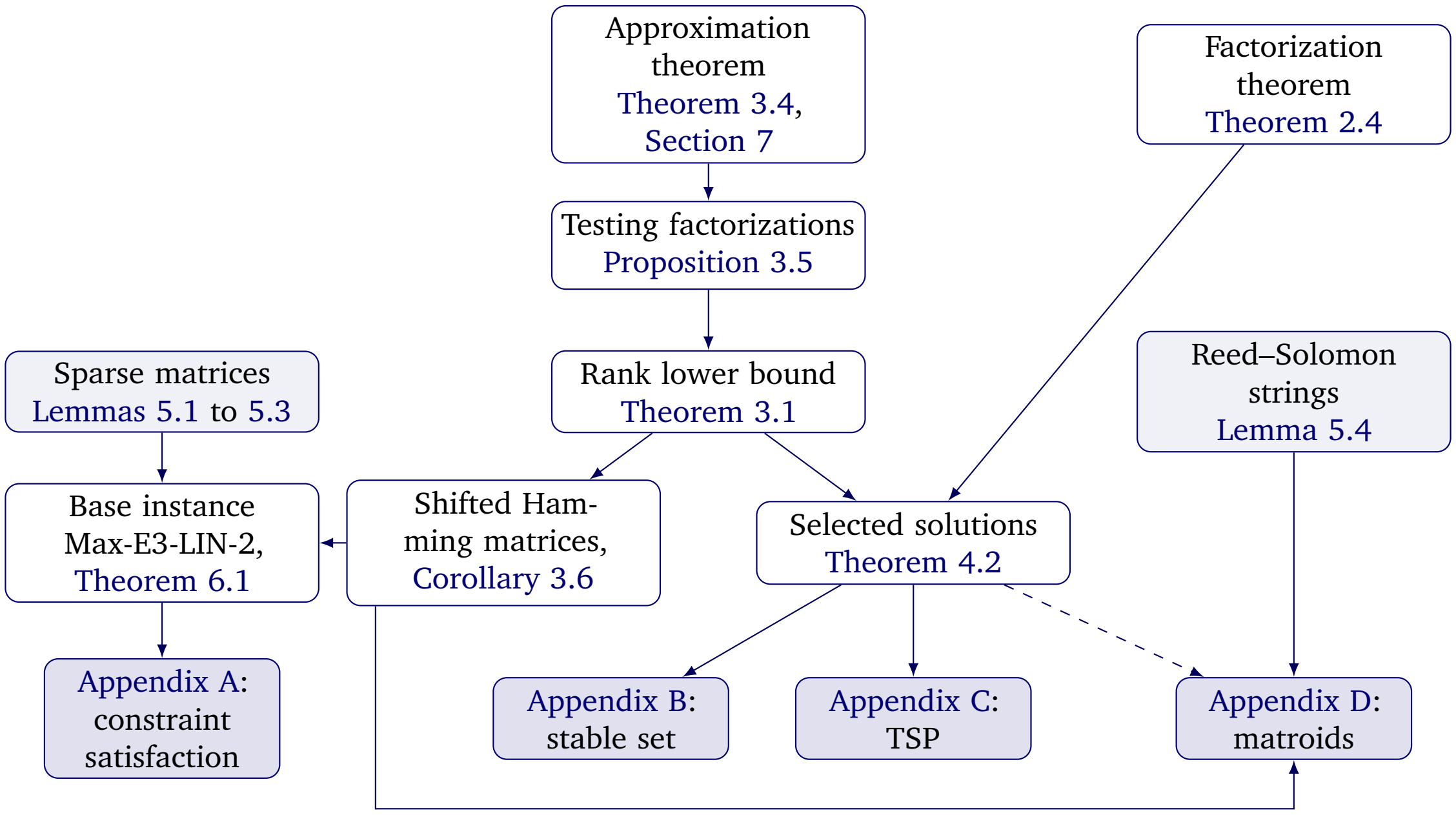
\begin{figure}[t]
\centering
\begin{tikzpicture}[
  box/.style={draw=darkblue,rounded corners,align=center,font=\footnotesize,inner sep=3pt,minimum height=8mm,text width=30mm},
  src/.style={box,fill=darkblue!6},
  app/.style={box,fill=darkblue!12,text width=22mm},
  arr/.style={-latex,darkblue!80!black}]
\node[box] (approx) at (-1.0,0.2) {Approximation theorem\\\Cref{thm:positive}, \cref{sec:noise}};
\node[box] (test) at (-1.0,-1.45) {Testing factorizations\\\Cref{prop:test}};
\node[box] (rank) at (-1.0,-2.95) {Rank lower bound\\\Cref{thm:signed}};
\node[box] (ham) at (-3.1,-4.5) {Shifted Hamming matrices, \cref{cor:distance}};
\node[box] (chosen) at (1.1,-4.5) {Selected solutions\\\Cref{thm:chosen}};
\node[box] (fact) at (5.0,0.2) {Factorization theorem\\\Cref{thm:factorization}};
\node[src] (reg) at (-6.6,-2.95) {Sparse matrices\\\Cref{lem:linear-maps,lem:regular,lem:explicit}};
\node[src] (rs) at (5.0,-2.95) {Reed--Solomon strings\\\Cref{lem:rs}};
\node[box] (base) at (-6.6,-4.5) {Base instance\\Max-E3-LIN-2,\\\cref{thm:seed}};
\node[app] (A) at (-6.6,-6.3) {\Cref{app:csp}:\\constraint satisfaction};
\node[app] (B) at (-2.0,-6.3) {\Cref{app:stable}:\\stable set};
\node[app] (C) at (1.1,-6.3) {\Cref{app:tsp}:\\TSP};
\node[app] (D) at (5.0,-6.3) {\Cref{app:matroids}:\\matroids};
\draw[arr] (approx)--(test);
\draw[arr] (test)--(rank);
\draw[arr] (rank)--(ham);
\draw[arr] (rank)--(chosen);
\draw[arr] (fact)--(chosen);
\draw[arr] (reg)--(base);
\draw[arr] (ham)--(base);
\draw[arr] (base)--(A);
\draw[arr] (chosen)--(B);
\draw[arr] (chosen)--(C);
\draw[arr,dashed] (chosen)--(D);
\draw[arr] ([xshift=3mm]ham.south west) |- ([yshift=-5mm]D.south) -- (D.south);
\draw[arr] (rs)--(D);
\end{tikzpicture}
\caption{How the results depend on each other. The rank lower bound (center) needs encodings with bounded independence from a source (left and right). Applied to sparse matrices through \cref{cor:distance}, it gives the base instance, of which \cref{app:csp} is a direct consequence. \Cref{app:stable,app:tsp} use the form of the rank lower bound with selected solutions (\cref{thm:chosen}), with the sources listed in \cref{tab:applications}; \cref{app:matroids} uses \cref{cor:distance} directly or, alternatively, \cref{thm:chosen} (dashed). The factorization theorem connects ranks with formulations throughout.}
\label{fig:dependencies}
\end{figure}

Every application follows the same pattern, which \cref{sec:chosen} makes precise. We encode instances by row strings and selected solutions by column strings taken from one of the sources. We show that every solution has a large objective value on the instances given by the row strings, so that these instances are sound for the guarantees we test. And we choose, for every column string, one solution with a small objective value on its own instance whose slack on all instances is a sum of $k$-juntas of the instance's string, for a constant $k$. \Cref{tab:applications} lists these ingredients, and \cref{fig:dependencies} shows how the results depend on each other.

The constraint satisfaction problems of \cref{app:csp} are a direct application of the base instance: their slack matrices are positive multiples of the shifted Hamming matrix of the base instance, and no further work is needed. The other applications choose different solutions and use \cref{thm:chosen} with other polynomials: for stable set the polynomial counts blocks of equations on which the row string agrees with the column string; for TSP it is the cost of a selected tour on the metric given by the row string; for matroids it is an average distance between symbols of two codewords, written in bits. In each case the row and column strings come from a source in \cref{sec:xor}, which gives the bounded independence, and the slack is a sum of $k$-juntas, which keeps the noisy value at the column's own string negative.

\begin{table}[t]
\centering\small
\begin{tabularx}{\linewidth}{@{}>{\raggedright\arraybackslash}p{0.17\linewidth}>{\raggedright\arraybackslash}p{0.21\linewidth}>{\raggedright\arraybackslash}X>{\raggedright\arraybackslash}p{0.1\linewidth}>{\raggedright\arraybackslash}p{0.12\linewidth}@{}}
\toprule
Application & Row and column strings & Normalized slack $F_y(z)$ of the selected solution & Juntas & Uses\\\midrule
\Cref{app:csp}: Max-E3-LIN-2, Max-3-SAT, stable set and vertex cover & $\ind_D+Ax$ and $Ay$ (\cref{lem:regular}) & $\ham(z,Ay)/m-\eta$, the running example & $k=1$ & \cref{thm:seed}\\\addlinespace[5pt]
\Cref{app:stable}: stable set at every factor & $u+Ax$ and $Ay$, blocks of $k$ equations (\cref{lem:regular,lem:explicit}) & $\frac12-\frac1b\#\{\text{blocks $J$ with }z_J=(Ay)_J\}$ & block size $k$ & \cref{thm:chosen}\\\addlinespace[5pt]
\Cref{app:tsp}: metric and graphic TSP & $b_0+Ax$ and $Ay$, layered (\cref{tsp-lem:host}) & cost of the selected tour on the metric $D_z$, shifted and scaled & constant & \cref{thm:chosen}\\\addlinespace[5pt]
\Cref{app:matroids}: matroids & serialized Reed--Solomon codewords (\cref{lem:rs}) & average inner-code distance of the symbols, minus $\eta$ & $h$ bits & \cref{cor:distance} or \cref{thm:chosen}\\
\bottomrule
\end{tabularx}
\caption{The ingredients of the applications: the encodings, the source of their bounded independence, the polynomial $F_y$ to which \cref{thm:signed} is applied, the size of the juntas in its decomposition, and the result used.}
\label{tab:applications}
\end{table}

For constraint satisfaction problems (\cref{app:csp}), the base instance of \cref{thm:intro-xor} gives direct lower bounds with one fixed system matrix.

\begin{mainthm}[Constraint satisfaction; follows from \cref{thm:seed,thm:factorization}, proof in \cref{app:csp}]\label{thm:intro-csp}
Fix the guarantees and factors of the four parts, each in the stated range. Then there are $\kappa,L>0$ and, for all sufficiently large $n$, one system matrix $A$ with $Ln$ equations on $3n$ variables as in \cref{thm:intro-xor} such that the following problems require linear and semidefinite formulations of size at least $\exp(\kappa n)$.
\begin{enumerate}[label=\textnormal{(\roman*)},leftmargin=*]
\item Max-E3-LIN-2 with system matrix $A$, the right-hand sides varying, with guarantees $(c,s)$, where $\frac12<s\le c<1$; hence at a factor $1\le\alpha<2$.
\item Max-3-SAT with zero-one weights on the $8Ln$ clauses that can be written on the scopes of the equations, each with exactly three literals, with guarantees $(c,s)$, where $\frac78<s\le c<1$; hence at a factor $1\le\alpha<8/7$.
\item Maximum-weight stable set with zero-one weights on the conflict graph of the system, a fixed graph on $8Ln$ vertices of maximum degree at most $8+24L$, at a factor $1\le\alpha<2$.
\item Minimum-weight vertex cover with zero-one weights on the same graph, at a factor $1\le\alpha<7/6$.
\end{enumerate}
\end{mainthm}
\Cref{app:csp} also gives the guarantees $(C,S)$ behind parts (iii) and~(iv). All four slack matrices are positive multiples of the shifted Hamming matrix of the base instance.

For stable set and knapsack (\cref{app:stable}), grouping a constant number of equations into blocks makes the agreement of whole blocks rare. This gives every fixed factor.

\begin{mainthm}[Stable set; full details in \cref{st:main,st:exact}]\label{thm:intro-stable}
For every fixed $\alpha\ge1$ there are $c>0$ and $D$ such that for every sufficiently large $N$ some graph on $N$ vertices of maximum degree at most $D$ requires linear and semidefinite formulations of size at least $\exp(cN)$ for maximum-weight stable set within factor $\alpha$, even with zero-one weights. The graphs can be constructed deterministically in polynomial time. At $\alpha=1$ this proves the Sparse Graph Conjecture of \citet*[Conjecture~5.1]{BraunFioriniPokutta2016}, and it gives explicit knapsack polytopes with $m$ items whose linear and semidefinite extension complexities are $\exp(\Omega(m))$.
\end{mainthm}
In particular, the stable-set polytopes of these graphs are explicit $0/1$-polytopes of dimension $N$ whose linear and semidefinite extension complexities are $\exp(\Omega(N))$; so are the knapsack polytopes, of dimension $m$. Most $0/1$-polytopes have this property, by counting \citep*{Rothvoss2013,BrietDadushPokutta2015}, but to our knowledge no explicit example was known.

For metric and graphic TSP (\cref{app:tsp}) we obtain the following bounds; to our knowledge, they are the first lower bounds for approximate linear or semidefinite formulations of TSP.
\begin{mainthm}[Metric and graphic TSP; full details in \cref{tsp-thm:tsp}]\label{thm:intro-tsp}
There is $c>0$ such that for every sufficiently large $N$, every linear or semidefinite formulation of size less than $\exp(cN)$ fails to approximate the following versions of TSP on $N$ cities within the stated factors: symmetric $(1,2)$-metrics in which every city has at most four neighbors at distance one, factor $1.0088$; shortest-path metrics of connected graphs of maximum degree three, factor $1.00588$; and of connected cubic graphs, factor $1.00353$ for even $N$.
\end{mainthm}
The graphic bounds hold also for distances truncated at two. For each order the graphs may be required to be bridgeless subgraphs of one fixed graph of maximum degree four. These lower bounds complement the upper bounds given by the subtour elimination relaxation, which has an extended formulation of polynomial size by flows (\cref{tsp-sec:degree2}). Its integrality gap is at most $3/2-10^{-7}$ for metric TSP \citep*{GuptaSohrabiTuncel2026metric}, a bound that is formally verified in Lean~4, and at most $89/64$ on graphic instances \citep*{GuptaSohrabiTuncel2026graphic}. So linear formulations of polynomial size exist within these factors, whereas by \cref{thm:intro-tsp} no formulation of size $\exp(o(N))$ exists within $1.0088$ for metric TSP or within $1.00588$ for graphic TSP. On the algorithmic side, \citet*{BuhaiSteurerSvensson2026} recently obtained a polynomial-time $(4/3-\eps)$-approximation for graphic TSP, with a formal verification in Lean~4. Since the subtour elimination relaxation has integrality gap at least $4/3$ already on graphic instances, their analysis compares with an optimal tour.

For matroids (\cref{app:matroids}), recall that the greedy algorithm optimizes every linear objective over a matroid with one independence query per element. Nevertheless:
\begin{mainthm}[Explicit matroids; full details in \cref{mat-thm:explicit}]\label{thm:intro-matroids}
There are matroids $M_N$ on $N$ elements, for every sufficiently large $N$, constructible in deterministic polynomial time and with polynomial-time independence oracles, such that for every fixed $1\le\alpha<2$ every linear or semidefinite formulation of maximum-weight bases or independent sets within factor $\alpha$ has size
\[
 \exp\left(\Omega_\alpha\left(\frac{N}{(\log N)^{5/2}(\log\log N)^3}\right)\right).
\]
The same holds for minimum-cost bases at every fixed factor, and for exact extensions of the base and independence polytopes. At factor two a linear program with $2N+1$ inequalities suffices for maximum-weight bases and independent sets with nonnegative weights.
\end{mainthm}
These matroids use Reed--Solomon codes instead of sparse equations; uniformity on small sets comes from polynomial interpolation.

\subsection{Comparison with earlier work}\label{sec:earlier}
\Cref{tab:comparison} compares our bounds with the strongest earlier lower bounds that we are aware of. Our technique builds on a line of work on factorization ranks. The factorization approach is due to \citet*{Yannakakis1991} and \citet*{GouveiaParriloThomas2013}; our model, its factorization theorem and the reductions we use are those of \citet*{BraunPokuttaZink2019} and \citet*{BraunPokuttaRoy2018}. Exponential lower bounds for exact extended formulations of the correlation, cut and TSP polytopes were proved by \citet*{FioriniMassarPokuttaTiwaryWolf2015}, and for the perfect matching polytope by \citet*{Rothvoss2017} via a hyperplane separation bound. Our rank bound is also a hyperplane separation argument, and like the arguments just cited it uses the values of the entries and not only the pattern of zeros. For the matrices of \cref{eq:shifted} this is unavoidable, since they need not have any zero entries; \citet*{BraunFioriniPokuttaSteurer2015} proved the first strong nonnegative-rank bounds for such matrices, for shifts of unique disjointness, and \citet*{BraunPokutta2015} for shifted slack matrices of matching.

\begin{table}[htbp]
\centering\small
\begin{tabularx}{\linewidth}{@{}>{\raggedright\arraybackslash}p{0.2\linewidth}>{\raggedright\arraybackslash}p{0.15\linewidth}>{\raggedright\arraybackslash}X>{\raggedright\arraybackslash}p{0.205\linewidth}@{}}
\toprule
Problem & Guarantee & Strongest earlier lower bound & This paper\\\midrule
Max-E3-LIN-2 & $(1-\eps,\frac12+\eps)$ & SDP $\exp(\Omega(n/\log^2n))$ \citep*{KothariLin2026}; LP $2^{n^{\Omega(1)}}$ \citep*{KothariMekaRaghavendra2022}; scopes vary & $\exp(\Omega(n))$ with one fixed system matrix\\\addlinespace[5pt]
Max-3-SAT & $(1-\eps,\frac78+\eps)$ & as for Max-E3-LIN-2 \citep*{KothariLin2026,KothariMekaRaghavendra2022} & $\exp(\Omega(n))$ on fixed scopes\\\addlinespace[5pt]
Stable set, one graph, zero-one weights & every constant factor & LP $N^{\Omega(\log N/\log\log N)}$; no SDP of polynomial size \citep*{BazziFioriniPokuttaSvensson2019} & $\exp(\Omega(N))$, bounded degree, explicit\\\addlinespace[5pt]
Vertex cover, one graph & factor $<7/6$ & LP $N^{\Omega(\log N/\log\log N)}$ even at factor $2-\eps$ \citep*{BazziFioriniPokuttaSvensson2019} & $\exp(\Omega(N))$, bounded degree\\\addlinespace[5pt]
Stable-set polytope, bounded degree & exact & LP $2^{\Omega(N/\log N)}$ \citep*{GoosJainWatson2018}; SDP $2^{\Omega(N^{1/13})}$ for some graphs of unbounded degree \citep*{LeeRaghavendraSteurer2015} & $\exp(\Omega(N))$, explicit\\\addlinespace[5pt]
Knapsack polytope, $m$ items & exact & LP $2^{\Omega(m/\log m)}$ \citep*{GoosJainWatson2018,PokuttaVanVyve2013} & $\exp(\Omega(m))$, explicit\\\addlinespace[5pt]
Explicit $0/1$-polytopes in dimension $N$ & exact & LP $2^{\Omega(N/\log N)}$ \citep*{GoosJainWatson2018}; SDP $2^{\Omega(\sqrt N)}$ \citep*{OpenAI2026matching}; for random ones $2^{\Omega(N)}$ \citep*{Rothvoss2013,BrietDadushPokutta2015} & $\exp(\Omega(N))$, LP and SDP\\\addlinespace[5pt]
Symmetric $(1,2)$-TSP & factor $1.0088$ & none above factor one; exact: LP $2^{\Omega(N)}$ \citep*{Rothvoss2017} & $\exp(\Omega(N))$\\\addlinespace[5pt]
Graphic TSP, subcubic and cubic & factors $1.00588$ and $1.00353$ & none above factor one & $\exp(\Omega(N))$\\\addlinespace[5pt]
Matroids with a polynomial-time oracle & max.\ factor $<2$; min., every factor; exact & existence by counting, LP \citep*{Rothvoss2013}; no explicit family & explicit, $\exp(N/\log^{O(1)}N)$\\
\bottomrule
\end{tabularx}
\caption{Lower bounds on the size of formulations. A semidefinite lower bound implies the same linear one, since a linear program is a semidefinite program with diagonal blocks. Here $n$ is the number of variables and $N$ the number of vertices, cities or elements; guarantees $(c,s)$ are fractions of the constraints. All our bounds hold for linear and semidefinite formulations.}
\label{tab:comparison}
\end{table}

For positive semidefinite rank, \citet*{LeeRaghavendraSteurer2015} built the separating functional from a degree lower bound for the sum-of-squares hierarchy, a so-called pseudodensity, and approximated the positive semidefinite factors by low-degree sums of squares. \citet*{KothariLin2026} replaced the low-degree approximation by noise and obtained exponential bounds for constraint satisfaction problems. A preprint of \citet*{OpenAI2026matching} follows the same approach for the slack matrix of perfect matching with entries $|M\cap\delta(U)|-1$, shifted by a fixed positive constant smaller than one: a functional of the type introduced by \citet*{Grigoriev2001} for an inconsistent parity system on an expander, realized in matching by cells of vertices, gives positive semidefinite rank $2^{\Omega(n)}$ and hence exponential exact semidefinite lifts of the perfect matching polytope. The corresponding linear programming results for constraint satisfaction problems, which start from Sherali--Adams degree bounds, are due to \citet*{ChanLeeRaghavendraSteurer2016} and \citet*{KothariMekaRaghavendra2022}. In all these arguments a degree lower bound for a hierarchy is the input, and a small hard instance is embedded in all possible ways or realized by gadgets. Our test needs neither. The pseudodensity is replaced by the distribution of the column strings: the separating matrix is a noise kernel truncated at degree $d$ and evaluated on two $2d$-wise uniform encodings, and the negative value is that of each column's own polynomial at its own string. This is what makes fixed instance structures and problems other than constraint satisfaction accessible. Our approximation theorem (\cref{thm:positive}) builds on the decomposition and correction of \citet*[Section~3.1 and Appendix~A, revision~3]{KothariLin2026}; we need explicit dependence on the noise as it tends to zero and obtain an exponent linear in $d$.

The shape of our test was inspired by the lower bound of \citet*{Pokutta2026symmetric} for symmetric extended formulations of the spanning tree polytope, which uses the orbit criterion of \citet*{BraunPokutta2012}, an algebraic form of the arguments of \citet*{Yannakakis1991} and \citet*{KaibelPashkovichTheis2012}. There, if a formulation that is symmetric under relabeling the vertices has few inequalities, then by a theorem on subgroups of small index the slack of each inequality is constant on the orbits of a large group of relabelings; a signed combination of spanning trees that has nonnegative total weight on every such orbit, but violates a triangle inequality, then rules the formulation out. We assume no symmetry. Bounded independence takes over the role of the small orbits: the separating matrix sees each factor only through its degree-$d$ projection, which by bounded independence behaves like a polynomial on the whole cube, and noise together with the approximation theorem replaces exact invariance. \Cref{rem:symmetric} compares the two arguments in detail.

Our near-cubic lower bound for the spanning tree polytope \citep*{PelleritiPokutta2026spanning} has the same structure, for nonnegative rank and without symmetry. After the factorization is fixed, one spanning tree is chosen at random. In its column, a signed combination of subtour rows that omit one or two vertices of a fixed subtree, averaged over the remaining vertices, has an exact surplus of one. The averages see a row factor only through its Fourier coefficients on the subtree, and a weighted level-$k$ inequality for nonnegative functions, a form of hypercontractivity of the noise operator, shows that every nonnegative term nearly satisfies the reverse inequality. The margin is one unit against slacks of order $n$, as for matching in \cref{rem:matching}. The choice of the tree after the factorization, with a union bound over the terms, takes the place of a fixed separating matrix, and the bound is polynomial. \citet*{BrownCohenRaghavendra2020} obtain linear programming lower bounds directly from a planted distribution, for refuting random constraint satisfaction problems. For two-variable constraints, short cycles create short dependencies, and indeed subexponential linear programs beat a random assignment for Max-Cut \citep*{HopkinsSchrammTrevisan2020}.

For constraint satisfaction, \citet*{KothariLin2026} prove semidefinite lower bounds of order $\exp(\Omega(n/\log^2 n))$ at the thresholds of \cref{thm:intro-csp}(i) and~(ii), and more generally for every predicate that supports a pairwise uniform distribution, for instances whose scopes vary; an earlier revision of their report stated $\exp(\Omega(n))$. Our instances form a subfamily, with one fixed system matrix per size, so for Max-E3-LIN-2 and Max-3-SAT \cref{thm:intro-csp} also gives $\exp(\Omega(n))$ in their setting. A fixed system matrix matters for derived problems. The reduction of \citet*{FeigeGoldwasserLovaszSafraSzegedy1996} turns instances with arbitrary scopes into weights on one graph only if that graph contains the local assignments of all possible constraints, about $n^3$ vertices; with one fixed system matrix the graph has $8Ln$ vertices, and the exponent stays linear in the number of vertices.

For stable set, the first exponential bound for stable-set polytopes, $2^{\Omega(\sqrt N)}$ by \citet*{FioriniMassarPokuttaTiwaryWolf2015}, realizes the correlation polytope of $K_n$ as a projection of a face of the stable-set polytope of a graph with $N=\Theta(n^2)$ vertices built on all pairs of $[n]$; the quadratic blow-up causes the square root. In the terms of \citet*{BraunFioriniPokutta2016}, the correlation polytope is a uniform model, one formulation for all graphs on $n$ vertices with the graph encoded in the objective, whereas the stable-set polytope of a fixed graph, with all weights, is the non-uniform model. An exponent linear in $N$ in the non-uniform model requires the hardness to sit in one sparse graph. This is the Sparse Graph Conjecture of \citet*{BraunFioriniPokutta2016}, who observed that it would give truly exponential bounds, in the dimension, for the stable-set, knapsack and 3SAT polytopes. \citet*{GoosJainWatson2018} obtained $2^{\Omega(N/\log N)}$ on explicit bounded-degree graphs, also allowing dilation by $1+\eps/N$ \citep*{SchadeSinhaWeltge2026}, and conjectured a linear exponent for their family; before their work no explicit $0/1$-polytope was known whose extension complexity exceeds $2^{\Theta(\sqrt N)}$ in dimension $N$. At constant factors \citet*{BazziFioriniPokuttaSvensson2019} proved $N^{\Omega(\log N/\log\log N)}$ for linear programs and ruled out polynomial-size semidefinite programs.

For TSP, \citet*[Section~8(ii)]{BraunPokuttaZink2019} identified the difficulty that a tour constructed from an assignment may depend on the instance; we know of no earlier lower bound for approximate formulations of metric TSP. For matroids, exponential extension complexity of some matroid polytopes follows from counting \citep*{Rothvoss2013}, and explicit examples have been asked for by \citet*{Aprile2022} and \citet*{FerroniSchroeter2025}; the regular matroids admit small extended formulations \citep*{AprileFiorini2022,Aprile2026}. That a problem solvable in polynomial time can require exponential formulations is known from perfect matching, for exact linear formulations \citep*{Rothvoss2017}, for close approximations \citep*{BraunPokutta2015} and for exact semidefinite lifts \citep*{OpenAI2026matching}; for matroids the greedy algorithm solves the problem. \Cref{rem:matching} explains why our technique does not reach perfect matching.

\subsection{Organization and formal verification}
Results marked \leanverified{} are checked in Lean~4 with Mathlib as stated, with explicit values for the absolute constants; a badge with a qualifier names the variant that is checked, and results without a badge are proved on paper. All main theorems are checked in this sense, except for polynomial running times; in \cref{thm:intro-matroids} this includes the factor-two formulation, the correctness of the independence test and the correctness of the deterministic construction of the inner code. The formal proofs are collected in the Lemmata entry \code{bounded-independence-lower-bounds} \citep*{PelleritiPokutta2026lemmata}; \cref{sec:verification} lists the declarations and the few statements that are proved on paper only.

\Cref{sec:prelim} collects preliminaries: functions on the cube, bounded independence, noise, matrix-valued polynomials, factorization ranks, and the formulation model with its factorization theorem. \Cref{sec:test} proves the rank lower bound, assuming the approximation theorem, which we prove in \cref{sec:noise}. \Cref{sec:chosen} passes from ranks to formulations through selected solutions. \Cref{sec:xor} collects the sources of bounded independence, and \cref{sec:base} applies the rank lower bound to the first of them and obtains the base instance. The appendices contain the applications, in the order of \cref{thm:intro-csp,thm:intro-stable,thm:intro-tsp,thm:intro-matroids}, the explicit construction of sparse matrices and, in \cref{sec:verification}, a discussion of the scope of the technique and the details of the formal verification.
 \section{Preliminaries}\label{sec:prelim}
This section fixes notation and collects standard facts. \Cref{sec:cube} treats functions on the cube, bounded independence, the noise operator and matrix-valued polynomials, and \cref{sec:form} treats factorization ranks and the model of formulations with its factorization theorem. For Fourier analysis on the cube see \citet*{ODonnell2014}.

\subsection{Functions on the cube and bounded independence}\label{sec:cube}\label{sec:uniform}\label{sec:noise-op}\label{sec:matrix-poly}
We identify a bit $b\in\F_2$ with the sign $(-1)^b$, so that addition in $\F_2$ becomes multiplication of signs. A \emph{string} is an element of $\{-1,1\}^m$, and we use the same letter for a binary vector and the corresponding string when no confusion can arise. The \emph{Hamming distance} $\ham(u,v)$ is the number of coordinates in which $u$ and $v$ differ. For strings $\ham(u,v)=(m-\ip uv)/2$, and for binary vectors $\ham(u,v)=\wt(u+v)$, the Hamming weight of the sum. We write $[m]=\{1,\ldots,m\}$.

For $S\subseteq[m]$ the \emph{character} $\chi_S$ is the function $\chi_S(z)=\prod_{i\in S}z_i$ on $\{-1,1\}^m$. Every function $F:\{-1,1\}^m\to\R$ has a unique expansion
\[
 F=\sum_{S\subseteq[m]}\widehat F(S)\chi_S .
\]
The function $F$ is therefore a multilinear polynomial. Its coefficients $\widehat F(S)=\E_zF(z)\chi_S(z)$ for uniform $z$ are the \emph{Fourier coefficients} of $F$. Its \emph{degree} $\deg F$ is the largest $|S|$ with $\widehat F(S)\ne0$. Under the uniform distribution the characters are orthonormal, $\E_z\chi_S(z)\chi_T(z)=\ind[S=T]$, which gives Parseval's identity $\E_zF(z)G(z)=\sum_S\widehat F(S)\widehat G(S)$. More generally, if functions $g_1,\ldots,g_n$ are orthonormal with respect to some distribution, then Bessel's inequality $\sum_i(\E Fg_i)^2\le\E F^2$ holds for every $F$, with expectations under that distribution.

A function $h$ on the cube is a \emph{$k$-junta} if it depends on at most $k$ coordinates, that is, a fixed set of at most $k$ coordinates determines its value. A $k$-junta is a multilinear polynomial in these coordinates, so it has degree at most $k$. We write $\osc(h)=\max h-\min h$ for the oscillation.

The central notion of the paper is bounded independence. We measure it by the following uniformity of random strings, which only concerns small sets of coordinates.
\begin{definition}[$t$-wise uniform strings]\label{def:uniform}
A random string $z\in\{-1,1\}^m$ is \emph{$t$-wise uniform} if for every set of at most $t$ coordinates its restriction to these coordinates is uniformly distributed.
\end{definition}
Equivalently, $\E\chi_S(z)=0$ for every $S\subseteq[m]$ with $1\le|S|\le t$, where the expectation is over the distribution of $z$. Consequently $\E F(z)=\widehat F(\emptyset)$ for every $F$ of degree at most $t$, as for a uniform string. If $z$ is $2d$-wise uniform, the characters of degree at most $d$ are orthonormal under the distribution of $z$, since $\chi_S\chi_T=\chi_{S\triangle T}$ has degree at most $2d$.

Throughout, $X$ and $Y$ are finite sets, and $x\in X$ and $y\in Y$ are independent and uniformly distributed. An \emph{encoding} of $X$ is a map $\phi:X\to\{-1,1\}^m$. It need not be injective, so a string may occur with any multiplicity. We call $\phi$ $t$-wise uniform if the random string $\phi(x)$ is. For encodings $\phi$ of $X$ and $\psi$ of $Y$ we call $\phi(x)$ the \emph{row strings} and $\psi(y)$ the \emph{column strings}: the matrices we study have rows indexed by $X$ and columns indexed by $Y$.

\begin{remark}[Unequal probabilities]\label{rem:laws}
The proofs in \cref{sec:test} use the uniform distribution of $x$ and $y$ only through the distributions of $\phi(x)$ and $\psi(y)$; they never divide by the probability of an index. They therefore apply without change if $x$ and $y$ have arbitrary distributions on $X$ and $Y$. We state the uniform case, which is all we use and the case checked in Lean.
\end{remark}

The second ingredient is noise, which smooths functions on the cube. For $0\le\rho\le1$ the \emph{noise operator} $T_\rho$ maps a function $F$ on the cube to $(T_\rho F)(z)=\E F(z')$, where $z'$ is obtained from $z$ by flipping each coordinate independently with probability $(1-\rho)/2$. Equivalently, $T_\rho\chi_S=\rho^{|S|}\chi_S$ for every $S$. Hence $T_\rho$ does not increase the degree, $T_\rho T_{\rho'}=T_{\rho\rho'}$, and $T_\rho$ is self-adjoint and does not increase the $L_2$ norm with respect to the uniform distribution. In particular $T_{\rho^2}=T_\rho T_\rho$ multiplies $\chi_S$ by $\rho^{2|S|}$.

The factors of positive semidefinite factorizations are matrices, so we also need matrix-valued functions on the cube. We write $\mathbb S^r$ for the real symmetric matrices of order $r$ and $\psd^r$ for the positive semidefinite ones. A matrix-valued function $G:\{-1,1\}^m\to\mathbb S^r$ has the expansion $G=\sum_S\widehat G(S)\chi_S$ with coefficients $\widehat G(S)=\E_zG(z)\chi_S(z)\in\mathbb S^r$; its entries are multilinear polynomials, and we call $G$ a \emph{matrix-valued polynomial} of degree $\max\{|S|:\widehat G(S)\ne0\}$. We call $G$ positive semidefinite if $G(z)\in\psd^r$ for every $z\in\{-1,1\}^m$; for $r=1$ this means that $G$ is nonnegative. The noise operator acts entrywise. With $z$ uniform we write
\[
 \nm G_{p,\frob}=\big(\E_z\nm{G(z)}_\frob^p\big)^{1/p},\qquad
 \nm G_{p,\op}=\big(\E_z\nm{G(z)}_\op^p\big)^{1/p},\qquad
 \ip GH=\E_z\tr(G(z)H(z)),
\]
where $\nm\cdot_\frob$ is the Frobenius norm and $\nm\cdot_\op$ the operator norm. Parseval's identity becomes $\ip GH=\sum_S\tr(\widehat G(S)\widehat H(S))$.

\subsection{Factorization ranks and formulations}\label{sec:form}\label{sec:ranks}
We now turn to the matrices whose ranks we bound and to the formulations that these ranks govern. The \emph{nonnegative rank} $\rankp M$ of a nonnegative matrix $M$ is the least $r$ for which $M_{xy}=\sum_{i=1}^ra_i(x)b_i(y)$ with nonnegative $a_i,b_i$. The \emph{positive semidefinite rank} $\psdr M$ is the least $r$ for which there are $A_x,B_y\in\psd^r$ with $M_{xy}=\tr(A_xB_y)$. Diagonal matrices show $\psdr M\le\rankp M$. The nonnegative rank governs linear formulations and the positive semidefinite rank semidefinite ones (\cref{thm:factorization}).

Lower bounds for matrices without zero entries need the values of the entries. A standard tool for nonnegative rank is the hyperplane separation bound of \citet*{Rothvoss2017}. In the form we use, with averages over uniform $x$ and $y$: if a matrix $W$ satisfies $\E_{x,y}W(x,y)R(x,y)\le\eps$ for every rectangle $R$, that is, every zero-one matrix of rank one, then $\E_{x,y}W(x,y)M_{xy}\le\eps\rankp M$ for every matrix $M$ with entries in $[0,1]$. Indeed, in a nonnegative factorization of such an $M$ every term $a_i(x)b_i(y)$ has entries in $[0,1]$; after rescaling, $a_i$ and $b_i$ take values in $[0,1]$, and then the term is an average of rectangles. Our rank bound has this form with $W=-\mathcal K$ for a matrix $\mathcal K$ built from the encodings, but we prove the required inequality without rectangles, and the same proof bounds the positive semidefinite rank (\cref{sec:test}).

The ranks enter through formulations, which we now define in the generality we need. We use the framework of \citet*{BraunFioriniPokuttaSteurer2015} and \citet*{BraunPokuttaZink2019}, of which the definition in the introduction is a special case, together with the reductions of \citet*{BraunPokuttaZink2019} and \citet*{BraunPokuttaRoy2018}. The definitions and the factorization theorem below are formalized in the core library of \citet*{Pokutta2026core}, which our Lean proofs use.

An optimization problem consists of instances $f$, feasible solutions $w$, real values $\val_f(w)$, and a sign $\tau$, with $\tau=1$ for maximization and $\tau=-1$ for minimization. Guarantees are two real functions $C$ and $S$ of the instance, with $\tau C\ge\tau S$. An instance $f$ is \emph{sound} if $\tau\val_f(w)\le\tau S(f)$ for all $w$, that is, $\OPT_f\le S(f)$ for maximization and $\OPT_f\ge S(f)$ for minimization.

\begin{definition}[{\citealp*[Definitions~2.5 and~2.8]{BraunPokuttaZink2019}}]\label{def:formulation}
A \emph{formulation with guarantees $(C,S)$} of size $q$ consists of a feasible region $P$, of a point $p_w\in P$ for every solution $w$, and of an affine function $L_f$ for every sound instance $f$, such that
\[
 L_f(p_w)=\val_f(w)\quad\text{for all }w,\qquad \tau L_f(p)\le\tau C(f)\quad\text{for all }p\in P.
\]
In a linear formulation $P$ is a polyhedron defined by $q$ inequalities; in a semidefinite formulation $P$ is the set of points at which an affine map into the real symmetric matrices of order $q$ is positive semidefinite. We write $\fc_{\rm LP}(C,S)$ and $\fc_{\rm SDP}(C,S)$ for the least sizes.
\end{definition}

The \emph{slack matrix} $\Sigma$ has rows indexed by the sound instances, columns indexed by the solutions, and entries $\Sigma_{fw}=\tau(C(f)-\val_f(w))\ge0$. Following \citet*{BraunPokuttaZink2019}, the \emph{LP rank} of a nonnegative matrix is the least $r$ for which it is a sum of $r$ nonnegative rank-one matrices and a nonnegative matrix with constant rows; the \emph{SDP rank} is the least $r$ for which the entries are $\tr(A_fB_w)+\mu_f$ with real positive semidefinite matrices $A_f,B_w$ of order $r$ and $\mu_f\ge0$. Thus $\rankLP\le\rankp\le\rankLP+1$, and the same holds for the SDP rank and $\psdr$.

\begin{theorem}[Factorization theorem {\citep*[Theorem~3.5]{BraunPokuttaZink2019}} \leanverified]\label{thm:factorization}
$\fc_{\rm LP}(C,S)=\rankLP\Sigma$ and $\fc_{\rm SDP}(C,S)=\rankSDP\Sigma$. Consequently, let $f_x$ be sound instances and $w_y$ solutions, and let $M$ be a matrix with
\[
 M_{xy}=\lambda_x\Sigma_{f_xw_y}+\mu_x,\qquad \lambda_x,\mu_x\ge0 .
\]
Then $\rankp M\le\fc_{\rm LP}(C,S)+1$ and $\psdr M\le\fc_{\rm SDP}(C,S)+1$.
\end{theorem}
The second part follows from the first: selecting rows and columns, scaling rows by nonnegative factors and adding nonnegative constants to rows do not increase the LP or SDP rank. In the terminology of \citet*{BraunPokuttaZink2019} and \citet*{BraunPokuttaRoy2018}, the matrix $M$ is the slack matrix of a problem that reduces to the given one, with $\lambda$ and $\mu$ as the matrices of the reduction. Strict feasibility of a semidefinite formulation is not assumed: its feasible region lies in a face of the cone that is again a cone of positive semidefinite matrices, of smaller order, and meets its relative interior \citep*{BraunPokuttaZink2019}.

\begin{remark}[Approximation factors]\label{rem:factors}
For maximization, a formulation within factor $\alpha\ge1$ satisfies $L_f\le\alpha\OPT_f$ on $P$ for all instances. On a sound instance $\alpha\OPT_f\le\alpha S(f)$, so this is a formulation with guarantees $(C,S)$ whenever $C\ge\alpha S$. For minimization, $L_f\ge\OPT_f/\alpha$ gives guarantees $(C,S)$ whenever $C\le S/\alpha$. A lower bound for one pair $(C,S)$ therefore applies to every factor $\alpha$ with $\alpha S\le C$, respectively $\alpha C\le S$, on the sound instances. For constraint satisfaction problems we follow \citet*[Section~4]{BraunPokuttaZink2019} and write $(c,s)$ for the guarantees $C(f)=c|f|$ and $S(f)=s|f|$, where $|f|$ is the number of constraints of $f$. In each application we choose the guarantees and the instances on which we test; these instances must be sound. At factor one, $C=S=\OPT$, the formulations are exact, as in the classical theory of extended formulations.
\end{remark}
 \section{The rank lower bound}\label{sec:test}
In this section we prove \cref{thm:intro-rank}. We restate it in the notation of \cref{sec:uniform}: $x$ and $y$ are independent and uniform on finite sets $X$ and $Y$, and $\phi$ and $\psi$ are encodings of $X$ and $Y$.

\begin{theorem}[Rank lower bound \leanverified]\label{thm:signed}
There are absolute constants $c_1,c_2>0$ with the following property. Suppose that $\phi(x)$ and $\psi(y)$ are both $2d$-wise uniform, where $d\ge1$. Let $M$ be a matrix indexed by the values of $x$ and $y$, and suppose that for every $y$ there is a real polynomial $F_y$ on the cube with
\[
 M_{xy}=F_y(\phi(x))\in[0,1]\quad\text{for all $x$},\qquad \deg F_y\le d .
\]
If $\E_y(T_{\rho^2}F_y)(\psi(y))\le-\delta$ for some $0<\rho<1$ and $\delta>0$, then
\begin{equation}\label{eq:signed}
 \delta\exp\{c_1\,d(1-\rho)^{3/2}\}\le c_2\min\{\rankp M,\ (\psdr M)^2\}.
\end{equation}
\end{theorem}

The proof is a hyperplane separation argument (\cref{sec:ranks}). We exhibit one matrix $\mathcal K$, the \emph{separating matrix}, built from the two encodings, and prove the following chain. Let ${\eps=\exp\{-c_1d(1-\rho)^{3/2}\}}$. Then
\begin{equation}\label{eq:separation}
\begin{split}
 -c_2\,\eps\min\{\rankp M,\ (\psdr M)^2\}&\le\E_{x,y}\mathcal K(x,y)M_{xy}\\
 &=\E_y(T_{\rho^2}F_y)(\psi(y))\le-\delta .
\end{split}
\end{equation}
The first inequality holds for every matrix with entries in $[0,1]$ (\cref{prop:test}): the separating matrix cannot be very negative on matrices of small nonnegative or positive semidefinite rank. The identity and the second inequality use the polynomials $F_y$ (\cref{lem:negative}): on our matrix the separating matrix is negative. So $\mathcal K$ separates $M$ from the matrices of small rank.
\begin{proof}[Proof of \cref{thm:signed}]
By \cref{lem:negative,prop:test}, proved below, \cref{eq:separation} holds, and comparing its two ends gives $\delta\le c_2\eps\min\{\rankp M,(\psdr M)^2\}$, which is \cref{eq:signed}.
\end{proof}

For nonnegative rank the first inequality is the hyperplane separation bound of \citet*{Rothvoss2017} for $W=-\mathcal K$. What is specific is the choice of $\mathcal K$, a noise kernel truncated at degree $d$ and evaluated on the two encodings, and the way the inequality is proved: not by analyzing rectangles, but from the positivity of the factors, through an approximation theorem (\cref{thm:positive}). For positive semidefinite rank there is no counterpart of rectangles, and the same proof gives the bound directly. The approximation theorem is the technical heart of the paper; we prove it in \cref{sec:noise}.

\subsection{The separating matrix}\label{sec:separating}
We define the separating matrix by
\[
 \mathcal K(x,y)=\sum_{|S|\le d}\rho^{2|S|}\chi_S(\phi(x))\chi_S(\psi(y)) ,\qquad\text{for all }x\in X,\ y\in Y.
\]
It is the kernel of the noise operator $T_{\rho^2}$, truncated at degree $d$ and evaluated at a row string and a column string. The identity in \cref{eq:separation} uses only the uniformity of the row strings.

\begin{lemma}\label{lem:negative}
Under the hypotheses of \cref{thm:signed},
\begin{equation}\label{eq:negative}
 \E_{x,y}\mathcal K(x,y)M_{xy}=\E_y(T_{\rho^2}F_y)(\psi(y))\le-\delta .
\end{equation}
\end{lemma}
\begin{proof}
We fix $y$ and expand $F_y=\sum_{|S|\le d}\widehat F_y(S)\chi_S$. Since $\phi(x)$ is $2d$-wise uniform, the characters of degree at most $d$ are orthonormal under its distribution (\cref{sec:uniform}). So for $|S|\le d$ the average of $F_y(\phi(x))\chi_S(\phi(x))$ over $x$ is $\widehat F_y(S)$: all cross terms $\widehat F_y(T)\chi_T\chi_S$ with $T\ne S$ vanish on average. Hence
\[
 \E_x\mathcal K(x,y)M_{xy}=\sum_{|S|\le d}\rho^{2|S|}\widehat F_y(S)\chi_S(\psi(y))=(T_{\rho^2}F_y)(\psi(y)),
\]
and averaging over $y$ gives the claim.
\end{proof}

\begin{example}\label{ex:hamming-small}
Let the row strings be the four strings in $\{-1,1\}^3$ with an even number of entries $-1$ and the column strings the four strings with an odd number, each with multiplicity one. Both families are pairwise uniform, so we may take $d=1$. In \cref{ex:hamming} we take $\eta=1/3$, so $M_{uv}=\ham(u,v)/3-1/3$. Each column string $v$ is at distance one from three row strings, where the entry is $0$, and at distance three from its complement $-v$, which is a row string, where the entry is $2/3$. The column string $v$ itself is not a row string. Here $\mathcal K(u,v)=1+\rho^2\ip uv$, which equals $1-3\rho^2$ at the entry $2/3$. So the left side of \cref{eq:negative} is $(1-3\rho^2)/6$. This is the noisy value $\tfrac12(1-\rho^2)-\tfrac13$ of $F_v$ at the column's own string $v$. It is negative for $\rho^2>1/3$. The example illustrates the identity of \cref{lem:negative}, not an asymptotic bound: for $d=1$ the bound of \cref{thm:signed} is weak.
\end{example}

\subsection{Testing small factorizations}\label{sec:testing}
For the first inequality we need an approximation theorem, which we prove in \cref{sec:noise}. This is where a small formulation enters. By the factorization theorem, a linear or semidefinite formulation of size $q$ yields a factorization $M_{xy}=\tr(A_xB_y)$ with positive semidefinite matrices of order $r\le q+1$, or with nonnegative numbers, the case $r=1$. The factors are known only at the indices $x$ and $y$, that is, at the row strings and at the column strings. Below we extend the row factors to a matrix-valued polynomial $H_A$ on the whole cube, their degree-$d$ projection, and smooth it by noise. The approximation theorem, applied to the normalized negative part $Q$ of $T_\rho H_A$, shows that this negative part is exponentially small in $d$, because $H_A$ pairs nonnegatively with every positive semidefinite polynomial of degree at most $d$; the same holds for the column factors. This bounds the pairing of $\mathcal K$ with every factorization of order $r$ from below (\cref{prop:test}).

\begin{theorem}[Approximation theorem \leanverified]\label{thm:positive}
There are absolute constants $c_1,c_2>0$ with the following property. Let $Q:\{-1,1\}^m\to\psd^r$, $0<\rho<1$ and $d\ge1$. There is a matrix-valued polynomial $P:\{-1,1\}^m\to\mathbb S^r$ of degree at most $d$ whose values at all points of the cube are positive semidefinite, with
\[
 \nm{T_\rho Q-P}_{2,\frob}\le c_2r\exp\{-c_1\,d(1-\rho)^{3/2}\}\nm Q_{2,\op}.
\]
\end{theorem}
Truncating the expansion of $T_\rho Q$ at degree $d$ would give a small error, but the truncation need not be positive semidefinite. The theorem keeps positivity at every point of the cube at the price of an error that is still exponentially small in $d$. Establishing this is the main technical difficulty. The case $r=1$, in which $Q$ and $P$ are nonnegative functions, is all that nonnegative factorizations and linear formulations need; the matrix case is needed for positive semidefinite factorizations and semidefinite formulations. The proof is the same for all $r$.

Positivity is what lets us test a factor that is known only at the given indices. Let $A_x\in\psd^r$, $x\in X$, be the row factors of a factorization. We call
\[
 H_A(z)=\sum_{|S|\le d}\E_x[A_x\chi_S(\phi(x))]\chi_S(z),\qquad z\in\{-1,1\}^m,
\]
the \emph{degree-$d$ projection} of the family $(A_x)$; in this paper we also call it the \emph{compression} of the factor to the cube. It is a matrix-valued polynomial of degree at most $d$, and it need not be positive semidefinite. Since $\phi(x)$ is $2d$-wise uniform, Parseval's identity and the orthonormality of the characters of degree at most $d$ under the distribution of $\phi(x)$ give, for every matrix-valued polynomial $P$ of degree at most $d$,
\begin{equation}\label{eq:compressed}
 \ip{H_A}{P}=\E_x\tr(A_xP(\phi(x))).
\end{equation}
If $P$ is positive semidefinite at every point, the right side is nonnegative, because $A_x$ and $P(\phi(x))$ are positive semidefinite. By Bessel's inequality $\nm{H_A}_{2,\frob}\le a$, where $a^2=\E_x\nm{A_x}_\frob^2$.

\begin{proposition}\label{prop:test}\leanverified{}
Let $\phi(x)$ and $\psi(y)$ be $2d$-wise uniform, $d\ge1$, let $0<\rho<1$, and let $\mathcal K$ be the separating matrix. There are absolute constants $c_1,c_2>0$ such that for every matrix $M$ indexed by the values of $x$ and $y$ with entries in $[0,1]$,
\[
 \E_{x,y}\mathcal K(x,y)M_{xy}\ge-c_2\exp\{-c_1\,d(1-\rho)^{3/2}\}\min\{\rankp M,(\psdr M)^2\}.
\]
\end{proposition}
The proposition holds for every matrix with entries in $[0,1]$; no polynomial $F_y$ is involved. The parameter $d$ enters through the truncation of $\mathcal K$ and through the uniformity of the encodings.
\begin{proof}
We first bound the pairing of $\mathcal K$ with a single factorization of order $r$. Let $A_x$ and $B_y$ be positive semidefinite matrices of order $r$, with degree-$d$ projections $H_A$ for $\phi$ and $H_B$ for $\psi$, and put $a^2=\E_x\nm{A_x}_\frob^2$ and $b^2=\E_y\nm{B_y}_\frob^2$.

We put $G_A=T_\rho H_A$ and split $G_A=G_A^+-G_A^-$ into its pointwise positive and negative spectral parts. If $G_A^-\ne0$, let $Q=G_A^-/\nm{G_A^-}_{2,\frob}$. Then $\nm Q_{2,\op}\le1$, and \cref{thm:positive} gives a positive semidefinite polynomial $P$ of degree at most $d$ with $\nm{T_\rho Q-P}_{2,\frob}\le r\eps$, where $\eps=c_2e^{-c_1d(1-\rho)^{3/2}}$. The spectral parts are orthogonal, $T_\rho$ is self-adjoint and \cref{eq:compressed} applies to $P$, so
\[
 -\nm{G_A^-}_{2,\frob}=\ip{G_A}Q=\ip{H_A}{T_\rho Q}\ge\ip{H_A}{T_\rho Q-P}\ge-ar\eps .
\]
This also holds if $G_A^-=0$. In the same way $\nm{G_B^-}_{2,\frob}\le br\eps$ for $G_B=T_\rho H_B$. Since $T_\rho$ does not increase the $L_2$ norm, $\nm{G_A^+}_{2,\frob}\le a$ and $\nm{G_B^+}_{2,\frob}\le b$. By the orthonormality of the characters of degree at most $d$ under both distributions, the left side below is $\sum_{|S|\le d}\rho^{2|S|}\tr(\widehat H_A(S)\widehat H_B(S))$, and Parseval's identity and the nonnegativity of the pairings of parts with equal signs give
\begin{equation}\label{eq:factor-test}
 \E_{x,y}\mathcal K(x,y)\tr(A_xB_y)=\ip{G_A}{G_B}\ge-2abr\eps .
\end{equation}

In the nonnegative case we apply this to each term separately. We write $M$ as a sum of nonnegative rank-one matrices $A_xB_y$. Each term lies in $[0,1]$, so $a^2b^2=\E_{x,y}(A_xB_y)^2\le1$. Applying \cref{eq:factor-test} with $r=1$ to every term and adding gives the first bound.

In the positive semidefinite case we take one factorization of order $r\ge1$; the zero matrix is immediate. To control $a$ and $b$ we rescale, as in \citet*{BrietDadushPokutta2015,LeeRaghavendraSteurer2015}. We show that one can arrange $a\le1$ and $b\le r$. We choose $t>0$ with $t\tr A_x\le1$ for all $x$, and let $Z$ maximize the determinant over the convex hull of $t\id$ and the $B_y$. Then $Z$ is positive definite. Differentiating $\log\det$ in the direction of $B_y$ gives $\tr(Z^{-1}B_y)\le r$, and $\tr(A_xZ)\le1$ by convexity. We replace $A_x$ by $Z^{1/2}A_xZ^{1/2}$ and $B_y$ by $Z^{-1/2}B_yZ^{-1/2}$. These congruences preserve all traces $\tr(A_xB_y)$, and the Frobenius norm of a positive semidefinite matrix is at most its trace. Now \cref{eq:factor-test} gives the second bound.
\end{proof}

\subsection{Shifted Hamming matrices}\label{sec:hamming}
Applying the theorem to the running example (\cref{ex:hamming-poly}) gives the following bound.

\begin{corollary}\label{cor:distance}\leanverified{}
There are absolute constants $c_1,c_2>0$ with the following property. Suppose the strings $u_x$ and $v_y$ in \cref{eq:shifted} are $2d$-wise uniform, $d\ge1$, and $0<\eta\le1$ leaves every entry nonnegative. Then
\[
 \eta\exp(c_1\,d\,\eta^{3/2})\le c_2\min\{\rankp M,\ (\psdr M)^2\}.
\]
\end{corollary}
\begin{proof}
As in \cref{ex:hamming-poly}, we put $F_y(z)=\tfrac12-\eta-\ip{z}{v_y}/(2m)$, a polynomial of degree one with $F_y(u_x)=M_{xy}$. We take $\rho=1-\eta/2$. Since $T_{\rho^2}$ multiplies the linear part by $\rho^2$, the noisy value at $z=v_y$ is $\tfrac12(1-\rho^2)-\eta=-\eta/2-\eta^2/8$. \Cref{thm:signed} with $\delta=\eta/2$ gives the claim.
\end{proof}

The degree of $F_y$ in this corollary is one; the large parameter $d$ comes from the independence of the two families of strings, not from the degree needed to express the polynomials. The sources in \cref{sec:xor} give $d$ proportional to $m$. \Cref{cor:distance} is used directly for the base instance in \cref{sec:base}, hence in \cref{app:csp}, and in the form \cref{mat-eq:distance} for matroids. The other applications use \cref{thm:signed} through \cref{thm:chosen}, with other polynomials $F_y$ (\cref{tab:applications}).

\subsection{Relation to symmetric lower bounds}\label{sec:symmetric}
The proof of \cref{thm:signed} follows the pattern of lower bounds for symmetric extended formulations, and the comparison clarifies the roles of its ingredients.

\begin{remark}[Symmetric lower bounds]\label{rem:symmetric}
\citet*{Pokutta2026symmetric} shows that every extended formulation of the spanning tree polytope of $K_n$, $n\ge13$, that is symmetric under relabeling the vertices has at least $\binom n3$ inequalities. The argument is an instance of the orbit criterion of \citet*{BraunPokutta2012} and has three steps.
\begin{enumerate}[label=\textnormal{(\arabic*)},leftmargin=*]
\item \emph{Small orbits.} The relabelings permute the inequalities of the formulation. If there are fewer than $\binom n3$ of them, each inequality has fewer than $\binom n3$ images, and by a theorem on subgroups of small index its stabilizer contains all even permutations that fix some set $W$ of at most two vertices. Its slack, as a function of the spanning tree, is then constant on the orbits of this subgroup.
\item \emph{Separation.} Consequently a signed combination of spanning trees with total weight one and nonnegative total weight on every orbit of every such subgroup pairs nonnegatively with the slack of every inequality of the formulation, so it lies in the polytope.
\item \emph{Violation.} An explicit signed combination of this kind violates a triangle inequality $x(E(S))\le2$.
\end{enumerate}
In \cref{thm:signed} the separating matrix $\mathcal K$ takes the place of the signed combination, the degree-$d$ projection $H_A$ of \cref{sec:testing} takes the place of the orbit sums, and the negative noisy values of \cref{lem:negative} take the place of the violated inequality: $\mathcal K$ pairs with a family of factors only through its degree-$d$ projection. Bounded independence takes the place of the small orbits. Since the row strings are $2d$-wise uniform, $H_A$ pairs with every polynomial of degree at most $d$ on the whole cube as the factors do on the row strings \cref{eq:compressed}, as if the row strings were all strings of the cube. The cube is a single orbit of the group $\{-1,1\}^m$ of sign changes, and the noise operator $T_\rho$ averages over this group with weights concentrated near the identity. For the approximation threshold of \citet*{Pokutta2026symmetric} the analogy goes further: there the signed weights on Hamilton paths are chosen so that fixing the positions of at most two vertices always leaves nonnegative total weight, and fixing the position of one vertex leaves exactly the uniform weight.

Two differences remain. No symmetry is assumed here, so the projected factors are only close to positive semidefinite polynomials (\cref{thm:positive}); the error, exponentially small in $d$, is paid once per factor and yields a bound on the rank instead of a contradiction. And the argument is the same for positive semidefinite factors, whereas the orbit criterion concerns linear formulations; indeed, the spanning tree polytope has symmetric semidefinite formulations of order $O(n^2)$ \citep*{Pokutta2026symmetric}. The near-cubic bound of \citet*{PelleritiPokutta2026spanning} has the same three steps for nonnegative rank without symmetry, with a column chosen after the factorization (\cref{sec:earlier}).
\end{remark}
 \section{Lower bounds for formulations from selected solutions}\label{sec:chosen}
We now pass from \cref{thm:signed} to formulations. By the factorization theorem (\cref{thm:factorization}), a formulation of size $q$ gives a factorization of size $q+1$ of every matrix obtained from its slack matrix by selecting sound instances and solutions, scaling rows by nonnegative factors and adding nonnegative constants to rows. We have to find such a matrix whose columns are restrictions of low-degree polynomials of the row strings with negative noisy values at the column strings.

In applications the slack of an arbitrary solution may depend on the instance in a complicated way, and we do not want to control all of them. We therefore bound the ranks of a submatrix of the slack matrix. Its rows are sound instances $f_x$, one for every row string, and its columns are solutions $w_y$, one \emph{selected solution} for every column string $\psi(y)$; \cref{thm:signed} allows any such selection. In the polyhedral language of \citet*{BraunFioriniPokuttaSteurer2015} this is the familiar passage to a smaller pair of an inner and an outer set. Each solution $w$ gives the vector $(\val_f(w))_f$ of its values on the sound instances, the inner set is the convex hull of these vectors, and the outer set consists of the vectors $v$ with $\tau v_f\le\tau C(f)$ for all sound $f$. A formulation with guarantees $(C,S)$ maps its feasible region, through $p\mapsto(L_f(p))_f$, to a convex set between the two, and the slack matrix is the slack matrix of this pair. Selecting solutions shrinks the inner set and selecting sound instances enlarges the outer one, so every formulation also lies between the selected pair, and a lower bound for the submatrix is a lower bound for the problem. A column string therefore need not specify an instance on which a guarantee is required: all that matters is that $w_y$ is a feasible solution, so that it has a point $p_{w_y}$ in the formulation, which does not depend on the instance. Two properties of the selected solutions are needed. After normalization, the slack of $w_y$ at its own column string must be negative: on its own instance, which is not sound, the selected solution beats the guarantee. And this must survive noise. The second property holds automatically if the slack is a sum of $k$-juntas of the instance's string with bounded total oscillation, because noise rerandomizes each coordinate only with small probability. The following lemma quantifies this.

\begin{lemma}\label{lem:local-noise}\leanverified{}
Let $F=a+\sum_jh_j$ on the cube, where $a$ is a constant and each $h_j$ is a $k$-junta. Then $\deg F\le k$, and for every $u>0$ and $\rho=e^{-u}$,
\[
 (T_{\rho^2}F)(z)\le F(z)+ku\sum_j\osc(h_j)\qquad\text{for all }z.
\]
\end{lemma}
\begin{proof}
A $k$-junta is a multilinear polynomial in its coordinates, of degree at most $k$. Under $T_{\rho^2}$ each coordinate flips with probability $(1-\rho^2)/2=(1-e^{-2u})/2\le u$. So the coordinates read by $h_j$ all keep their values with probability at least $1-ku$, and otherwise $h_j$ changes by at most $\osc(h_j)$. This gives $(T_{\rho^2}h_j)(z)\le h_j(z)+ku\osc(h_j)$, and we sum over $j$.
\end{proof}

\begin{theorem}[Lower bound from selected solutions \leanverified]\label{thm:chosen}
Let $\phi(x)$ and $\psi(y)$ be as in \cref{thm:signed}. Suppose that for every $x$ there are a sound instance $f_x$ and numbers $\lambda_x,\mu_x\ge0$, and for every $y$ a solution $w_y$, such that
\[
 \lambda_x\,\tau\big(C(f_x)-\val_{f_x}(w_y)\big)+\mu_x=F_y(\phi(x))\in[0,1],\qquad
 F_y=a_y+\sum_jh_{yj},\qquad \sum_j\osc(h_{yj})\le1,
\]
where $a_y$ is a constant and each $h_{yj}$ is a $k$-junta, $1\le k\le d$. If $\E_yF_y(\psi(y))\le-\delta$ for some $0<\delta\le1$, then for absolute constants $c_1,c_2>0$
\[
 \delta\exp\left(c_1\,d(\delta/k)^{3/2}\right)\le c_2\big(\fc_{\rm LP}(C,S)+1\big)
 \quad\text{and}\quad
 \delta\exp\left(c_1\,d(\delta/k)^{3/2}\right)\le c_2\big(\fc_{\rm SDP}(C,S)+1\big)^2.
\]
\end{theorem}
\begin{proof}
We put $u=\delta/(2k)\le1/2$ and $\rho=e^{-u}$. By \cref{lem:local-noise}, $\deg F_y\le k\le d$ and $(T_{\rho^2}F_y)(z)\le F_y(z)+\delta/2$ for every $z$, so the noisy values at the column strings have mean at most $-\delta/2$. Since $1-\rho\ge u/2=\delta/(4k)$, \cref{thm:signed} applied to the matrix $M_{xy}=F_y(\phi(x))$ with margin $\delta/2$ bounds $\rankp M$ and $(\psdr M)^2$ from below by the left side, for suitable $c_1,c_2$. \Cref{thm:factorization} bounds the two ranks of $M$ by the formulation complexities plus one.
\end{proof}

\begin{example}\label{ex:hamming-chosen}
Let $A$ be a binary matrix with $m$ rows. In Max-E3-LIN-2 with system matrix $A$ the instances are the right-hand sides $b\in\F_2^m$, the solutions are the assignments $y$, and the number of equations violated by $y$ is $\ham(b,Ay)$. We take the minimization version with the guarantee $C=\eta m$, row strings $b_x$ and, for the column string $Ay$, the selected solution $y$ itself. The slack of $y$ on $b_x$ is
\[
 \ham(b_x,Ay)-\eta m=-\eta m+\sum_{j=1}^m\ind[(b_x)_j\ne(Ay)_j],
\]
a constant plus a sum of $m$ one-juntas of the row string, each of oscillation one. Divided by $m$, this is the shifted Hamming matrix of \cref{ex:hamming} with $u_x=b_x$ and $v_y=Ay$. In this case \cref{lem:local-noise} is not needed, since the slack is already a polynomial of degree one and \cref{cor:distance} applies directly; \cref{sec:base} carries this out. In the other applications the slack of a selected solution is a sum of $k$-juntas for a constant $k>1$.
\end{example}

All our applications use \cref{thm:chosen} in the same way. For example, we consider a minimization problem whose instances are specified by strings, the guarantees $C=\beta N$ and $S=\alpha\beta N$ for constants $\alpha\ge1$ and $\beta>0$, and instances $f_x$ given by the row strings $\phi(x)$ with $\OPT_{f_x}\ge\alpha\beta N$, so that they are sound. A formulation within factor $\alpha$ has these guarantees. If the selected solutions cost at most $\gamma N$ on their own strings, where $\gamma<\beta$, and each selected cost is a sum of $N$ functions of the string with values in $[0,M_0]$, each a $k$-junta on the whole cube, then $\lambda_x=1/(M_0N)$, $\mu_x=0$ and $\delta=(\beta-\gamma)/M_0$ satisfy the hypotheses. Other solutions may have costs that depend on the whole string. For maximization one subtracts the objective from $C$ instead. In each application we therefore have to provide three things: encodings with bounded independence, from one of the sources in \cref{sec:xor}; a proof that every solution has cost at least $S$ on the instances given by the row strings, so that they are sound; and selected solutions with cost at most $\gamma N$ on their own instances whose costs on all instances are sums of $k$-juntas.

The same argument applies to formulations over products of positive semidefinite cones, which interpolate between linear programs, where every block has order one, and semidefinite programs with a single block. In \cref{def:formulation} let the affine map take values in block-diagonal symmetric matrices with diagonal blocks of orders $r_1,\ldots,r_t$. The size of such a formulation is $r_1+\cdots+r_t$, but the following bound depends only on $r_1^2+\cdots+r_t^2$.

\begin{corollary}\label{cor:blocks}\leanverified{}
Under the hypotheses of \cref{thm:chosen}, every semidefinite formulation with guarantees $(C,S)$ whose affine map takes values in block-diagonal matrices with diagonal blocks of orders $r_1,\ldots,r_t$ satisfies
\[
 \delta\exp\left(c_1\,d(\delta/k)^{3/2}\right)\le c_2\Big(1+\sum_{i=1}^tr_i^2\Big).
\]
\end{corollary}
\begin{proof}
The factorization theorem holds blockwise, by the conic duality argument behind \cref{thm:factorization} \citep*{BraunPokuttaZink2019,GouveiaParriloThomas2013}: the cone of block-diagonal positive semidefinite matrices is the product of the cones $\psd^{r_i}$, it is its own dual, and its faces are again products of positive semidefinite cones of no larger orders. So the slack matrix has entries $\Sigma_{fw}=\sum_{i=1}^t\tr(A^i_fB^i_w)+\mu_f$ with $\mu_f\ge0$ and positive semidefinite matrices $A^i_f,B^i_w$ of order $r_i$. With the numbers $\lambda_x,\mu_x$ of \cref{thm:chosen}, the matrix $M_{xy}=F_y(\phi(x))$ is therefore the sum of the $t$ matrices $\lambda_x\tr(A^i_{f_x}B^i_{w_y})$ and of a nonnegative matrix with constant rows. All these terms are nonnegative and their sum has entries in $[0,1]$, so each of them has entries in $[0,1]$. We choose $\rho$ as in the proof of \cref{thm:chosen}. The proof of \cref{prop:test} bounds the pairing of $\mathcal K$ with the $i$th term from below by $-2r_i^2\eps$, by its positive semidefinite case, and with the last term by $-2\eps$, by its nonnegative case. Comparing the sum of these bounds with \cref{lem:negative}, as in the proofs of \cref{thm:signed,thm:chosen}, gives the claim.
\end{proof}

For linear formulations all orders are one, and the bound is that of \cref{thm:chosen}. For a single block of order $q$ the right side is $c_2(1+q^2)$. Second-order cone programs lie in between. The Lorentz cone $\{(x,z)\in\R^n\times\R:\|x\|\le z\}$ is the projection of the set of all $(x,z,a)\in\R^n\times\R\times\R^n$ with $\sum_ia_i\le z$ such that for every $i$ the matrix with rows $(a_i,x_i)$ and $(x_i,z)$ is positive semidefinite. Indeed, these matrix conditions say that $a_i\ge0$, $z\ge0$ and $x_i^2\le a_iz$, so they give $\|x\|^2\le z\sum_ia_i\le z^2$; conversely, $a_i=x_i^2/z$, and $a_i=0$ if $z=0$, satisfy them. A formulation with $q$ linear inequalities and Lorentz cones of total dimension $D$ therefore gives, after adding variables, a block-diagonal formulation with blocks of orders one and two and $\sum_ir_i^2\le q+4D$, so \cref{cor:blocks} applies with right side $c_2(1+q+4D)$. The same block-by-block argument applies to \cref{thm:signed} and \cref{cor:distance}, with $1+\sum_ir_i^2$ in place of the rank. So all our lower bounds hold for second-order cone formulations as well. For blocks of a fixed order, exponential lower bounds for the cut polytope were proved by \citet*{FawziParrilo2013}.

Not every problem fits the pattern of \cref{thm:chosen} with a margin $\delta$ bounded away from zero. The most prominent example is perfect matching, which is solvable in polynomial time but requires exponential formulations.

\begin{remark}[Perfect matching]\label{rem:matching}
We do not obtain the exponential lower bounds for perfect matching \citep*{Rothvoss2017,BraunPokutta2015,OpenAI2026matching} with our technique. They concern the slack matrix of the odd-set inequalities, with entries $|M\cap\delta(U)|-1$ for odd sets $U$ and perfect matchings $M$ of $K_N$, possibly increased by a constant smaller than one. We encode $U$ by the string $z\in\{-1,1\}^N$ with $z_v=-1$ exactly for $v\in U$. The column of a matching $M$ is then the restriction of the polynomial $\sum_{\{u,v\}\in M}(1-z_uz_v)/2-1$, plus the constant, a sum of $N/2$ two-juntas of oscillation one, whose minimum over the cube is $-1$ plus the constant, attained at the strings whose set $M$ does not cross. \Cref{thm:chosen} applies with $k=2$ after division by $N/2$, so the margin is $\delta\le2/N$; since the strings have length $N$, also $d\le N/2$, and the exponent $d(\delta/k)^{3/2}$ is $O(N^{-1/2})$. The bound is trivial. The difficulty is not only one of encoding. The odd-set inequalities for sets of at most $1/\eps+1$ vertices give a formulation of maximum-weight matching with nonnegative weights within factor $1+\eps$ with $N^{O(1/\eps)}$ inequalities \citep*{BraunPokutta2015}, so exponential lower bounds for maximum-weight matching hold only at factors $1+O((\log N)/N)$, where the gaps are of order $1/N$ relative to the slacks. Our bounds degrade quickly at such gaps: for a margin $\eta$ of order $1/N$, \cref{cor:distance} gives a superpolynomial bound only if $d$ is much larger than $N^{3/2}$. The semidefinite bound of \citet*{OpenAI2026matching} avoids noise altogether: it averages over the internal configurations of groups of vertices, which does not change the slack, and pairs the result with an exact functional of the type of \citet*{Grigoriev2001}.
\end{remark}
 \section{Sources of bounded independence}\label{sec:xor}
\Cref{thm:signed} needs two encodings whose strings are $2d$-wise uniform, with $d$ as large as possible, ideally proportional to the length $m$ of the strings. For lower bounds on formulations the encodings must, in addition, fit the problem: the row strings must define sound instances, and the column strings must admit selected solutions with small slack. This section collects the constructions of uniform strings that we use, the \emph{sources}; \cref{sec:base} combines the first of them with \cref{cor:distance}.

Linear maps over $\F_2$ give bounded independence whenever the rows of the matrix have no short dependencies (\cref{lem:linear-maps}). Random sparse matrices (\cref{lem:regular}) and explicit ones built from expander graphs (\cref{lem:explicit}) have this property, with $d$ proportional to $m$. Polynomial interpolation over finite fields gives a third source (\cref{lem:rs}), which we use for matroids.

\subsection{Sparse linear maps}\label{sec:sparse}
We work over $\F_2$ and identify binary vectors with strings as in \cref{sec:cube}. Let $A$ be a binary matrix with $m$ rows. We say that $A$ is \emph{independent through $t$} if no nonempty set of at most $t$ rows of $A$ sums to zero.

\begin{lemma}\label{lem:linear-maps}\leanverified{}
If $A$ is independent through $t$, then for uniform $y$ the string $Ay$ is $t$-wise uniform, and so is every translate $b+Ay$ by a fixed $b$.
\end{lemma}
\begin{proof}
For a set $T$ of at most $t$ coordinates the rows of $A$ indexed by $T$ are linearly independent, so the linear map $y\mapsto(Ay)_T$ is surjective and $(Ay)_T$ is uniform. A translate by $b$ permutes the values.
\end{proof}
Conversely, if $Ay$ is $t$-wise uniform, then $A$ is independent through $t$: a dependence among at most $t$ rows would make the corresponding parity of $Ay$ constant. The condition concerns the minimum weight of a nonzero vector in $\ker A\trans$, not the minimum distance of the image of $A$; in fact our images contain strings of constant weight.

A row with exactly three ones is the left-hand side of an equation in exactly three variables, the equations of Max-E3-LIN-2. The next lemma provides such matrices that are independent through a constant fraction of their size.

\begin{lemma}[Regular triples \leanverified]\label{lem:regular}
Let $L,n$ be positive integers and $d\ge0$ an integer with $1024L^2d\le n$. There is an $Ln\times3n$ binary matrix that is independent through $2d$ and has three parts of $n$ variables, one variable from each part in every row, and each variable in exactly $L$ rows. One may prescribe $L$ layers of $n$ rows each and require that every variable occur once in each layer.
\end{lemma}
\begin{proof}
For every layer and every part we choose an independent uniform permutation of $[n]$; the three permutations assign the variables to the rows of that layer. In a dependent set of rows every variable occurs an even number of times. So the set has even size $2j$ and uses at most $j$ variables from each part. We fix the rows and a set of $j$ variables in each part. If $r$ of the rows lie in one layer, their variables in one part all belong to the prescribed set with probability at most $(j/n)^r$, by sampling without replacement. Multiplying over layers and parts and taking a union bound gives, for $1\le j\le d$, the bound
\[
 \binom{Ln}{2j}\binom nj^3(j/n)^{6j}\le\left(\frac{e^5L^2j}{4n}\right)^j\le4^{-j}
\]
on the probability of a dependence of size $2j$. The sum over $j$ is less than one. Without the layers one can instead permute $Ln$ slots in each part, $L$ for each variable; the same estimate holds since $j$ variables occupy $Lj$ slots.
\end{proof}

This lemma gives existence, not a construction. For the stable-set application we also need deterministic constructions. They are obtained from expander graphs by the method of \citet*{SipserSpielman1996} and \citet*{Zemor2001}, as transposes of parity-check matrices of expander codes. We use the following statement, proved in \cref{app:expanders}.

\begin{lemma}\label{lem:explicit}\leanverifiedfor{except running time}
For every fixed integer $k\ge1$ there are constants $c>0$, $g\ge2$ and $D_1$ and, for every $i\ge0$, binary matrices $A_i$ with $m_i$ rows and $m_i/k$ columns, where $g^i\le m_i\le D_1g^i$, with exactly six ones in every row and exactly $6k$ ones in every column, which are independent through $2\lfloor cm_i\rfloor$. Their rows come with a fixed partition into blocks of $k$, and $A_i$ can be computed deterministically in time polynomial in $m_i$.
\end{lemma}

\subsection{Polynomial interpolation}\label{sec:rs}
The third source is polynomial interpolation, which yields Reed--Solomon codewords written in bits.

\begin{lemma}[Reed--Solomon strings \leanverified]\label{lem:rs}
Let $\F_{2^h}$ be a finite field with distinct nodes $v_1,\ldots,v_K$, let $\operatorname{bin}:\F_{2^h}\to\{0,1\}^h$ be a bijection, and let $b=(b_1,\ldots,b_K)$ be a fixed word over $\F_{2^h}$. If $P$ is a uniformly random polynomial over $\F_{2^h}$ of degree less than $k$, then the binary string $\big(\operatorname{bin}(P(v_i)+b_i)\big)_{i=1}^K$ of length $Kh$ is $k$-wise uniform.
\end{lemma}
\begin{proof}
By interpolation, the values of $P$ at any $k$ distinct nodes are independent and uniform, and adding the fixed symbols $b_i$ preserves this. Any $k$ bits of the string involve at most $k$ symbols, and within a uniform symbol the serialization $\operatorname{bin}$ is uniform. So the restriction to any $k$ bits is uniform.
\end{proof}
 \section{The base instance: Max-E3-LIN-2 with a fixed system matrix}\label{sec:base}
We now apply the rank lower bound, in the form of \cref{cor:distance}, to the first source and obtain the family of instances on which our applications rest. Let $A$ be a matrix as in \cref{lem:regular}. Its rows are the left-hand sides of $m=Ln$ equations over $\F_2$, each in exactly three variables. An instance of Max-E3-LIN-2 with system matrix $A$ is a right-hand side $b\in\F_2^m$, and an assignment $y$ violates $\wt(b+Ay)=\ham(b,Ay)$ equations.
We vary only $b$, and only within one translate $b_0+\operatorname{im}A$ at a time. The following theorem fixes the system matrix and then finds a translate on which every assignment violates many equations, for every right-hand side in the translate.

\begin{theorem}[Max-E3-LIN-2 with a fixed system matrix \leanverified]\label{thm:seed}
Let $0<\Delta<1/2$, and let $L$ be an integer with $L(1/2-\Delta)^2>3$. For every sufficiently large $n$ there are an $Ln\times3n$ matrix $A$ as in \cref{lem:regular}, with distinct rows and independent through $2d$ for some $d\ge n/(2048L^2)$, and a set $D$ of more than $\Delta m$ rows, where $m=Ln$, such that for every $T\subseteq D$,
\[
 \min_y\wt(\ind_T+Ay)=|T|.
\]
For $0<\eta\le|T|/m$ the nonnegative matrix indexed by $x,y\in\F_2^{3n}$,
\begin{equation}\label{eq:coset}
 M_{xy}=\frac{\wt(\ind_T+A(x+y))}{m}-\eta ,
\end{equation}
satisfies
\[
 \eta\exp(c_Lm\eta^{3/2})\le c_2\min\{\rankp M,(\psdr M)^2\}
\]
for some $c_L>0$ and an absolute constant $c_2>0$.
\end{theorem}
\begin{proof}
We take $d=\lfloor n/(1024L^2)\rfloor$ in \cref{lem:regular}, so $d=\Omega_L(m)$; for large $n$ also $d\ge n/(2048L^2)$, and a matrix with distinct rows exists since a repeated row would be a dependence of size two. For a uniform $b\in\F_2^m$ the probability that some $y$ has $\wt(b+Ay)\le\Delta m$ is at most
\[
 2^{3n}\exp\{-2m(1/2-\Delta)^2\}<1
\]
by the binomial tail bound and the choice of $L$; here $2L(1/2-\Delta)^2>3\log2$ would suffice. In a translate of $\operatorname{im}A$ with no vector of weight at most $\Delta m$, we choose a vector $\ind_D$ of minimum weight. If $\wt(\ind_T+Ay)<|T|$ for some $T\subseteq D$, then the support of $Ay$ meets $T$ in more than half of its own positions, hence meets $D$ in more than half of them, and $\ind_D+Ay$ has smaller weight than $\ind_D$. This contradicts minimality. The assignment $y=0$ attains $|T|$.

For independent uniform $x$ and $y$ we put $\phi(x)=\ind_T+Ax$ and $\psi(y)=Ay$. Their Hamming distance is the numerator in \cref{eq:coset}, and both are $2d$-wise uniform by \cref{lem:linear-maps}. \Cref{cor:distance} gives the two lower bounds.
\end{proof}
The matrix $M$ is the running example of \cref{ex:hamming} with $u_x=\ind_T+Ax$ and $v_y=Ay$, since $\wt(\ind_T+A(x+y))=\ham(\ind_T+Ax,Ay)$. The ordinary rank of the matrix in \cref{eq:coset} is at most $m+1$, by the affine formula in the proof of \cref{cor:distance}.

For a fixed $T$ we consider all right-hand sides $\ind_T+Ax$. Every one of them has minimum number of violated equations $|T|$, since changing $x$ only permutes the assignments. Suppose a formulation certifies, for all these right-hand sides, that at least $\eta m$ equations are violated; in the terms of \cref{sec:form}, it is a formulation of the minimum number of violated equations on these instances with guarantees $C=\eta m$ and $S=|T|$. Its slack matrix, divided by $m$, is exactly the matrix of \cref{eq:coset}, as in \cref{ex:hamming-chosen}, so \cref{thm:factorization} bounds the ranks of this matrix by the size of the formulation plus one. This gives two regimes on the same system matrix.

\begin{corollary}\label{cor:linked}\leanverified{}
For every $0<\Delta<1/2$ there is a sequence of system matrices $A$ and sets $D$ as in \cref{thm:seed} such that the following hold for linear and semidefinite formulations.
\begin{enumerate}[label=\textnormal{(\roman*)},leftmargin=*]
\item For $T=D$, certifying any fixed fraction $0<\eta\le\Delta$ of violated equations requires size $\exp(\Omega(m))$.
\item Fix $0<a<2/3$ and $0<\theta\le1$. For all sufficiently large $m$ in the sequence there is $T\subseteq D$ of size $\lfloor m^{1-a}\rfloor$ for which certifying the vanishing fraction $\eta=\theta|T|/m$ requires size $\exp(\Omega(m^{1-3a/2}))$.
\end{enumerate}
The system matrices and the sets $D$ are chosen before $a$ and $\theta$; the constants in the exponents may depend on the fixed parameters.
\end{corollary}
\begin{proof}
The claims follow from \cref{thm:factorization,thm:seed}. In (ii) any subset of $D$ of the stated size works. The prefactor $\eta=\Theta(m^{-a})$ costs only $O(\log m)$ in the logarithm, whereas $m\eta^{3/2}=\Theta(m^{1-3a/2})$.
\end{proof}

With $\Delta=1/2-\eps$ every instance in (i) has at most a $1/2+\eps$ fraction of satisfiable equations, while certifying the upper bound $1-\eps$ already requires exponential size; this is the counterpart of Håstad's theorem discussed in \cref{sec:intro-base}. This is a fixed list of unweighted equations with exactly three variables each and bounded occurrence; only the right-hand sides vary. In (ii) the fraction $|T|/m=\Theta(m^{-a})$ of equations that every assignment violates, and with it the certified fraction $\eta$, tends to zero, while the bound remains strongly exponential, for example $\exp(\Omega(m^{41/44}))$ at $a=1/22$; no change of the system matrix and no added satisfied equations are needed.

\subsection{Approximate factorizations are not enough}
Formulations need exact factorizations of their slack matrices (\cref{thm:factorization}). One may ask whether the exponential ranks of the base instance survive if the slack matrix is only approximated. They do not. Recall that a nonnegative matrix $Z$ is a \emph{multiplicative $\eps$-approximation} of a nonnegative matrix $M$ if $M\le Z\le(1+\eps)M$ entrywise.
We take $T=D$ and $\eta=\Delta/2$ in \cref{eq:coset}. Every entry is at least $\Delta/2$. Despite the exponential exact ranks, the matrix has multiplicative approximations of polynomial nonnegative rank.

\begin{proposition}\label{prop:approximate}\leanverified{}
Let $0\le\eta<\Delta$ and $\eps>0$. There is an integer $\ell$ such that for all $m$ and all binary vectors $u_x,v_y\in\{0,1\}^m$ at normalized distance at least $\Delta$, the matrix $M_{xy}=\ham(u_x,v_y)/m-\eta$ satisfies $M\le Z\le(1+\eps)M$ entrywise for a matrix $Z$ with $\rankp Z\le(\ell+1)(2m)^\ell$.
\end{proposition}
\begin{proof}
Let $p_{xy}=\ham(u_x,v_y)/m$, let $J$ be binomially distributed with parameters $\ell$ and $p_{xy}$, the number of disagreements among $\ell$ coordinates sampled independently and uniformly with replacement, and put
\[
 Z_{xy}=\E\Big(\frac J\ell-\eta\Big)_+=\sum_{i=0}^\ell\binom\ell i p_{xy}^i(1-p_{xy})^{\ell-i}\Big(\frac i\ell-\eta\Big)_+ .
\]
The matrices $p$ and $1-p$ have nonnegative rank at most $2m$: in each coordinate the two vectors can disagree, or agree, in two ways. Ranks multiply under entrywise products, so each of the $\ell+1$ terms has nonnegative rank at most $(2m)^\ell$. Since $\E J/\ell=p$, convexity and the Lipschitz property of the positive part give
\[
 0\le Z_{xy}-M_{xy}\le\E|J/\ell-p_{xy}|\le\frac1{2\sqrt\ell}.
\]
Every entry of $M$ is at least $\Delta-\eta$, so $\ell\ge(\eps(\Delta-\eta))^{-2}$ suffices.
\end{proof}
For the matrix of \cref{eq:coset} with $T=D$ and $\eta=\Delta/2$, the degree $\ell$ is fixed once $\eps$ is, so the rank is polynomial in $m$. Diagonal factors give the same statement for positive semidefinite rank. A formulation with a weaker certificate is a different formulation; once the certificate is fixed, every slack at a solution point must be realized exactly.
 \section{Proof of the approximation theorem}\label{sec:noise}
We restate \cref{thm:positive} for convenience.
\begin{restated}{thm:positive}[Approximation theorem \leanverified]
There are absolute constants $c_1,c_2>0$ with the following property. Let $Q:\{-1,1\}^m\to\psd^r$, $0<\rho<1$ and $d\ge1$. There is a matrix-valued polynomial $P:\{-1,1\}^m\to\mathbb S^r$ of degree at most $d$ whose values at all points of the cube are positive semidefinite, with
\[
 \nm{T_\rho Q-P}_{2,\frob}\le c_2r\exp\{-c_1\,d(1-\rho)^{3/2}\}\nm Q_{2,\op}.
\]
\end{restated}
We now prove \cref{thm:positive}: after noise, a positive semidefinite matrix-valued function on the cube is close to a positive semidefinite polynomial of low degree. The rank lower bound uses it for linear and semidefinite formulations alike: nonnegative factorizations need the case $r=1$ of nonnegative functions, positive semidefinite factorizations the general case, and the argument is the same for all $r$. The obvious approach is to take a square root of $T_\rho Q$, truncate it to low degree and square the result. This fails because the square root of a smooth matrix-valued function can have large high-degree parts. Instead we write $T_\rho Q$, up to a small positive semidefinite remainder, as $BB\trans$ for a matrix-valued function $B$ with many columns, and we make sure that $B$ itself is still smoothed by a fixed fraction of the noise. A smoothed function has a good low-degree approximation, and squaring this approximation gives the required positive semidefinite polynomial.

The construction of $B$ has two phases. The first phase spends half of the noise and produces a factorization whose error is small only in comparison with the function being factored. The second phase spends the other half of the noise in several steps and corrects the factorization at each step, which makes the error exponentially small. The decomposition and the correction follow ideas of \citet*[Section~3.1 and Appendix~A, revision~3]{KothariLin2026}; we track the mean-square error and the remaining noise explicitly.

We use the following notation. A \emph{matrix-valued function} is a function on the cube with values in real matrices of a fixed shape, not necessarily square. For a matrix-valued function $B$ of rectangular matrices write $\sq B=BB\trans$, and similarly $\sq{B+C}=(B+C)(B+C)\trans$. We write the noise operators as a semigroup in a time parameter, $\heat_u=T_{e^{-u}}$, so that $\heat_u\heat_v=\heat_{u+v}$, and we put $\nm Q_*=\nm Q_{2,\op}$. Matrix inequalities between matrix-valued functions hold pointwise in the Loewner order. The operator $\heat_u$ acts entrywise and preserves this order, and $\nm{\heat_uQ}_*\le\nm Q_*$ by convexity and the invariance of the uniform distribution under noise.

\subsection{Two lemmas and the proof of \texorpdfstring{\cref{thm:positive}}{Theorem 3.4}}
The first lemma provides the factorization just described; the number of columns of $H$ plays no role.

\begin{lemma}\label{lem:smooth}
There are absolute constants $b,D>0$ with the following property. Let $u>0$, let $p\ge2$ be a power of two, and let $Q$ be as in \cref{thm:positive} with $\nm Q_*\le1$. There are $a$ with $bu\le a\le u$, a matrix-valued function $H$ of real rectangular matrices and a matrix-valued function $R\succeq0$ with
\[
 \heat_uQ=\sq{\heat_aH}+R,\qquad \nm R_*\le e^{-p},\qquad \nm H_{4,\frob}\le\sqrt r\,2^{Dp}.
\]
\end{lemma}

The second lemma says that a noisy function is close to a polynomial of low degree in the fourth moment. It uses the fourth-power case of complex noise contraction \citep*{Weissler1979} and the Schwarz lemma.

\begin{lemma}\label{lem:fourth}
Let $0<\rho<1$, let $k\ge0$ be an integer and let $H$ be a function on the cube with values in a real Hilbert space. There is a polynomial $B$ of degree at most $k$ with
\[
 \nm{T_\rho H-B}_4\le e^{-(k+1)((1-\rho)/2)^{3/2}}\nm H_4 .
\]
\end{lemma}
\begin{proof}
The proof has two steps. We first show that a complex version of the noise operator does not increase the $L_4$ norm for parameters in a certain region of the unit disc, and then we map the unit disc analytically into this region and apply the Schwarz lemma. Since $H$ takes values in a finite-dimensional subspace, we may complexify it. For a complex number $z$ let $T_z$ multiply $\chi_S$ by $z^{|S|}$. We first show that $T_z$ does not increase the $L_4$ norm when $z=h+it$ satisfies $|z|<1$ and $4t^2\le3(1-|z|^2)^2$. By tensorization it suffices to check one coordinate, that is, functions $v+wx$ with vectors $v,w$ and a uniform sign $x$. The average of $\nm{v\pm zw}^4$ over the two signs is
\[
 (\nm v^2+|z|^2\nm w^2)^2+4(\operatorname{Re}(z\ip vw))^2,
\]
with the inner product linear in its second argument. Subtract this from the same expression at $z=1$. Using $|\ip vw|^2\le\nm v^2\nm w^2$, half of the difference is at least the quadratic form in $(\operatorname{Re}\ip vw,\operatorname{Im}\ip vw)$ with matrix
\[
 (1-|z|^2)\id+2\operatorname{diag}(1,0)-2(h,-t)\trans(h,-t).
\]
This matrix has trace $4(1-|z|^2)$ and determinant $3(1-|z|^2)^2-4t^2$, so it is positive semidefinite, and the difference is nonnegative.

Next we map the unit disc into this region. For $|w|<1$ let $v=((1+w)/(1-w))^{2/3}$, using the principal branch, and $z=(v-1)/(v+1)$. Since $(1+w)/(1-w)$ has positive real part, $|\arg v|<\pi/3$. Writing $z=h+it$, we have $1-|z|^2=4\operatorname{Re}v/|v+1|^2$ and $t=2\operatorname{Im}v/|v+1|^2$. Hence $|z|<1$, and $4t^2\le3(1-|z|^2)^2$ is equivalent to $|\operatorname{Im}v|\le\sqrt3\operatorname{Re}v$, that is, to $|\arg v|\le\pi/3$. So $z$ lies in the region above. The function $w\mapsto T_{z(w)}H$ is analytic, and $z(0)=0$. Modulo the subspace of polynomials of degree at most $k$ it has a zero of order at least $k+1$ at $w=0$, since only characters of degree at least $k+1$ survive and each carries a factor $z^{|S|}$. Its norm is at most $\nm H_4$ on the disc. Composing with any linear functional of norm one on the quotient space and applying the Schwarz lemma, the distance from $T_{z(w)}H$ to the polynomials of degree at most $k$ is at most $|w|^{k+1}\nm H_4$. For $z=\rho$ we have $w=(1-v')/(1+v')$ with $v'=((1-\rho)/(1+\rho))^{3/2}$, so $1-w\ge v'\ge((1-\rho)/2)^{3/2}$ and $|w|^{k+1}\le e^{-(k+1)(1-w)}$. The distance is attained in the finite-dimensional space; for real $H$ take real parts.
\end{proof}

\begin{proof}[Proof of \cref{thm:positive} from the two lemmas]
By homogeneity assume $\nm Q_*=1$; the case $Q=0$ is trivial. We put $u=-\log\rho$, so that $T_\rho=\heat_u$, and $\Lambda=d(1-\rho)^{3/2}$. Let $a,H,R$ be as in \cref{lem:smooth}, for a power of two $p$ chosen below, and put $G=\heat_aH$. We may take $b\le1$; then concavity gives $1-e^{-a}\ge1-e^{-bu}\ge b(1-\rho)$. We apply \cref{lem:fourth} to $H$, with the space of matrices under the Frobenius norm, the noise $e^{-a}$ and $k=\lfloor d/2\rfloor$. It gives a polynomial $B$ of degree at most $d/2$ with
\[
 \nm{G-B}_{4,\frob}\le\sqrt r\exp(Dp\log2-c'\Lambda)
\]
for an absolute $c'>0$. If $\Lambda$ is large, let $p$ be the largest power of two with $p\le c'\Lambda/(1+D\log2)$. Then $p=\Omega(\Lambda)$ and the right side is at most $\sqrt re^{-p}$. Since $\sq G\preceq\heat_uQ$, we have $\nm G_{4,\frob}^2=\nm{\tr\sq G}_2\le r$, and so $\nm B_{4,\frob}\le2\sqrt r$. By the Cauchy--Schwarz inequality,
\[
 \nm{\sq G-\sq B}_{2,\frob}\le\nm{G-B}_{4,\frob}\big(\nm G_{4,\frob}+\nm B_{4,\frob}\big)\le3re^{-p}.
\]
The polynomial $P=\sq B$ has degree at most $d$ and is positive semidefinite at every point. Since $\nm R_{2,\frob}\le\sqrt r\nm R_*\le\sqrt re^{-p}$, we get $\nm{T_\rho Q-P}_{2,\frob}\le4re^{-p}$, which is the claim. If $\Lambda$ is bounded, $P=0$ works after increasing the constant $c_2$, since $\nm{T_\rho Q}_{2,\frob}\le\sqrt r$.
\end{proof}

It remains to prove \cref{lem:smooth}, which occupies the rest of this section. \Cref{sec:expand} describes how a square evolves under one noise step, \cref{sec:relative} constructs a factorization with relative error, the first phase, and \cref{sec:correct} corrects it, the second phase.

\subsection{Expanding one noise step}\label{sec:expand}
We first describe how a square evolves under noise. Its conditional mean is again a sum of squares, indexed by sets of coordinates. When two noise steps are applied in succession, the index sets of the two expansions combine, and the way a combined index splits between the two steps follows a binomial distribution. The tails of this distribution let us discard columns while controlling the error in the positive semidefinite order.

We fix $u>0$ and $\sigma=e^{-u}$. Given $x$, let $y$ be obtained from $x$ by flipping each coordinate independently with probability $(1-\sigma)/2$, so that $\E[y_i\mid x]=\sigma x_i$. For a matrix-valued function $B$ and a set $S$ of coordinates define
\[
 F_{u,S}B(x)=\E\left[B(y)\prod_{i\in S}\frac{y_i-\sigma x_i}{\sqrt{1-\sigma^2}}\ \middle|\ x\right].
\]
The products in this formula form an orthonormal basis for the conditional distribution of $y$ given $x$, so $F_{u,S}B(x)$ is the coefficient of $B$ in this basis. Parseval's identity, applied to every linear combination of the rows of $B$, gives
\begin{equation}\label{eq:parse}
 \sum_S\sq{F_{u,S}B}=\heat_u\sq B,\qquad F_{u,\varnothing}B=\heat_uB .
\end{equation}
On a character $\chi_L$ the operator $F_{u,S}$ gives zero unless $S\subseteq L$, and otherwise $(1-\sigma^2)^{|S|/2}\sigma^{|L|-|S|}\chi_{L\setminus S}$. A direct computation on characters therefore shows, for $a,b>0$ and
\[
 \lambda=\frac{1-e^{-2a}}{1-e^{-2(a+b)}},
\]
that applying the step of length $a$ and then the step of length $b$ amounts to one step of length $a+b$:
\begin{equation}\label{eq:nested}
 F_{b,J}F_{a,I}B=
 \begin{cases}
 \lambda^{|I|/2}(1-\lambda)^{|J|/2}F_{a+b,I\cup J}B,&I\cap J=\varnothing,\\
 0,&\text{otherwise}.
 \end{cases}
\end{equation}
To verify \cref{eq:nested}, apply both sides to a character $\chi_L$. Both vanish unless $I$ and $J$ are disjoint subsets of $L$, and then the left side is $(1-e^{-2a})^{|I|/2}(1-e^{-2b})^{|J|/2}e^{-a(|L|-|I|)}e^{-b(|L|-|I|-|J|)}\chi_{L\setminus(I\cup J)}$. Since $\lambda(1-e^{-2(a+b)})=1-e^{-2a}$ and $(1-\lambda)(1-e^{-2(a+b)})=e^{-2a}(1-e^{-2b})$, this equals the right side.
For a fixed union $I\cup J$ of size $q$, the squared coefficients $\lambda^{|I|}(1-\lambda)^{|J|}$ are the probabilities of a binomial distribution. This gives the following tail bound. Let $k_1\ge0$ and $k_2>0$ be such that $h=\lambda-(k_1/k_2)(1-\lambda)>0$. Then
\begin{equation}\label{eq:tail}
 \sum_{|I|\le k_1,\ |J|>k_2}\sq{F_{b,J}F_{a,I}B}\preceq e^{-k_2h^2/2}\heat_{a+b}\sq B .
\end{equation}
Indeed, for a fixed union of size $q$ the squared coefficients in \cref{eq:nested} sum over the admissible splittings to at most $\Pr[Z\ge\mu]$, where $Z\sim\operatorname{Bin}(q,1-\lambda)$ counts $|J|$ and $\mu=\max(k_2,q-k_1)$. Since $q\le\mu+k_1$ and $\mu\ge k_2$, we have $\E Z\le(1-h)\mu$. The exponential Markov inequality with parameter $-\log(1-h)$ bounds the probability by $\exp(\mu(\log(1-h)+h))\le e^{-\mu h^2/2}\le e^{-k_2h^2/2}$. Summing over the unions with \cref{eq:parse} gives \cref{eq:tail}. Multiplying the columns belonging to each $I$ by a scalar of absolute value at most one does not affect this bound.

We also need to add noise to a square without destroying such tail bounds. The matrix-valued function $\heat_c\sq B$ is the square of the matrix-valued function obtained by placing the translates $B(xz)$ side by side, each scaled by the square root of the probability of the flip pattern $z$; here $xz$ is the coordinatewise product. Since $F_{u,J}(B(\cdot\,z))(x)=\chi_J(z)(F_{u,J}B)(xz)$, the squared tails of this concatenation are obtained from the squared tails of $B$ by applying $\heat_c$.

\subsection{A first factorization with relative error}\label{sec:relative}
We write $p=2^\ell$ and choose an absolute constant $K$ so large that the numbers
\[
 \epsilon_i=\exp\left(-\frac{K2^i}{8i^4}\right),\qquad i\ge1,
\]
satisfy $\sum_{i\ge1}2^i\epsilon_i\le1/100$; this is possible by dominated convergence, since the sum is finite already at $K=1$. We first describe one step, which turns a positive semidefinite matrix-valued function $W$ and a time $v>0$ into a square plus smaller errors. We put $v_i=v2^i/(2p)$ for $0\le i\le\ell$, so that $v_0=v/(2p)$ and $v_\ell=v/2$. We split
\begin{equation}\label{eq:split}
 \heat_vW=\sq B+\sum_{i=0}^\ell\heat_{v-v_i}E_i
\end{equation}
with positive semidefinite matrix-valued functions $E_i$ satisfying
\begin{equation}\label{eq:errors}
 \nm{E_0}_*\le\tfrac2{\sqrt{27}}\nm W_*,\qquad E_0\preceq\heat_{v_0}W,\qquad
 E_i\preceq\epsilon_i\heat_{v_i}W\quad(i\ge1).
\end{equation}
The matrix-valued function $B$ is obtained by adding noise for time $v/2$, as at the end of the previous subsection, to the side-by-side arrangement of the matrix-valued functions $c_SF_{v/2,S}W^{1/2}$ with $|S|\le Kp$ and scalars $0\le c_S\le1$. The split is built in $\ell+1$ steps: a first step for the time $v_0$, which separates the error $E_0$, and $\ell$ doubling steps, each of which doubles the elapsed time and discards the indices of large size into the error $E_i$.

We begin with the first step. By the conditional variance formula, $\heat_{v_0}W=\sq{\heat_{v_0}W^{1/2}}+E_0$, where $E_0(x)$ is the conditional covariance of $W(y)^{1/2}$ given $x$. A covariance is at most the second moment about any constant, so $E_0(x)\preceq\E[(W(y)^{1/2}-t\id)^2\mid x]$ for every $t>0$, which may depend on $x$. For $z\ge0$ we have $(z-t)^2\le t^2+z^4/(27t^2)$; this follows from $z(z+6t)(z-3t)^2\ge0$. Applying this to the eigenvalues of $W(y)^{1/2}$ and minimizing in $t^2$ gives
\[
 \nm{E_0(x)}_{\op}\le\tfrac2{\sqrt{27}}\big(\heat_{v_0}(\nm W_{\op}^2)(x)\big)^{1/2},
\]
where the case of a vanishing right side follows by a limit. Squaring and averaging gives the first bound in \cref{eq:errors}, and $E_0\preceq\heat_{v_0}W$ holds because a covariance is at most the second moment.

Next come the doubling steps. For $i=1,\ldots,\ell$ we apply \cref{eq:parse} to the square kept so far, for the additional time $v_{i-1}$; the total time is then $v_i=2v_{i-1}$. By \cref{eq:nested}, the matrix-valued functions belonging to each combined index $S$ are scalar multiples of $F_{v_i,S}W^{1/2}$. We combine them into one matrix-valued function, using the square root of the sum of the squared multipliers; by the binomial formula and induction this sum is at most one. Now keep only the indices with $|S|\le A_i$, where $A_i=K2^ii/(i+1)$ and $A_0=0$, and let $E_i$ be the square of the discarded part. A discarded index $S$ came from an earlier index of size at most $A_{i-1}=(1-1/i^2)A_i/2$. In \cref{eq:nested} with $a=b=v_{i-1}$ we have $\lambda=1/(1+e^{-2v_{i-1}})\ge1/2$, so the squared multiplier of $S$ is the probability that a binomial variable with parameters $|S|$ and $\lambda$ is at most $(1-1/i^2)$ times its mean. By the exponential Markov inequality applied to $e^{-\tau Z}$ with $\tau=-\log(1-1/i^2)$, and by a limit at $i=1$, this probability is at most $\exp(-|S|\lambda/(2i^4))\le\epsilon_i$. This proves \cref{eq:errors}. The remaining time $v/2$ is applied to the kept square as described above, which proves \cref{eq:split}.

Finally, we apply the step recursively. A node of the recursion is a pair $(W,v)$ and represents the matrix-valued function $\heat_vW$; the root is $(Q,u/2)$, and the children of $(W,v)$ are the pairs $(E_i,v-v_i)$ from \cref{eq:split}. A node is a leaf if it has depth $64p$ or if $v\le e^{-10000}u/2$. We place the factors $B$ of all internal nodes side by side to obtain a matrix-valued function $A'_0$. Then $Q_0=\heat_{u/2}Q$ satisfies
\begin{equation}\label{eq:initial}
 0\preceq Q_0-\sq{A'_0}\preceq\delta_0Q_0+\gamma_0\id,\qquad \delta_0=e^{-1}/20,\qquad \nm{\gamma_0}_2\le e^{-40p},
\end{equation}
where $\gamma_0\ge0$ is a scalar function on the cube. Indeed, $Q_0-\sq{A'_0}$ is the sum of the matrix-valued functions represented by the leaves. By \cref{eq:errors} and $\sum_i\epsilon_i\le1/100$, the norms $\nm\cdot_*$ of the children of a node sum to at most $(2/\sqrt{27}+1/100)\nm W_*<\nm W_*/2$. Hence the leaves at depth $64p$ have total norm at most $2^{-64p}\le e^{-40p}$, and the pointwise sum of their operator norms can serve as $\gamma_0$. For the remaining leaves give a step to a child of type $i$ the weight $2^i$. On the path to such a leaf the time decreases from $u/2$ below $e^{-10000}u/2$, and a step of type $i$ multiplies it by $1-2^i/(2p)$, where $-\log(1-2^i/(2p))\le2^i/p$. So the total weight of the path is at least $10000p$. By \cref{eq:errors}, the children of a node, weighted in this way, represent a matrix-valued function of at most $1.01\heat_vW$. The leaves below a child represent at most the matrix-valued function of that child, and the internal nodes at each depth together represent at most $Q_0$. Distributing the weight of each early leaf over its path therefore bounds the early leaves by $(64\cdot1.01/10000)Q_0\preceq\delta_0Q_0$.

\subsection{The second phase: reducing the error}\label{sec:correct}
The second phase repeatedly uses the following observation about matrices. Suppose $S=\sq A+R$ with $0\preceq R\preceq\delta S+\gamma\id$, where $0<\delta\le1/2$ and $\gamma\ge0$. Then there is a rectangular matrix $V$, obtained from $A$ by appending columns and applying a correction, with
\begin{equation}\label{eq:change}
 \sq V=S,\qquad \sq{V-(A\mid0)}\preceq8\delta R+6(\gamma/\delta)\id .
\end{equation}
To see this, let $Z=(A\mid\sqrt{\gamma/\delta}\,\id)$ and $C=\sq Z$. Since $R\preceq\delta C+\delta R$ and $\delta\le1/2$, we have $R\preceq2\delta C$. On the range of $C$ we put $\Psi=(\gamma/\delta)C^{-1}$ and $\Phi=C^{-1/2}RC^{-1/2}$, so that $0\preceq\Phi\preceq2\delta\id$ and $0\preceq\Psi\preceq\id$, and we set
\[
 V=C^{1/2}(\id+\Phi-\Psi)^{1/2}C^{-1/2}Z,
\]
extended by zero on the kernel of $C$. On the range of $C$ the matrix under the square root equals $C^{-1/2}SC^{-1/2}$, and $S$ vanishes on the kernel of $C$, so $\sq V=S$. By functional calculus for $\Phi-\Psi$ and the bounds on $\Phi$ and $\Psi$,
\[
 (\sqrt{\id+\Phi-\Psi}-\id)^2\preceq(\Phi-\Psi)^2\preceq2\Phi^2+2\Psi^2\preceq4\delta\Phi+2\Psi .
\]
Consequently $\sq{V-Z}\preceq4\delta R+2(\gamma/\delta)\id$, and $\sq{X+Y}\preceq2\sq X+2\sq Y$ with $X=V-Z$ and $Y=Z-(A\mid0)$ gives \cref{eq:change}.

It remains to allocate the remaining noise. The second phase spends the remaining time $u/2$ in $\ell$ steps of increasing length. For $1\le j\le\ell$ put
\[
 t_j=\frac{2^{j/2}}{\sum_{i=1}^\ell2^{i/2}},\qquad b_j=\frac{ut_j}2,\qquad L_j=Dp\,t_j(1+\sqrt{t_j}),\qquad \delta_j=\frac{e^{-2^j}}{20},
\]
where $D$ is an absolute constant fixed below. Note that $t_j\ge(1-1/\sqrt2)\sqrt{2^j/p}$ and that $\sum_jb_j=u/2$. For a matrix-valued function $B$ let $\mathcal H_j(B)=\sum_{|J|>L_j}\sq{F_{b_j,J}B}$ be its square tail at step $j$. Starting from \cref{eq:initial}, we define matrix-valued functions $Q_j$, $A'_j$ and $R_j$ with $Q_j=\sq{A'_j}+R_j$ as follows. We apply \cref{eq:change} to $Q_{j-1}=\sq{A'_{j-1}}+R_{j-1}$, obtaining $V_j$, and put
\[
 Q_j=\heat_{b_j}Q_{j-1},\qquad A'_j=\big(F_{b_j,J}V_j\big)_{|J|\le L_j},\qquad R_j=\mathcal H_j(V_j),
\]
where the middle matrix-valued function places the listed matrix-valued functions side by side. By \cref{eq:parse}, $Q_j=\sq{A'_j}+R_j$, and $Q_\ell=\heat_uQ$.

We claim that $\mathcal H_j(A'_{j-1})\preceq\delta_{j-1}^2Q_j$. For $j\ge2$, apply \cref{eq:tail} with times $b_{j-1},b_j$ and cutoffs $k_1=L_{j-1}$, $k_2=L_j$. Using $1-e^{-2b}\le2b$ and $e^{2a}-1\ge2a$ we get $(1-\lambda)/\lambda\le b_j/b_{j-1}=\sqrt2$, and therefore
\[
 h\ge\lambda\frac{(1-2^{-1/4})\sqrt{t_j}}{1+\sqrt{t_j}}\ge\frac{\sqrt{t_j}}{32},\qquad \frac{L_jh^2}2\ge\frac{D2^j}{25000}.
\]
Since $\heat_{b_{j-1}+b_j}\sq{V_{j-1}}=Q_j$, a sufficiently large $D$ gives the claim. For $j=1$ apply \cref{eq:tail} at each internal node of the recursion, with $a=v/2$, $k_1=Kp$, $b=b_1$ and $k_2=L_1$, keeping track of the noise of time $v/2$ added to that node. Since $v>e^{-10000}u/2$, we have $(1-\lambda)/\lambda\le2e^{10000}t_1$, and $D\ge4Ke^{10000}$ ensures $h\ge\lambda/2\ge(2+4e^{10000})^{-1}$. Each node then contributes at most $e^{-c_*D\sqrt p}\heat_{v+b_1}W$ for an absolute $c_*>0$, and the nodes at each of the at most $64p$ depths contribute at most $e^{-c_*D\sqrt p}Q_1$ together. Increasing $D$ so that $64pe^{-c_*D\sqrt p}\le\delta_0^2$ for all $p\ge2$ proves the claim.

Now write $\delta=\delta_{j-1}$ and $\gamma=\gamma_{j-1}$. The tail of $V_j$ is at most twice the tail of $(A'_{j-1}\mid0)$ plus twice the tail of the difference, and the tail of a matrix-valued function is at most its noisy square by \cref{eq:parse}. With the claim and \cref{eq:change},
\begin{align*}
 R_j&\preceq2\delta^2Q_j+2\heat_{b_j}\big(8\delta R_{j-1}+6(\gamma/\delta)\id\big)\\
 &\preceq18\delta^2Q_j+(16\delta+12/\delta)(\heat_{b_j}\gamma)\id\preceq\delta_jQ_j+\gamma_j\id,
\end{align*}
where we used $R_{j-1}\preceq\delta Q_{j-1}+\gamma\id$, the identity $\delta_j=20\delta^2$, and the definition $\gamma_j=(20/\delta)\heat_{b_j}\gamma$. Since $\heat_{b_j}$ does not increase the $L_2$ norm, $\nm{\gamma_\ell}_2\le\prod_{j=1}^\ell(20/\delta_{j-1})\,e^{-40p}=400^\ell e^{p-1}e^{-40p}\le e^{-33p}$. As $\nm{Q_\ell}_*\le1$, we obtain $\nm{R_\ell}_*\le\delta_\ell+e^{-33p}\le e^{-p}$.

It remains to show that the final factor is smooth. We use the identity
\[
 F_{b_\ell,J}V_\ell=(1+e^{-b_\ell})^{|J|/2}\heat_{b_\ell/2}F_{b_\ell/2,J}V_\ell,
\]
which holds because, by the formula for $F_{u,S}$ on characters in \cref{sec:expand}, both sides map a character $\chi_L$ with $J\subseteq L$ to $(1-e^{-2b_\ell})^{|J|/2}e^{-b_\ell(|L|-|J|)}\chi_{L\setminus J}$, and both vanish on the other characters.
Consequently $A'_\ell=\heat_{b_\ell/2}H$, where $H$ consists of the matrix-valued functions $(1+e^{-b_\ell})^{|J|/2}F_{b_\ell/2,J}V_\ell$ with $|J|\le L_\ell$. These satisfy $\sq H\preceq2^{L_\ell}\heat_{b_\ell/2}Q_{\ell-1}$, and hence $\nm H_{4,\frob}^2=\nm{\tr\sq H}_2\le r2^{2Dp}$. Finally $b_\ell/2\ge(1-1/\sqrt2)u/4$, so $a=b_\ell/2$ satisfies $bu\le a\le u$ for an absolute $b>0$, and $\heat_uQ=Q_\ell=\sq{\heat_aH}+R_\ell$. This proves \cref{lem:smooth}.\hfill$\square$
 \section*{AI use statement}
Generative AI was used extensively in this work. The original lower bound argument was collaboratively developed by multiple AI agents working in a shared workspace under the direction of and in close interaction with the authors; the agents included Claude Opus 5.5
(Anthropic), Claude Fable 5.2 (Anthropic), GPT-6.2 Astra and GPT-6.3 Astra (OpenAI). The Lean
formalization was developed by AI agents and replayed independently by a further agent.
The first version of the manuscript was drafted with the help of Claude Opus 5.5
from the audited arguments and the formalization, and the authors edited and reviewed its
mathematical arguments and formal statements. The authors then edited the text heavily and rewrote large parts of it in their own style. The authors take responsibility for the final content, including
material developed with the aid of generative AI.

\section*{Acknowledgments}
This research was conducted in the context of the Agentic AI in Mathematics (EF-LiOpt-3) project
at the Berlin Mathematics Research Center MATH$^+$ (EXC-2046/2, project ID 390685689), funded by
the Deutsche Forschungsgemeinschaft (DFG, German Research Foundation) under Germany's Excellence
Strategy. This work has been partially supported by OpenAI's Academic Researchers program.

\appendix
\section{Constraint satisfaction problems}\label{app:csp}
This appendix proves \cref{thm:intro-csp}. All four parts are direct consequences of the base instance, \cref{thm:seed} with $T=D$: in each part the slack matrix, at suitable instances and solutions, is a positive multiple of the shifted Hamming matrix \cref{eq:coset}, and no argument with selected solutions is needed. Each part chooses guarantees $(C,S)$, checks that the instances given by the base instance are sound, and identifies the slack matrix, restricted to these instances and to suitable solutions, with the matrix of \cref{eq:coset} up to a positive factor.

\subsection{The common setting}
We fix $0<\Delta<1/2$, and let $A$ and $D$ be as in \cref{thm:seed} with $T=D$, so $A$ is the system matrix of $m=Ln$ equations on $3n$ variables, each in exactly three variables. For $x\in\F_2^{3n}$ put $b_x=\ind_D+Ax$, and for a right-hand side $b$ and an assignment $y$ let $\operatorname{viol}(b,y)=\wt(b+Ay)$ be the number of violated equations. By \cref{thm:seed}, every assignment violates at least $|D|>\Delta m$ equations of $b_x$, for every $x$. For a fixed $0<\eta\le\Delta$ let
\[
 M_{xy}=\frac{\operatorname{viol}(b_x,y)}{m}-\eta .
\]
Since $\operatorname{viol}(b,y)=\wt(b+Ay)=\ham(b,Ay)$, this is the running example of \cref{ex:hamming} with $u_x=b_x$ and $v_y=Ay$, and it is the matrix of \cref{eq:coset}, whose two factorization ranks are exponential in $m$ when $\eta$ is fixed. In each part below the slack matrix $\Sigma$ of the problem, at suitable sound instances $f_x$ and solutions $w_y$, satisfies $\Sigma_{f_xw_y}=mM_{xy}$. By \cref{thm:factorization}, a formulation of size $q$ with the guarantees in question gives $\rankp M\le q+1$ and $\psdr M\le q+1$, so $q=\exp(\Omega(m))$ by \cref{thm:seed}. Factors then follow as explained in \cref{rem:factors}. Each part below chooses its own values of $\Delta$ and $\eta$ from its guarantees. If the guarantees of all four parts are fixed at once, we take for $A$ and $D$ the largest of the four values of $\Delta$. Since $|D|>\Delta m$, each part remains sound, and its value of $\eta$ is still at most $\Delta$. So one matrix $A$ serves all four parts, and $\kappa$ is the smallest of the four exponents.

\subsection{Max-E3-LIN-2}
The instances are the right-hand sides $b\in\F_2^m$ for the fixed system matrix $A$, the solutions are the assignments $y\in\F_2^{3n}$, and the value of $y$ is the number of satisfied equations $m-\operatorname{viol}(b,y)$. Every instance has $m$ constraints.

Let $\frac12<s\le c<1$, and take $\Delta=1-s$ and $\eta=1-c$, so that $0<\eta\le\Delta<\frac12$. On the rows $b_x$ we have $\OPT_{b_x}=m-|D|<(1-\Delta)m=sm$, so these instances are sound for the guarantees $(c,s)$. The slack of $y$ is
\[
 cm-m+\operatorname{viol}(b_x,y)=m\Big(\frac{\operatorname{viol}(b_x,y)}m-\eta\Big)=mM_{xy}.
\]
This proves part (i) for the guarantees $(c,s)$, with an exponent proportional to $m=Ln$. Given a factor $1\le\alpha<2$, we choose $\frac12<s<1/\alpha$ and $c=\alpha s$; a formulation within factor $\alpha$ has the guarantees $(c,s)$.

Factor two cannot be improved in this setting, already for linear programs with $9m$ inequalities. Introduce variables $\mu_j(\sigma)\ge0$ for every equation $j$ and every assignment $\sigma$ of its three variables, with $\sum_\sigma\mu_j(\sigma)\le1$ for every $j$. Represent $y$ by the indicators of its local assignments, and let the objective of $b$ count the mass on local assignments that satisfy their equation. The values at the assignments are exact, the maximum over the feasible region is at most $m$, and every right-hand side has $\OPT_b\ge m/2$ because a uniformly random assignment satisfies every equation with probability $1/2$.

\subsection{Max-3-SAT}
For an equation $j$ and an assignment $\sigma$ of its three variables, let $C_{j,\sigma}$ be the clause stating that the variables of $j$ do not take the values $\sigma$. It is a disjunction of three literals on distinct variables. There are $8m$ such clauses, and an instance is a set $W$ of them, equivalently a zero-one weight vector, with $|W|$ constraints. The value of $y$ is the number of clauses in $W$ that $y$ satisfies.

For a right-hand side $b$ let $W_b$ consist of the clauses $C_{j,\sigma}$ for which $\sigma$ violates equation $j$; there are four for each equation, so $|W_b|=4m$. If $y$ satisfies equation $j$, all four of its clauses are satisfied; otherwise exactly the clause with $\sigma$ equal to the values of $y$ fails. Hence the value of $y$ on $W_b$ is $4m-\operatorname{viol}(b,y)$, and $\OPT_{W_{b_x}}=4m-|D|$.

Let $\frac78<s\le c<1$, and take $\Delta=4(1-s)$ and $\eta=4(1-c)$, so that $0<\eta\le\Delta<\frac12$. Then $\OPT_{W_{b_x}}<4m-\Delta m=s|W_{b_x}|$, so these instances are sound, and the slack of $y$ is $4cm-4m+\operatorname{viol}(b_x,y)=mM_{xy}$. This proves part (ii) for the guarantees $(c,s)$; for a factor $1\le\alpha<8/7$ choose $\frac78<s<1/\alpha$ and $c=\alpha s$. The instances used have exactly $4m$ clauses, so the bound applies equally to unweighted Max-3-SAT with $4m$ clauses on these scopes.

Factor $8/7$ cannot be improved here: the formulation above, with the objective counting for each clause the mass on the local assignments of its scope that satisfy it, has maximum at most $|W|$, while a random assignment satisfies each clause of $W$ with probability $7/8$.

\subsection{Stable set and vertex cover on the conflict graph}
The \emph{conflict graph} $G$ of the system has a vertex $(j,\sigma)$ for every equation $j$ and every assignment $\sigma$ of its variables. Two distinct vertices are adjacent if they belong to the same equation or give different values to a common variable. This is the graph of the reduction of \citet*{FeigeGoldwasserLovaszSafraSzegedy1996}, with all eight local assignments kept. It has $8m$ vertices, and since each variable occurs in $L$ equations the maximum degree is at most $8+24L$. The graph is fixed; only the weights vary.

For an assignment $y$ the local assignments $I_y=\{(j,y|_j)\}$ form a stable set. Conversely, every stable set is contained in some $I_y$: its vertices assign consistent values to the variables they mention, and we may extend these values arbitrarily. For a right-hand side $b$ let $W_b$ be the set of the $4m$ vertices $(j,\sigma)$ for which $\sigma$ satisfies equation $j$. Then $|I_y\cap W_b|=m-\operatorname{viol}(b,y)$, and every stable set $I$ has $|I\cap W_b|\le\max_y(m-\operatorname{viol}(b,y))$. In particular the optimum on $W_{b_x}$ is $m-|D|$.

For stable set we use the constant guarantees $C=cm$ and $S=sm$ with $\frac12<s\le c<1$, the weights $W_{b_x}$, which are sound since $m-|D|<sm$ for $\Delta=1-s$, and the stable sets $I_y$. The slack of $I_y$ is $cm-|I_y\cap W_{b_x}|=cm-m+\operatorname{viol}(b_x,y)$, as for Max-E3-LIN-2. On sound weights a formulation within factor $\alpha$ certifies at most $\alpha sm$, so part (iii) follows for every $\alpha<2$ as part (i).

For vertex cover, recall that the complement of a stable set is a vertex cover, and conversely. The covers $V\setminus I_y$ have weight $|W_b|-|I_y\cap W_b|=3m+\operatorname{viol}(b,y)$ on $W_b$, and every cover has weight at least $4m-(m-|D|)=3m+|D|$ on $W_{b_x}$. We use the constant guarantees $C=cm$ and $S=sm$ for minimization, with $3<c\le s<\frac72$. With $\Delta=s-3$ the weights $W_{b_x}$ are sound, since their optimum is $3m+|D|>sm$. With $\eta=c-3$ the slack of the cover $V\setminus I_y$ is $3m+\operatorname{viol}(b_x,y)-cm=mM_{xy}$. A formulation within factor $\alpha$ certifies at least $sm/\alpha$ on sound weights, so it has these guarantees if $\alpha c\le s$. Every $\alpha<7/6$ admits such $c$ and $s$. This proves part (iv).

Vertex cover with zero-one weights on $G$ is the same problem as set cover with sets of frequency two, taking the edges as elements and the vertex stars as sets, and as hitting all pairs of a fixed family. The solutions and their points correspond exactly, so the same bounds hold for these problems.

\begin{remark}[Comparison with earlier work]\label{rem:csp-comparison}
\citet*{KothariLin2026} prove $\exp(\Omega(n/\log^2n))$ lower bounds for semidefinite formulations of Max-E3-LIN-2 with guarantees $(1-\eps,\frac12+\eps)$ and of Max-3-SAT with guarantees $(1-\eps,\frac78+\eps)$, among other predicates, for instances whose scopes vary. \Cref{thm:intro-csp} has a linear exponent and a fixed system matrix: a formulation needs to handle only the right-hand sides, or the weights, of one list of scopes. For vertex cover on fixed graphs \citet*{BazziFioriniPokuttaSvensson2019} prove superpolynomial lower bounds at every factor below two, which is a stronger factor and a weaker size bound than part (iv). \Cref{thm:intro-stable} gives every fixed factor for stable set.

The Lean theorems for this appendix, including the two formulations at the thresholds, are listed in \cref{sec:verification}. They use the formulation complexities of \citet*{Pokutta2026core}.
\end{remark}
 \section{Stable set and knapsack}\label{app:stable}
The conflict graph of \cref{app:csp} gives lower bounds only below factor two, because a random assignment satisfies half of the equations. To reach every fixed factor we group the equations into blocks of a constant size $k$ and give positive weight only to local assignments that satisfy a whole block. A random assignment then satisfies a whole block with probability $2^{-k}$, while a suitable shift of the right-hand sides makes every assignment satisfy few blocks. The argument follows the pattern of \cref{sec:chosen}: the row strings $u+Ax$ and the column strings $Ay$ come from a sparse matrix (\cref{lem:regular,lem:explicit}), the selected solutions are stable sets $I_y$ of local assignments, and the slack of $I_y$ counts the blocks on which the row string agrees with $Ay$, a block version of the running example.

\subsection{Model and results}
Let $G=(V,E)$ be a fixed graph. For every $W\subseteq V$ and every stable set $I$ of $G$ put
\[
 f_W(I)=|I\cap W|,\qquad b_G(W)=\max_I f_W(I).
\]
The instances are the sets $W$, that is, zero-one weights, and the feasible solutions are the stable sets. A formulation at factor $\alpha\ge1$ consists of a feasible region $P$, a point $p_I\in P$ for each stable set and an affine function $L_W$ for each $W$, with
\begin{equation}\label{st:model}
 L_W(p_I)=f_W(I)\quad\text{for all }W,I,\qquad
 L_W(p)\le \alpha\,b_G(W)\quad\text{for all }W\text{ and }p\in P.
\end{equation}
We write $\fc_{\rm LP}(G,\alpha)$ for the least number of inequalities of a polyhedron $P$ with this property and $\fc_{\rm SDP}(G,\alpha)$ for the least matrix order of a semidefinite one. At $\alpha=1$ the linear case is the fixed-graph model of \citet*[Definition~2.10]{BraunFioriniPokutta2016}.

\begin{theorem}[Every fixed factor \leanverifiedfor{except running time}]\label{st:main}
For every fixed $\alpha\ge1$ there are $c>0$, $D$ and $N_0$ such that for every $N\ge N_0$ there is a graph $G$ on $N$ vertices of maximum degree at most $D$ with
\[
 \exp(cN)\le\fc_{\rm SDP}(G,\alpha)\le\fc_{\rm LP}(G,\alpha).
\]
For fixed $\alpha$ the graphs can be constructed deterministically in polynomial time.
\end{theorem}
We prove \cref{st:main} in \cref{st:proof}, in three steps. A shift of the right-hand sides makes every assignment agree with few blocks (\cref{st:shift}). A graph of local block assignments turns stable sets into partial assignments and zero-one weights into right-hand sides (\cref{st:graphdef,st:stable}). Finally \cref{thm:chosen}, applied to the slack that counts agreeing blocks, gives the bound (\cref{st:transfer}).

\begin{remark}[Optimality and the degree bound]\label{st:optimal}
The exponent is optimal up to the constant: the simplex on the stable sets has at most $2^N$ inequalities and is an exact formulation. The degree bound must depend on $\alpha$: a greedy colouring with $D+1$ colours shows $b_G(W)\ge|W|/(D+1)$ for every $W$, so the cube $[0,1]^V$ achieves factor $D+1$.
\end{remark}

We write $\stab(G)=\operatorname{conv}\{\ind_I:I\text{ stable in }G\}$, and $\xc$ and $\xcS$ for the least sizes of linear and semidefinite extensions. An exact extension of $\stab(G)$ gives a formulation at $\alpha=1$, choosing one preimage of each vertex and composing each objective with the projection.

\begin{theorem}[Exact consequences \leanverifiedfor{except running time}]\label{st:exact}
There are constants $D,c>0$ and, for every sufficiently large $N$, a graph $T$ on $N$ vertices of maximum degree at most $D$ with the following properties.
\begin{enumerate}[label=\textnormal{(\roman*)},leftmargin=*]
\item $\xc(\stab(T))\ge\xcS(\stab(T))\ge\exp(cN)$.
\item For every integer $\ell\ge0$, let $T^\sim$ be obtained by replacing each edge of $T$ by a path with $2\ell+3$ edges. Then $\fc_{\rm LP}(T^\sim,1)\ge\fc_{\rm SDP}(T^\sim,1)\ge\exp(cN)$.
\item There is a $0/1$ knapsack polytope $K$ with positive integer item sizes and $m=2N+|E(T)|$ items such that $\xc(K)\ge\xcS(K)\ge\exp(cm/(2+D))$.
\end{enumerate}
The graphs $T$ and the item sizes of $K$ can be computed deterministically in time polynomial in $N$.
\end{theorem}
The exponent in (ii) counts the vertices of the template $T$, not of its subdivision. Part (ii) proves the Sparse Graph Conjecture of \citet*[Conjecture~5.1]{BraunFioriniPokutta2016}. We make no claim about approximate formulations of knapsack.

Parts (i) and (iii) give explicit $0/1$-polytopes whose linear and semidefinite extension complexities are exponential in the dimension: $\stab(T)$ has dimension $N$, and $K$ has dimension $m$. Counting shows that most $0/1$-polytopes have this property, for linear \citep*{Rothvoss2013} and for semidefinite extensions \citep*{BrietDadushPokutta2015}. The strongest explicit bound we know of was $2^{\Omega(N/\log N)}$ for linear extensions \citep*{GoosJainWatson2018}, and for semidefinite extensions the explicit bounds we know of have exponents that are polynomially smaller than the dimension, for example $2^{\Omega(\sqrt N)}$ for the perfect matching polytope with $N$ edge variables \citep*{OpenAI2026matching}.

\begin{remark}[Earlier work]\label{st:earlier}
\citet*[Theorem~1]{GoosJainWatson2018} obtained $2^{\Omega(N/\log N)}$ for exact linear extensions on explicit bounded-degree graphs. They already use binary objectives and a graph whose vertices are local assignments, with edges for inconsistency; our graphs are different, and we do not address their conjectured linear exponent for their family. The model in \cref{st:model} differs from the uniform model of \citet*[Example~3.10]{BraunPokuttaZink2019}, in which the graph varies.
\end{remark}

\subsection{Blocks of equations and a shift}\label{st:blocks}
A random assignment agrees with the right-hand side on a fixed block of $k$ equations with probability $2^{-k}$. We want every assignment to agree with few blocks, for all right-hand sides that we use, and achieve this by shifting the right-hand sides by a suitable vector $u$. We fix an integer $k\ge4\alpha$ and partition the $m=kb$ coordinates of $\F_2^m$ into $b>0$ disjoint blocks of size $k$. For vectors $z,z'$ let $g(z,z')$ be the number of blocks on which they agree in every coordinate. Let $A$ be a binary $m\times v$ matrix with $v\le b$.

\begin{lemma}[A shift \leanverified]\label{st:shift}
There is $u\in\F_2^m$ such that for all $x,y\in\F_2^v$,
\[
 \alpha\,g(u+Ax,Ay)\le b/2.
\]
\end{lemma}
\begin{proof}
We put $r=\lfloor2b/k\rfloor+1$. For a fixed vector $Az$ and a fixed set of $r$ blocks, agreement on these blocks fixes $rk$ bits of $u$. Counting all $2^v$ assignments and at most $2^b$ sets of blocks, a uniform $u$ agrees with some $Az$ on at least $r$ blocks with probability at most $2^{v+b-rk}<1$. We choose any other $u$. Then $g(u+Ax,Ay)=g(u,A(x+y))\le2b/k$, which gives the claim since $k\ge4\alpha$.
\end{proof}

\subsection{The graph of local assignments and the proof of \texorpdfstring{\cref{st:main}}{the main theorem}}\label{st:proof}
As for the conflict graph of \cref{app:csp}, the vertices of the graph are local assignments, now of whole blocks, and conflicts between local assignments are edges. Stable sets then correspond to partial assignments, and the zero-one weights that we use correspond to right-hand sides.

\begin{definition}[Graph of local block assignments]\label{st:graphdef}
Assume every row of $A$ has at most $w$ ones and every column at most $L$ ones. For a block $J$ let $U_J$ be the set of variables occurring in its rows. Give $J$ one vertex for every assignment $\sigma:U_J\to\F_2$. Two distinct vertices are adjacent when their assignments disagree on a common variable; in particular each block is a clique. With $n_0=2^{kw}$ there are at most $n_0b$ vertices, and the maximum degree is at most $kwLn_0$, since each of the at most $kw$ variables of a vertex occurs in at most $L$ blocks. We pad the graph by isolated vertices to any order $N\ge n_0b$.
\end{definition}

For every assignment $y$ let $I_y$ consist of the restrictions of $y$, one for each block; it is a stable set. For $z\in\F_2^m$ let $W_z$ consist of the vertices $(J,\sigma)$ whose assignment gives the parities $z_J$ on all rows of $J$; padding vertices are never in $W_z$.

\begin{lemma}[Stable sets and agreeing blocks]\label{st:stable}
For every assignment $y$ and every $z\in\F_2^m$,
\begin{equation}\label{st:graph}
 |I_y\cap W_z|=g(z,Ay),\qquad b_G(W_z)=\max_yg(z,Ay).
\end{equation}
\end{lemma}
\begin{proof}
The first identity holds because $I_y$ contains exactly one vertex of each block, and it lies in $W_z$ exactly when $y$ gives the parities $z_J$ on the rows of $J$. For the second, every stable set consists, apart from padding, of pairwise consistent local assignments. Together they form a partial assignment, which can be extended arbitrarily. This argument concerns the entire graph, not only the vertices of weight one. Neither the graph nor the sets $I_y$ depend on $u$.
\end{proof}

With the graph in place, the slack of the selected stable set $I_y$ on the weights $W_z$ is, up to normalization, one half minus the fraction of blocks on which $z$ agrees with $Ay$. This is a block version of the running example: where \cref{ex:hamming} counts disagreeing coordinates, we count agreeing blocks, and each block term is a $k$-junta. Bounded independence comes from the matrix: if $A$ is independent through $2d$, then $Ay$ is $2d$-wise uniform for uniform $y$, and so is $u+Ax$ for uniform $x$ (\cref{lem:linear-maps}).

\begin{proposition}[Finite transfer \leanverified]\label{st:transfer}
If $A$ is independent through $2d$ and $d\ge k$, then every formulation of the graph just constructed at factor $\alpha$ has size $q$ with
\[
 (q+1)^2\ge c_0\exp(c_1d/k^{3/2}),
\]
for absolute constants $c_0,c_1>0$.
\end{proposition}
\begin{proof}
We use the constant guarantees $C=b/2$ and $S=b/(2\alpha)$, and for the shift $u$ of \cref{st:shift} only the weights $W_{u+Ax}$. By \cref{st:graph} and \cref{st:shift} their optimum is at most $b/(2\alpha)$, so they are sound, and a formulation within factor $\alpha$ has these guarantees, since it certifies at most $\alpha\,b_G(W)\le b/2$ on sound weights. The slack of the stable set $I_y$, divided by $b$, is
\begin{equation}\label{st:matrix}
 M_{xy}=F_y(u+Ax),\qquad F_y(z)=\frac12-\frac1b\sum_J\ind\{z_J=(Ay)_J\}.
\end{equation}
All entries lie in $[0,1/2]$, but $F_y(Ay)=-1/2$. Each block term depends on $k$ coordinates and has oscillation $1/b$, so the oscillations sum to one. We apply \cref{thm:chosen} with $\phi(x)=u+Ax$, $\psi(y)=Ay$, $\lambda_x=1/b$, $\mu_x=0$ and $\delta=1/2$.
\end{proof}
The proof uses the exact value of each objective at every chosen point. A reduction that preserved only optimal values would not give \cref{st:matrix}.

We restate the theorem and complete its proof.
\begin{restated}{st:main}
For every fixed $\alpha\ge1$ there are $c>0$, $D$ and $N_0$ such that for every $N\ge N_0$ there is a graph $G$ on $N$ vertices of maximum degree at most $D$ with
\[
 \exp(cN)\le\fc_{\rm SDP}(G,\alpha)\le\fc_{\rm LP}(G,\alpha).
\]
For fixed $\alpha$ the graphs can be constructed deterministically in polynomial time.
\end{restated}
\begin{proof}
\emph{Existence.} We take $L=3k$, $w=3$ and $n_0=2^{3k}$. Given $N$, let $n=\lfloor N/(3n_0)\rfloor$; we use the matrix of \cref{lem:regular} with $Ln$ rows on $3n$ variables, grouped into $b=3n$ blocks of $k$ rows in any fixed way. Then $v=3n\le b$, and \cref{lem:regular} with $d=\lfloor n/(1024L^2)\rfloor$ gives $d=\Omega_k(N)$. \Cref{st:transfer} gives the bound.

\emph{Construction.} We use the matrices $A_i$ of \cref{lem:explicit}, with $m_i$ rows, $m_i/k$ variables, $w=6$ and $L=6k$, and the given blocks of $k$ rows, so $b=v=m_i/k$. Let $n_0=2^{6k}$. Given $N$, we take the largest $i$ with $n_0m_i/k\le N$; since $m_{i+1}\le D_1gm_i$, we have $m_i\ge kN/(n_0D_1g)$ for large $N$. Pad to $N$ vertices. \Cref{lem:explicit} gives independence through $2d$ with $d=\lfloor cm_i\rfloor=\Omega_k(N)$, and \cref{st:transfer} gives the bound. The maximum degree is at most $6k\cdot6k\cdot2^{6k}$. Listing the local assignments of each block, testing conflicts and padding take polynomial time for fixed $k$. The shift $u$ is not needed to output the graph, because \cref{st:model} quantifies over all zero-one objectives.
\end{proof}

\subsection{The Sparse Graph Conjecture}\label{st:sparse}
Let $T$ be any simple graph, and form $T^\sim$ as in \cref{st:exact}. We write $B$ for the new internal vertices and $h=(\ell+1)|E(T)|$. The Sparse Graph Conjecture asks for exponential bounds on such subdivided graphs. Replacing every edge by a path with an odd number of edges adds the same constant $h$ to every objective value and to the optimum, for every zero-one weight that contains all new internal vertices. So the exact slack matrix does not change, and exact lower bounds transfer from $T$ to $T^\sim$. The following lemma makes this precise.

\begin{lemma}[Odd subdivision \leanverified]\label{st:subdivision}
Every stable set $I$ of $T$ has an extension $\widehat I$ to a stable set of $T^\sim$ such that for all $W\subseteq V(T)$ simultaneously,
\[
 |\widehat I\cap(W\cup B)|=h+|I\cap W|,\qquad b_{T^\sim}(W\cup B)=h+b_T(W).
\]
Consequently neither exact formulation complexity decreases under the subdivision.
\end{lemma}
\begin{proof}
We orient each original edge arbitrarily and group the $2\ell+2$ internal vertices of its path into consecutive pairs. A stable set uses at most one vertex of each pair. If both endpoints are selected, some pair is empty: filling every pair would force the second vertex of the first pair, then the second vertex of each following pair, in conflict with the final endpoint. If at most one endpoint is selected, we choose every second vertex of each pair when the initial endpoint is selected, and every first vertex otherwise. This gives the extension $\widehat I$.

For the upper bound let $U$ be the set of original vertices used by a stable set of $T^\sim$. Its objective value for $W\cup B$ is at most $h+|U\cap W|-|E(T[U])|$. Removing one endpoint of each edge of $T[U\cap W]$ leaves a stable set of $T$ with at least $|U\cap W|-|E(T[U])|$ vertices in $W$. This proves both identities. Using the point of $\widehat I$ and subtracting $h$ from the objective for $W\cup B$ pulls back the entire exact slack matrix, with no change of size.
\end{proof}
The path calculation is the objective-wise form of the construction of \citet*[Section~4, equation~(10)]{BraunFioriniPokutta2016}. The additive term $h$ cancels at factor one; at a factor $\alpha>1$ it would leave $(\alpha-1)h$ in the guarantee.

\begin{proof}[Proof of \cref{st:exact}(i)--(ii)]
We use the graphs constructed in the proof of \cref{st:main} at $\alpha=1$, which are computed in polynomial time. Exact extensions give formulations, and \cref{st:subdivision} transfers the bounds to all $\ell$, in particular to all even $\ell$ required in the conjecture. The templates have bounded maximum degree, hence bounded average degree, and their orders are all sufficiently large integers. These are the exponent, sparsity and growth requirements of \citet*[Conjecture~5.1]{BraunFioriniPokutta2016}.
\end{proof}

\subsection{Knapsack with linearly many items}\label{st:knapsack}
For positive integers $w_i$ and a capacity $B$ write $K(w,B)=\operatorname{conv}\{x\in\{0,1\}^m:\sum_iw_ix_i\le B\}$. \citet*{PokuttaVanVyve2013} proved a lower bound of $2^{\Omega(\sqrt m)}$ on the linear extension complexity of such polytopes. We use their base-four reduction in the sparse form of \citet*[Appendix~A]{SchadeSinhaWeltge2026}. On bounded-degree graphs it uses only linearly many items and therefore preserves a linear exponent. A singleton digit for each vertex handles isolated padding vertices.

\begin{proof}[Proof of \cref{st:exact}(iii)]
Let $J$ consist of all edges and all singletons of $V(T)$, viewed as subsets of $V(T)$, numbered by a bijection $\nu:J\to\{0,\ldots,|J|-1\}$. For each $j\in J$ use an auxiliary item of size $4^{\nu(j)}$, and for each vertex $v$ an item of size $\sum_{j\ni v}4^{\nu(j)}$. The capacity is $B=\sum_{j\in J}4^{\nu(j)}$, and all sizes are positive. We write $y$ and $x$ for the variables of the auxiliary and the vertex items. At most three items use each digit, so there are no carries, and a binary vector meets the capacity with equality exactly when
\[
 y_j+\sum_{v\in j}x_v=1\qquad(j\in J).
\]
Thus the face of $K$ where the capacity is tight projects onto $\stab(T)$. Every stable set has a fixed lift obtained by filling all unused digits, and every binary point on the face projects to a stable set. Restricting to a face and projecting are free for both kinds of extensions.

Equivalently, the affine function
\[
 b_T(W)-\sum_{v\in W}x_v+N\big(B-w\trans(x,y)\big)
\]
is nonnegative on the whole knapsack polytope and equals $b_T(W)-|I\cap W|$ at every filled point: a binary point below capacity has at least one unit of unused capacity, which pays for a possible loss of $N$ in the first two terms. This is the version used in the formal proof. Since $m=2N+|E(T)|\le(2+D)N$, the exponent remains linear in $m$. All sizes have $O(m)$ bits and the encoding is deterministic. The exponent is in the number of items, not the total bit length.
\end{proof}
 \section{Metric and graphic TSP}\label{app:tsp}
This appendix proves \cref{thm:intro-tsp}. A metric assigns a cost to every pair of cities, and every cyclic order of the cities is feasible for every metric. For a metric $D$ write $D(T)$ for the sum of the $N$ leg costs of a cyclic order $T$ and $\OPT(D)=\min_TD(T)$. A formulation uses one feasible region $P$, points $p_T\in P$ and affine functions $L_D$ with
\begin{equation}\label{tsp-eq:tspmodel}
 L_D(p_T)=D(T)\quad\text{for all }D,T,\qquad
 \alpha L_D(p)\ge\OPT(D)\quad\text{for all }D\text{ and }p\in P .
\end{equation}
Each promise below restricts the metrics, never the cyclic orders. For graph metrics we evaluate cyclic orders in the metric completion, so a formulation whose solutions are graph-dependent walks need not satisfy \cref{tsp-eq:tspmodel}.

\begin{theorem}[Metric and graphic TSP \leanverified]\label{tsp-thm:tsp}
There are $c>0$ and $N_0$ such that for each row below, every $N\ge N_0$ of the indicated parity and every $1\le\alpha$ up to the indicated factor, every linear or semidefinite formulation as in \cref{tsp-eq:tspmodel} has size at least $\exp(cN)$.
\begin{center}
\begin{tabular}{@{}lll@{}}\toprule
Promise & Factor & Orders\\\midrule
Symmetric $(1,2)$-metrics, at most four neighbors at distance one & $1.0088$ & all\\
Shortest paths in connected graphs of maximum degree three & $1.00588$ & all\\
Shortest paths in connected cubic graphs & $1.00353$ & even\\\bottomrule
\end{tabular}
\end{center}
Each graph row holds separately for the shortest-path distance $D_G$ and for $\min(D_G,2)$. For each graph row and each order one may fix a host graph $H$ of maximum degree at most four and restrict the instances to bridgeless spanning subgraphs $G$ of $H$ with $D_G(i,j)\le11$ for every edge $ij$ of $H$.
\end{theorem}
We prove the first row at the end of \cref{tsp-sec:binary} and the two graph rows at the end of \cref{tsp-sec:graphic}. The constants in the exponent are small and the thresholds $N_0$ very large. At maximum degree two there is an exact formulation of polynomial size for both metric conventions (\cref{tsp-sec:degree2}). To our knowledge, these are the first lower bounds for approximate linear or semidefinite formulations of TSP. For comparison, the subtour elimination relaxation, which has an extended formulation of polynomial size (\cref{tsp-sec:degree2}), has integrality gap at most $3/2-10^{-7}$ for metric TSP \citep*{GuptaSohrabiTuncel2026metric} and at most $89/64$ on graphic instances \citep*{GuptaSohrabiTuncel2026graphic}, and a polynomial-time $(4/3-\eps)$-approximation algorithm for graphic TSP was obtained recently by \citet*{BuhaiSteurerSvensson2026}.

\begin{remark}[Why exact lower bounds do not suffice]\label{tsp-rem:exact}
The linear extension complexity of the TSP polytope is exponential \citep*{FioriniMassarPokuttaTiwaryWolf2015,Rothvoss2017}, but a lower bound for an exact polytope can disappear when a larger relaxation is allowed. Gaps of hierarchies applied to particular starting relaxations \citep*{Cheung2005,Watson2014} concern those relaxations only. \citet*[Section~8(ii)]{BraunPokuttaZink2019} identified the obstacle to a reduction from constraint satisfaction: a tour constructed from an assignment may depend on the instance, and then its point does not define a column of a slack matrix.
\end{remark}

We follow the pattern of \cref{sec:chosen}. The instances come from a variant of the base instance of \cref{sec:base}, with a layered system matrix $A$. We use two distributions over right-hand sides for this one fixed system matrix: a translate $b_0+Ax$ far from the image of $A$, and the image $Ay$ itself. On the far translate every tour costs at least $N+\Omega(N)$, where $N$ is the number of cities. For each right-hand side $Ay$ of the image we choose one tour of cost close to $N$, and we evaluate this tour unchanged on all metrics of the far translate. We never need a formula for these costs in terms of the equations. We need only that the cost of each selected tour is a sum of leg costs that each depend on few coordinates of the right-hand side, and \cref{thm:chosen} then gives the lower bound. The gadgets realize the equations in a metric. Each pair of consecutive occurrences of a variable becomes a parity gadget of eight cities, each end of a gadget is attached to the equation of its occurrence, and a second kind of edge, a link, penalizes disagreement between consecutive gadgets of one variable (\cref{tsp-fig:layout}). For graph metrics we replace the triangles at the rows by pentagons, add a cycle through all rows and join two copies (\cref{tsp-fig:pentagon}). This keeps the graph connected without weakening the decoding inequality.

The appendix follows the three requirements of \cref{thm:chosen}. \Cref{tsp-sec:local} states the version of that theorem for tours. \Cref{tsp-sec:layers} constructs the system of equations, which provides bounded independence, together with the combinatorial structure of the gadgets. \Cref{tsp-sec:far,tsp-sec:switch} show that every tour has large cost on a suitable translate, by turning a tour into an assignment of the gadgets with a small number of conflicts. \Cref{tsp-sec:binary,tsp-sec:graphic} build the metrics and the chosen tours of small cost.

\subsection{Selected tours with local leg costs}\label{tsp-sec:local}
A string $z\in\F_2^m$ specifies a metric $D_z$. A leg cost \emph{depends on at most $k$ coordinates} if a set of at most $k$ coordinates of the string determines it for all $z$; the set may depend on the pair of cities but not on the string. The following lemma specializes \cref{thm:chosen} to TSP.

\begin{lemma}[Selected tours \leanverified]\label{tsp-lem:local}
Let $\phi(x)$ and $\psi(y)$ be $2d$-wise uniform with $d=\Omega(N)$, and let $\gamma<\beta$ be constants with
\[
 \OPT(D_{\phi(x)})\ge\alpha\beta N\quad\text{for all $x$},\qquad D_{\psi(y)}(T_y)\le\gamma N\quad\text{for all $y$},
\]
for some cyclic orders $T_y$. Suppose that on \emph{all} strings every leg of every $T_y$ has cost in $[0,M_0]$ and depends on at most $k$ coordinates, for constants $M_0,k>0$. Then every linear or semidefinite formulation at factor $\alpha$ has size $\exp(\Omega(N))$. It suffices to require \cref{tsp-eq:tspmodel} for the metrics $D_{\phi(x)}$.
\end{lemma}
\begin{proof}
We draw the two indices independently and use the guarantees $C=\beta N$ and $S=\alpha\beta N$ for minimization. The metrics $D_{\phi(x)}$ are sound, and a formulation within factor $\alpha$ has these guarantees. The slack of $T_y$ on $D_{\phi(x)}$, divided by $M_0N$, is $F_y(\phi(x))$, where
\[
 F_y(z)=\frac{D_z(T_y)}{M_0N}-\frac{\beta}{M_0}.
\]
On the rows this lies in $[0,1]$, whereas $F_y(\psi(y))\le-(\beta-\gamma)/M_0$. Each of the $N$ normalized leg costs depends on at most $k$ coordinates and has oscillation at most $1/N$, so the oscillations sum to at most one. We apply \cref{thm:chosen} with $\lambda_x=1/(M_0N)$, $\mu_x=0$ and $\delta=(\beta-\gamma)/M_0$; for large $N$ we have $d\ge k$. The gap and $k$ are constants, so the exponent is linear in $N$.
\end{proof}

\begin{remark}[Shortest-path metrics]\label{tsp-rem:paths}
For shortest-path metrics the cost of an arbitrary pair of cities can depend on the whole string, but \cref{tsp-lem:local} needs this only for the legs of the selected tours. Suppose the union of possible graph edges has degree at most $\Delta_0\ge2$ and every edge status reads at most $k_0$ bits. If one pair has distance at most $M_0$ on every input, its distance is determined by the edges in the radius-$M_0$ union ball about one endpoint. All shortest paths of length at most $M_0$ lie there. This uses at most $k_0\Delta_0^{M_0+2}$ bits. The diameter of the input graphs can grow with $N$.
\end{remark}

\subsection{A layered array of triples}\label{tsp-sec:layers}
Both constructions use one system of equations of Max-E3-LIN-2, which we describe now. Each equation contains one variable from each of three parts, which we call \emph{colors}. The occurrences of each variable are arranged in lists, and consecutive occurrences in a list will be joined by gadgets. Two properties are needed. First, the rows must have no short dependencies, which gives bounded independence (\cref{tsp-lem:host}). Second, closed trails in the graph formed by the gadgets must be long; then the short cycles that a selected order may contain can be merged into one order at small cost (\cref{tsp-lem:chosen}). A finite group generated by involutions provides the second property. We fix
\[
 L=10^6,\qquad g=10^8;
\]
only their constancy and the numerical inequalities below matter.

\subsubsection{An auxiliary group and the random labels}
We use eight letters: $s_c$ and $t_c$ for the colors $c=0,1,2$, and two \emph{cycle letters} $u_0,u_1$. A word in these letters is \emph{reduced} if adjacent letters are distinct. We need a finite group $U$ that contains involutions with these names and in which no nonempty reduced word of length at most $g$ represents the identity. Such a group exists. Let each letter act on the set of reduced words of length at most $g$: it deletes itself at the front of a word that starts with it, prepends itself to a word of length less than $g$ that does not start with it, and fixes all other words. Each letter acts as an involution, and a reduced product of at most $g$ letters maps the empty word to a nonempty word. Let $U$ be the group generated by these permutations, and write $B=|U|$ and $W=LB$.

The rows of the system are the triples $(a,h,i)\in\{0,\ldots,L-1\}\times U\times[n]$, consisting of a \emph{layer} $a$, a group element $h$ and an index $i$. So there are $m=Wn$ rows, grouped into $W$ \emph{slices} $(a,h)$ of $n$ rows each. The variables are the pairs $(c,v)$ of a color $c$ and an index $v\in[n]$. Independently for each color $c$ and each slice $(a,h)$, we choose a uniform permutation $\pi_{c,a,h}$ of $[n]$; for each color $c$, row $(a,h,i)$ contains the variable $(c,\pi_{c,a,h}(i))$. Let $A$ be the resulting binary matrix with $m$ rows and $3n$ columns.

\begin{lemma}\label{tsp-lem:host}
There is a choice such that for uniform $y\in\F_2^{3n}$ the string $Ay$ is $2d$-wise uniform, where $d=\lfloor n/(1024W^2)\rfloor$.
\end{lemma}
\begin{proof}
We apply the layered version of \cref{lem:regular}, with the $W$ slices $(a,h)$ as its layers: the three permutations of every slice can be chosen so that every set of at most $2d$ rows is linearly independent. Then the restriction of $y\mapsto Ay$ to every set of at most $2d$ coordinates is surjective, so these marginals are uniform, and translation by a fixed vector preserves this (\cref{lem:linear-maps}). The construction of the gadgets below works for every choice of the permutations.
\end{proof}

\subsubsection{Pairing occurrences into gadgets}
Each variable occurs in $W$ rows, one in each slice. We arrange these occurrences in $B$ lists of length $L$. For each color $c$, each starting element $h_0\in U$ and each $v\in[n]$, the list of $(c,h_0,v)$ has positions $j=0,\ldots,L-1$. Position $j$ lies in layer $a=j$ for the colors zero and two, and in layer $a=j+1\pmod L$ for color one. Its group element starts at $h_0$ and is multiplied on the right by $s_c$ after every even position and by $t_c$ after every odd position. In the slice $(a,h)$ reached in this way, the occurrence is the row with index $\pi_{c,a,h}^{-1}(v)$, which is the row of this slice that contains $(c,v)$. At every position the update of the group element is a bijection of $U$, so every row lies in exactly one list of each color.

\begin{figure}[ht]
\centering
\begin{tikzpicture}[x=1cm,y=1cm,
  row/.style={circle,draw=darkblue,fill=darkblue!10,inner sep=1.2pt,font=\scriptsize},
  gad/.style={draw=darkblue,rounded corners=2pt,minimum width=15mm,minimum height=5mm,font=\scriptsize},
  endp/.style={circle,fill=darkblue,inner sep=1pt}]
\foreach \i/\x in {1/0,2/2.2,3/4.4,4/6.6,5/8.8,6/11}{\node[row] (r\i) at (\x,0) {$j_{\i}$};}
\foreach \g/\x in {1/1.1,2/5.5,3/9.9}{\node[gad] (g\g) at (\x,1.7) {gadget};
  \node[endp] (gl\g) at ($(g\g.west)+(0.12,0)$) {}; \node[endp] (gr\g) at ($(g\g.east)+(-0.12,0)$) {};}
\draw (gl1)--(r1); \draw (gr1)--(r2); \draw (gl2)--(r3); \draw (gr2)--(r4); \draw (gl3)--(r5); \draw (gr3)--(r6);
\draw[dashed,thick] (gr1) to[bend left=30] node[above,font=\scriptsize]{link} (gl2);
\draw[dashed,thick] (gr2) to[bend left=30] node[above,font=\scriptsize]{link} (gl3);
\node[font=\scriptsize,anchor=west] at (11.4,0) {rows};
\node[font=\scriptsize,anchor=west] at (11.4,1.7) {one list};
\end{tikzpicture}
\caption{One list, schematically. The occurrences of a variable lie in the rows $j_1,\ldots,j_6$; consecutive occurrences are paired into gadgets, each end of a gadget is attached to the row of its occurrence, and links join consecutive gadgets of the list. Every row meets one end of a gadget of each of the three colors; in \cref{tsp-sec:binary} these three ends are joined by a triangle, in \cref{tsp-sec:graphic} by a pentagon.}
\label{tsp-fig:layout}
\end{figure}
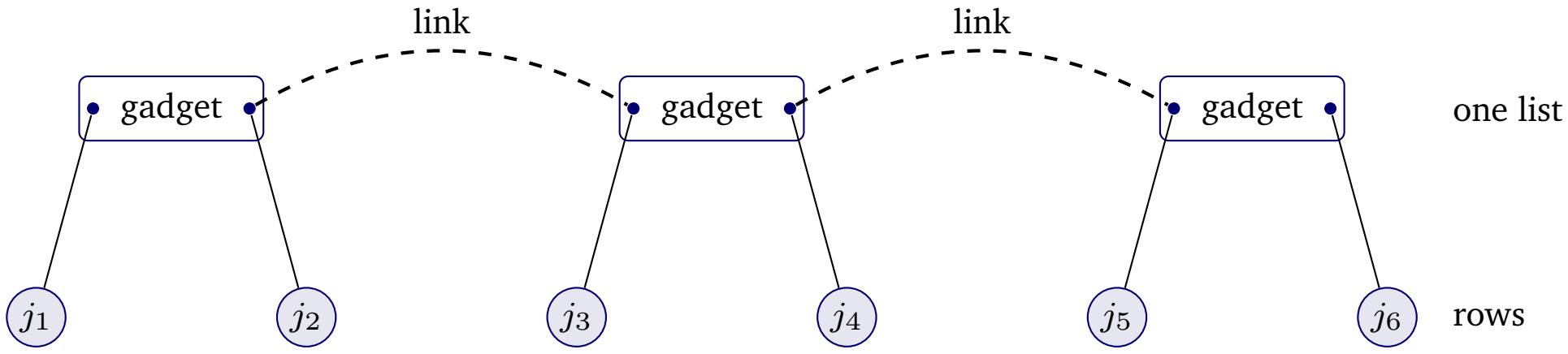

We pair the positions $0,1$; $2,3$; and so on along each list. Such a pair is a \emph{gadget}; its two occurrences are its \emph{ends}, and each end is incident to one row. Within a list, the second end of each gadget is connected to the first end of the next gadget by a \emph{link} (\cref{tsp-fig:layout}). There are $h_*=3m/2$ gadgets and $p=3Bn=3m/L$ lists, and the first and the last ends of the lists are $2p$ ends without a link. We use two graphs on the set of rows.
\begin{enumerate}[label=\textnormal{(\arabic*)},leftmargin=*]
\item Joining the two rows of each gadget gives a simple cubic bipartite graph $J$ on the rows. It is bipartite because a gadget joins an even layer to an odd one, and it has no parallel edges because two gadgets joining the same rows would give an identity between two different letters.
\item Adding the links and, for the graphic construction, the \emph{cycle arcs} $(a,h,i)\mapsto(a+1\bmod L,hu_{a\bmod2},i)$, which form a permutation of the rows, gives the second graph. We label each gadget, link and cycle arc by the letter by which the group element changes along it. Every row meets at most one edge of each of the eight letters. So the letters along a nonempty closed trail without repeated edges form a reduced word that represents the identity, and the trail has more than $g$ edges.
\end{enumerate}
In particular, the permutation formed by the cycle arcs has at most $m/g$ cycles. We cut one arc in each cycle and concatenate the opened cycles into a single cyclic order of all rows. This changes at most $m/g$ arcs; the argument about long trails uses only the unchanged ones.

\subsubsection{Local labels for arbitrary right-hand sides}
A right-hand side $b\in\F_2^m$ will enter the metric only through one bit $\sigma_a$, the \emph{label}, at each end $a$ of a gadget. The labels must satisfy two conditions: the three labels at each row $j$ sum to $b_j$ modulo two, and the two ends joined by a link have the same label. Moreover, each label must depend on at most $L$ prescribed coordinates of $b$, so that the costs built from the labels depend on few coordinates. Such labels exist. We give all ends of color two the label zero. The links of colors zero and one alternate from layer $1$ to layer $L-1$ and form disjoint directed paths through the rows; the rows of layer zero lie on none of them. Along each path we give the first incoming end the label zero, give the outgoing end of each row the incoming label plus $b_j$, where $j$ is the row, and pass this label along the link. All other ends are free, that is, constrained only by the equation of their row; each row of layer zero has two of them. Thus every label is a running parity of $b$ along a path of at most $L$ rows.

\subsection{A translate on which every gadget assignment has a large score}\label{tsp-sec:far}
Decoding an order will give one bit for every gadget, and we have to measure how far such bits are from an assignment of the variables that satisfies the equations. An \emph{assignment of the gadgets} is a vector $w$ with one bit $w_i$ for every gadget $i$. Let $\Gamma$ be the vertex-edge incidence matrix of $J$ over $\F_2$, so that $(\Gamma w)_j$ is the sum of the bits of the three gadgets at row $j$. Let $K(w)$ be the number of links whose two gadgets have different bits, and define the \emph{score}
\[
 \operatorname{score}_b(w)=K(w)+\wt(b+\Gamma w).
\]
If every gadget carries the value of the variable of its list under an assignment $y$, then $K(w)=0$ and $\Gamma w=Ay$; so the score extends the number of violated equations to inconsistent assignments of the gadgets. Flipping all gadgets of one variable changes $\Gamma w$ by the corresponding column of $A$ and does not change $K$. Hence the minimum score is the same for all right-hand sides in a translate of $\operatorname{im}A$. \Cref{tsp-sec:binary} shows that every order of cost $N+r$ yields an assignment of the gadgets of score at most $2r$, so we need a translate on which every score is large.

\begin{lemma}\label{tsp-lem:far}
There is a right-hand side $b_0$ such that $\operatorname{score}_{b_0+Ax}(w)>0.2119m$ for all assignments $x$ of the variables and all assignments $w$ of the gadgets.
\end{lemma}
\begin{proof}
We count the right-hand sides of small minimum score by encoding each of them by a short description. For every $b$ we choose an assignment $w$ of the gadgets of minimum score as follows. Call the rows in the support of $b+\Gamma w$ \emph{violated}, and call a link \emph{broken} if its two gadgets have different bits. Among the assignments of minimum score, we choose one with the fewest violated rows, and among those the one whose string of link states is lexicographically smallest, with intact links preferred and the links ordered forward along each list. This choice has two properties.
\begin{enumerate}[label=\textnormal{(\arabic*)},leftmargin=*]
\item The violated rows are independent in $J$: flipping a gadget between two violated rows removes both violations and breaks at most two links, which does not increase the score and decreases the number of violated rows.
\item No gadget incident to a violated row has a broken incoming link. Otherwise, flipping that gadget moves the violation to the other row of the gadget, repairs the incoming link and breaks at most a later link, which improves the score or the tie break.
\end{enumerate}
So $j$ violated rows meet $3j$ distinct gadgets, of which at most $p$ have no incoming link, and the incoming links of the others are intact. Hence the broken links lie in a set of at most $h_*-3j$ links that is determined by the violated rows. The first gadget bit of each list, the broken links and the violated rows determine $w$, and hence $b=\Gamma w+\ind_{\text{violated rows}}$. Since the violated rows form an independent set in $J$, the sum of $\zeta^{\operatorname{score}}$ over all descriptions, for $\zeta=1/8$, is at most
\begin{equation}\label{tsp-eq:descriptions}
 2^p(1+\zeta)^{3m/2}\sum_{I\text{ independent in }J}\lambda^{|I|},
 \qquad \lambda=\frac{\zeta}{(1+\zeta)^3}=\frac{64}{729}.
\end{equation}

It remains to bound the sum over independent sets, by an argument of \citet*{Zhao2010}. Let $V_0,V_1$ be the two parts of $J$. For a subset $A_0\subseteq V_0$ put $r_j=|A_0\cap N(j)|$ for $j\in V_1$, and $f_j=(4/9)^{r_j}(1+\lambda\ind[r_j=0])$. Since every vertex of $V_0$ has three neighbors and $(4/9)^3=\lambda$, summing $\prod_jf_j$ over all $A_0$ gives exactly the sum over independent sets in \cref{tsp-eq:descriptions}. Every vertex of $V_0$ occurs in three of the factors $f_j$. We sum over the vertices of $V_0$ one at a time, applying H\"older's inequality with three equal exponents to the three incident factors; replacing each factor by the cube root of the sum of its cubes leaves the other dependencies unchanged. Iterating gives
\[
 \sum_{A_0}\prod_j f_j\le\prod_{j\in V_1}
 \left(\sum_{S\subseteq N(j)}f_j(S)^3\right)^{1/3}
 =\big(2(1+\lambda)^3-1\big)^{m/6} .
\]
This is the cubic bipartite case of the weighted independent-set estimate of \citet*{GalvinTetali2004}, see also \citet*{Zhao2010}.

We put $\Theta=(1+\zeta)^9(2(1+\lambda)^3-1)=609934025/8^9$. A right-hand side of minimum score at most $0.2119m$ has a description with $\zeta^{\operatorname{score}}\ge\zeta^{0.2119m}=2^{-3(0.2119)m}$, so the number of such right-hand sides is at most $2^{p+3(0.2119)m}\Theta^{m/6}<2^m$. Indeed $p/m\le10^{-4}$, and $609934025^{1000}<2^{29185}$ by integer arithmetic, so $10^{-4}+3(0.2119)+2.185/6<1$. Hence some right-hand side $b_0$ has minimum score larger than $0.2119m$, and by translation invariance so does every $b_0+Ax$.
\end{proof}

In \cref{tsp-lem:local} we now take $\phi(x)=b_0+Ax$ and $\psi(y)=Ay$ for independent uniform assignments $x$ and $y$; both are $2d$-wise uniform by \cref{tsp-lem:host}.

\subsection{The parity gadget and the decoding of tours}\label{tsp-sec:switch}
\begin{figure}[ht]
\centering
\begin{tikzpicture}[x=0.82cm,y=0.72cm]
\foreach \offset/\bit in {0/0,8.2/1}{
\begin{scope}[xshift=\offset cm]
\foreach \i/\x/\y in {0/0/1,1/0/0,2/0/-1,3/2/-1,4/3/1,5/5/1,6/5/0,7/5/-1}{\coordinate (p\i) at (\x,\y);}
\draw[gray,dashed] (p0)--(p1)--(p2)--(p3)--(p4)--(p5)--(p6)--(p7) (p0)--(p4) (p3)--(p7);
\ifnum\bit=0 \draw[darkblue,very thick] (-.7,1)--(p0)--(p1)--(p2)--(p3)--(p4)--(p5)--(p6)--(p7)--(5.7,-1);
\else \draw[darkblue,very thick] (-.7,-1)--(p2)--(p1)--(p0)--(p4)--(p3)--(p7)--(p6)--(p5)--(5.7,1);\fi
\foreach \i in {0,...,7}{\node[circle,draw=darkblue,fill=white,inner sep=2pt,font=\footnotesize] at (p\i) {\i};}
\node[font=\small] at (2.5,-1.62) {traversal $\bit$};
\end{scope}}
\end{tikzpicture}
\caption{The parity gadget of \citet*[Figure~1]{KarpinskiSchmied2015} and its two traversals. The terminals are the cities $0,2$ at the left end and $7,5$ at the right end; traversal $w$ uses the terminals of index $w$.}\label{tsp-fig:gadget}
\end{figure}
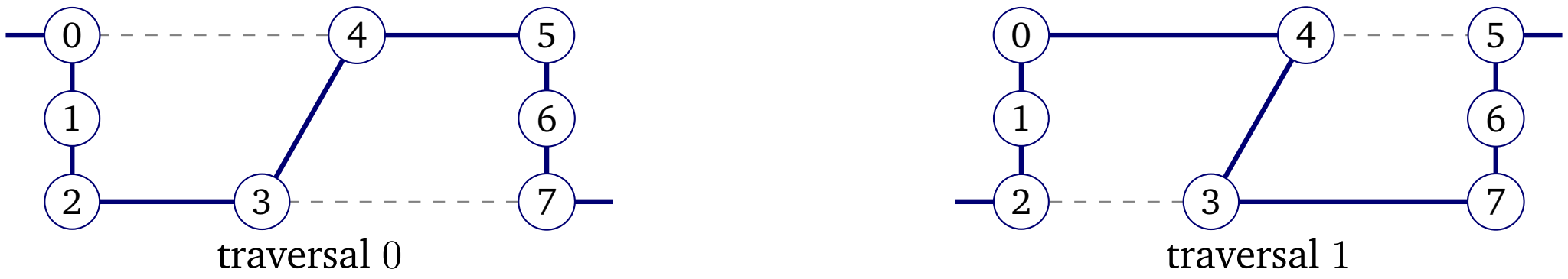

Each gadget is realized by eight cities $0,\ldots,7$, with the edges of the path $01234567$ and the two chords $04$ and $37$; this is the parity gadget of \citet*[Figure~1]{KarpinskiSchmied2015}. An order enters and leaves the gadget through its \emph{terminals}: the cities $0$ and $2$ at the left end, with indices zero and one, and the cities $7$ and $5$ at the right end, with indices zero and one. An order can pass through the gadget in two ways, its two \emph{traversals}: traversal zero along $01234567$, and traversal one along $21043765$ (\cref{tsp-fig:gadget}). In traversal $w$ the order uses the terminal of index $w$ at each end. The labels decide what the terminals are attached to: at an end $a$, the terminal of index $1-\sigma_a$ is attached to the row of that end and the terminal of index $\sigma_a$ to the link. We call them the \emph{row terminal} and the \emph{link terminal}. So the row terminal is used exactly when $w\oplus\sigma_a=1$.

To decode an arbitrary order, we look at the terminals through which its edges leave a gadget. Each of the four terminals indicates a traversal, and the following lemma shows that a majority of the indications is correct, up to the number of edges that the order lacks at the gadget.

\begin{lemma}[Decoding a gadget by majority]\label{tsp-lem:votes}
Let a set of edges be given in which every city has degree at most two and no cycle lies inside one gadget; only terminals have edges leaving the gadget. At each of the four terminals we take the parity of the number of retained edges leaving the gadget, and complement it at the two terminals of index zero; this gives the four \emph{readings}. Let $e$ be the sum of $2-\deg$ over the eight cities. Then some traversal $w$ disagrees with at most $e$ of the readings.
\end{lemma}
\begin{proof}
Suppose first that $e=0$, so that every city has degree two. The cities $1$ and $6$ have only two neighbors, so both of their edges are retained. If the edge $34$ were not retained, the cities $3$ and $4$ would have to use both of their other edges, which closes a cycle within the gadget. So $34$ is retained, city $3$ uses one of the edges $32$ and $37$, and city $4$ one of $40$ and $45$. The choices $32,40$ and $37,45$ close cycles within the gadget, which leaves the two traversals of \cref{tsp-fig:gadget}; in both, all four readings agree. If $e=1$, the number of readings equal to one is odd, by summing the degrees: internal edges count twice, and two readings are complemented. So a majority traversal disagrees with exactly one reading. If $e\ge2$, a majority traversal disagrees with at most two readings.
\end{proof}

\subsection{\texorpdfstring{$(1,2)$}{(1,2)}-metrics with at most four neighbors at distance one}\label{tsp-sec:binary}
The first construction is a $(1,2)$-metric $D_b$ for every right-hand side $b$. The edges of every gadget cost one. At every row, the three row terminals are joined by a triangle of edges of cost one, and across every link the two link terminals are joined by an edge of cost one; a link terminal at an end without a link gets no such edge. We add $q$ padding cities, which are isolated in the \emph{unit graph}, the graph of the pairs of cost one, so that there are $N=12m+q$ cities. All other pairs of distinct cities cost two. Every city has at most four neighbors at distance one, and every cost depends on at most two labels, hence on at most $2L$ bits of $b$.

\begin{lemma}[Lower bound on the far translate]\label{tsp-lem:sound}
For every right-hand side $b=b_0+Ax$, every cyclic order has cost more than $N+0.10595m$ on $D_b$.
\end{lemma}
\begin{proof}
We consider a cyclic order of cost $N+r$ on $D_b$, and keep its edges of cost one. Every city has degree two in the order, and each of the $r$ legs of cost two lowers the degree of two cities in the retained graph by one, so the total \emph{deficit} $\sum(2-\deg)$ is $2r$. We decode the bit $w_i$ of each gadget $i$ by \cref{tsp-lem:votes}. If the gadget is traversed in traversal $w_i$, the row terminal at an end $a$ has odd exterior degree exactly when $w_i\oplus\sigma_a=1$, and the link terminal has the complementary parity. At a row $j$ the exterior degrees of the three row terminals have an even sum, because each triangle edge is counted twice, whereas the predicted parities sum to $(b+\Gamma w)_j$. So every violated row contains a terminal whose reading disagrees with the decoded traversal. Across a link, the exterior degrees of the two link terminals are equal, and so are their labels; so every broken link also contains a disagreeing reading. No reading is counted twice, and by \cref{tsp-lem:votes} the number of disagreeing readings is at most the deficit. With \cref{tsp-lem:far} we obtain
\[
 0.2119m<\operatorname{score}_b(w)\le2r,
 \qquad \OPT(D_b)>N+0.10595m.
\]
\end{proof}

\begin{lemma}[A selected order for each $b=Ay$]\label{tsp-lem:chosen}
For every assignment $y$ there is a cyclic order of cost at most $N+p+3m/g+q$ on $D_{Ay}$.
\end{lemma}
\begin{proof}
We traverse each gadget in the traversal given by its variable, that is, by the bit of $y$ at the variable of its list, and call a terminal \emph{used} if this traversal leaves the gadget through it. At each row the number of used row terminals is even, because the equation of the row holds for the right-hand side $Ay$; if there are two, we join them by the triangle edge between them. Across a link either both link terminals are used or neither is, and in the first case we use the link. This gives disjoint paths and cycles through the gadgets. Only the $2p$ ends without a link can be loose ends, so there are at most $p$ paths. Every cycle projects to a nonempty closed trail on the rows: gadgets and links contribute their edges, and a triangle edge stays at the same row. No such edge repeats, so a cycle through $j$ gadgets has $2j>g$ by \cref{tsp-sec:layers}, and there are at most $3m/g$ cycles. We open each cycle once, add the padding cities and concatenate all pieces cyclically. The resulting order has cost at most $N+p+3m/g+q$.
\end{proof}

\begin{proof}[Proof of the first row of \cref{tsp-thm:tsp}]
We take $n=\lfloor N/(12W)\rfloor$, $m=Wn$ and $q=N-12m$. For large $N$ we have $q\le10^{-6}m$ and $d=\Omega(N)$. By \cref{tsp-lem:chosen} the selected orders cost at most $1.000004N$, whereas $(1.0088\cdot1.000008-1)12.001<0.10595$. So \cref{tsp-lem:local} with $\gamma=1.000004$, $\beta=1.000008$ and $M_0=2$, together with \cref{tsp-lem:sound}, proves the first row of \cref{tsp-thm:tsp}; every leg cost reads at most two labels, hence at most $2L$ bits of the right-hand side.
\end{proof}

\subsection{Connected subcubic and cubic graphs}\label{tsp-sec:graphic}
Two changes are needed for graph metrics. A triangle would give a row terminal two neighbors outside its gadget, so its degree would exceed three. And in a graph metric, joining paths through arbitrary pairs of cities may cost much more than two. We therefore give each terminal just one outside edge, and we build a spanning union of cycles that can be merged into one order using legs of length at most two.

\subsubsection{The graph}
\begin{figure}[ht]
\centering
\begin{tikzpicture}[x=1cm,y=1cm,
  pv/.style={circle,draw=darkblue,fill=white,inner sep=1.2pt,font=\scriptsize},
  term/.style={circle,draw=darkblue,fill=darkblue!15,inner sep=1.6pt},
  cyc/.style={circle,draw=darkblue,fill=darkblue!35,inner sep=1.6pt}]
\foreach \s/\lab/\cx in {p/j/0,q/j+1/5.2}{
\begin{scope}[xshift=\cx cm]
\node[pv] (a\s) at (162:1.05) {$a$};
\node[pv] (F\s) at (234:1.05) {$F_0$};
\node[pv] (G\s) at (306:1.05) {$G_0$};
\node[pv] (b\s) at (18:1.05) {$b$};
\node[pv] (c\s) at (90:1.05) {$c$};
\draw (a\s)--(F\s)--(G\s)--(b\s)--(c\s)--(a\s);
\node[term] (ta\s) at (162:2.0) {}; \node[term] (tb\s) at (18:2.0) {}; \node[term] (tc\s) at (90:2.0) {};
\draw (a\s)--(ta\s); \draw (b\s)--(tb\s); \draw (c\s)--(tc\s);
\node[font=\scriptsize] at (0,-1.55) {row $\lab$};
\end{scope}}
\node[cyc] (zz) at (2.6,-1.25) {};
\draw (Gp)--(zz)--(Fq);
\node[font=\scriptsize,below] at (zz.south) {cycle vertex};
\node[font=\scriptsize,above] at (tcp.north) {row terminals of three gadgets};
\end{tikzpicture}
\caption{The pentagons of two consecutive rows in the graphic construction. The vertices $a$, $b$ and $c$ are joined to the row terminals of the three gadgets at the row, one of each color, and a path through a cycle vertex joins $G_0$ of each row to $F_0$ of the next row in the cyclic order of the rows.}
\label{tsp-fig:pentagon}
\end{figure}
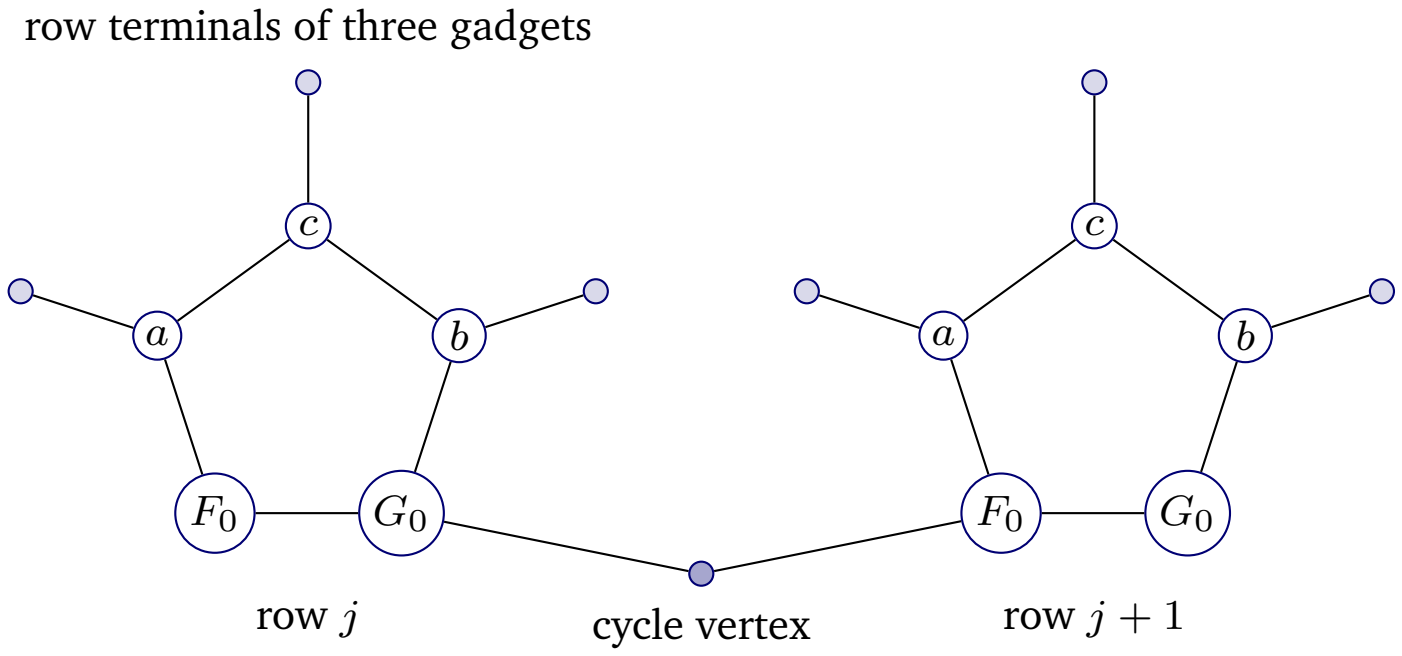

We make two copies of all gadgets, with identical labels. In each copy we join the two link terminals of every link by an edge, and at each end without a link we join its link terminal to the corresponding link terminal in the other copy. For every row, instead of a triangle, we add a pentagon with vertices $a,F_0,G_0,b,c$ in this cyclic order, and we join the three row terminals of the row to $a,b,c$, in the order of their colors. Finally, in each copy we follow the single cyclic order of all rows from \cref{tsp-sec:layers} and join $G_0$ of each row to $F_0$ of the next row by a path through one new \emph{cycle vertex} (\cref{tsp-fig:pentagon}).

Each copy has $8(3m/2)+6m=18m$ cities. The pentagons and cycle vertices connect all rows, each gadget is attached to two of them, and the loose ends join the copies. All degrees are three, except at the gadget cities $1$ and $6$ and at the cycle vertices; this gives $8m$ vertices of degree two in the two copies together. For the subcubic case we insert any padding on one cycle path. For cubic graphs we replace each vertex of degree two by a path of four vertices, attach the ends of the path to the two old neighbors, and join opposite halves of the path by two additional matching edges. With even padding $q$, at one cycle vertex we use instead a path of $4+q$ vertices, joining position $i$ to position $i+(4+q)/2$ for the first half. The resulting graph is simple, connected and cubic, of order $60m+q$; the subcubic graph has order $36m+q$.

\subsubsection{Decoding arbitrary orders}
We consider a cyclic order of the cities, and let $r$ be the number of its legs that are not edges of the graph. Each such leg has length at least two under both conventions, so the order costs at least $N+r$. We claim that we may then work with a set of edges on the $36m$ cities of the unpadded subcubic graph that has maximum degree two, no proper cycles and total deficit at most $2r$. To see this, we keep the legs of the order that are edges of the graph, and contract each \emph{cluster}, that is, each path of the cubic graph or padding path that replaced a single vertex of the subcubic graph, back to one vertex. A cluster of $k$ cities with $i$ retained internal edges has $z=k-1-i\ge0$, since the order has no cycle on a proper subset of the cities. The contracted graph has $36m-r+\sum z$ edges and maximum degree two, because an enlarged cluster has only two external connections. A proper cycle in it contains a cluster with $z>0$: otherwise every cluster on the cycle is spanned by a path between its two retained connections, and the cycle lifts to a proper cycle in the order. The proper cycles are disjoint, so deleting one edge from each of them costs at most $\sum z$ edges. This proves the claim.

We decode the gadgets in each copy separately. The argument for links is unchanged, and the connections between the copies need not be charged. If a violated row has no row terminal with a disagreeing reading, then its pentagon has an odd number of retained terminal edges. Unless a pentagon vertex has positive deficit or one of the two cycle edges at the pentagon is missing, the sum of the five degrees in the pentagon would then have the wrong parity. We charge a missing cycle edge to its cycle vertex; a cycle vertex with both edges missing has deficit two. So the scores of the two copies are together bounded by the total deficit, where every terminal, every pentagon and every charge to a cycle vertex is used at most once. On the far translate both scores exceed $0.2119m$, whether or not the decoded assignments of the two copies agree. We conclude that
\begin{equation}\label{tsp-eq:graphicno}
 \OPT(D_b)\ge N+r>N+0.2119m
\end{equation}
when $r$ counts the nonedges of an optimal order under the chosen convention.

\subsubsection{Choosing orders with short legs}
At $b=Ay$ we use the same traversals in both copies. Then all links, including the connections between the copies, agree on whether the link terminal is used. We use every cycle path. At a row, the following table specifies the paths inside the pentagon according to the used terminals; a path of two vertices denotes one edge.
\begin{center}
\begin{tabular}{@{}ll@{}}\toprule
Used terminals at & Paths in the pentagon\\\midrule
none & $F_0\,a\,c\,b\,G_0$\\
$a,b$ & $F_0\,G_0$ and $a\,c\,b$\\
$a,c$ & $F_0\,a$ and $G_0\,b\,c$\\
$b,c$ & $F_0\,a\,c$ and $G_0\,b$\\\bottomrule
\end{tabular}
\end{center}
We traverse every expanded cluster along its spanning path. The result is a spanning 2-factor. At most $p$ of its cycles cross between the copies, since each such cycle uses at least two of the $2p$ connections, and at most $2m/g$ further cycles use a changed cycle arc. Every remaining cycle projects to a nonempty closed trail of original letters in one copy: gadget paths, links and cycle vertices contribute their edges, and pentagon paths stay at the same row. No cycle lies entirely in a pentagon, and no projected edge repeats or is shared by two cycles of one copy. Each copy has at most $3m/2+3m/2+m=4m$ edges available for the projections. So there are at most $p+10m/g$ cycles.

We orient the cycles and choose a spanning tree of the graph obtained by contracting each cycle to a vertex. The edges of this tree form a matching on the original cities, because every city has at most one edge outside the 2-factor. For a tree edge $uv$ we interchange the successors of $u$ and $v$. This merges the two cycles, and both new legs have length at most two, via the edge $uv$. Indeed, neither endpoint was used before, and by acyclicity each processed tree edge joins two distinct current components. The resulting cyclic order has cost at most
\begin{equation}\label{tsp-eq:graphicyes}
 N+2(p+10m/g)
\end{equation}
under either metric, and every leg has length at most two on this input.

\subsubsection{What happens to these legs on other inputs?}
A chosen order is evaluated on all inputs, so its legs must stay short everywhere. The two terminals at either end of a gadget are joined by a path of length at most five that does not depend on the input, through the city $1$ or $6$ or its four-vertex expansion; padding is confined to a cycle vertex. So an edge that is present on one input can be replaced on every other input by a walk of length at most $5+1+5=11$, which moves to the terminal that now plays the required role, takes its edge, and moves back at the other end if necessary. Edges that are present on all inputs need no replacement. Hence every leg of a selected order, which has length at most two on its own input, has length at most $22$ on every input.

\begin{lemma}[One common graph of maximum degree four]\label{tsp-lem:host-graph}
The union $H$ of all possible edges, over all right-hand sides, has maximum degree at most four, and $D_H\le D_G\le11D_H$ on all pairs of cities, for every graph $G$ of the construction.
\end{lemma}
\begin{proof}
The two labels at every link are equal, both along the links and across the copies. A terminal of index $i$ can therefore be joined only to the terminal of the same index at its link partner, and this edge is present exactly when the common label equals $i$. So a terminal has at most two fixed neighbors, in its gadget, at most one possible link neighbor and at most one possible pentagon neighbor. A pentagon vertex attached to terminals has two neighbors in the pentagon and at most two possible terminals. All other neighborhoods are fixed. Hence $H$ has maximum degree at most four. Since $G\subseteq H$, we have $D_H\le D_G$, and the rerouting argument above gives $D_G\le11D_H$ on all pairs: replace each edge of a shortest path in $H$ by its detour in $G$. The presence of each edge reads at most one label.
\end{proof}
By the ball argument of \cref{tsp-rem:paths}, $k=L\,4^{24}$ suffices for the relevant costs. We need no such statement for arbitrary shortest paths.

\begin{lemma}[No bridges]\label{tsp-lem:bridges}
Every graph of the construction is connected and has no bridges.
\end{lemma}
\begin{proof}
We first consider the graph before the vertices of degree two are expanded. Every gadget edge lies on one of the cycles $012340$ and $345673$. Each pentagon is a cycle, and all cycle paths lie on a cycle that uses the edge $F_0G_0$ at every row. Each gadget is joined to this connected subgraph of pentagons and cycle paths by two row edges, neither of which is a bridge. Hence each copy is connected and has no bridges, even before its links are added. The two copies are joined by at least two connections, so none of these is a bridge either. Expanding a vertex of degree two into a path preserves the cycles through it, and adding the matching edges cannot create a bridge.
\end{proof}

\begin{proof}[Proof of the graph rows of \cref{tsp-thm:tsp}]
Let $\kappa_0=36$ for subcubic and $\kappa_0=60$ for cubic graphs. We take $n=\lfloor N/(\kappa_0W)\rfloor$ and $m=Wn$, and pad by $N-\kappa_0m$ vertices, an even number in the cubic case. For large $N$ we have $N\le(\kappa_0+0.001)m$ and $d=\Omega(N)$. We take $\gamma=1.0000008$ and $\beta=1.000001$. The excess in \cref{tsp-eq:graphicyes} is at most $0.0000062m\le(\gamma-1)N$, while
\[
 (1.00588\beta-1)36.001<0.2119,\qquad (1.00353\beta-1)60.001<0.2119.
\]
\Cref{tsp-lem:local} with $M_0=22$, together with \cref{tsp-eq:graphicno}, gives the bounds, and the minimum of the finitely many exponent constants is a common $c>0$.
\end{proof}

\subsection{The degree-two boundary}\label{tsp-sec:degree2}
For completeness there is an exact linear formulation of size $O(N^3)$ for the truncated costs of every simple graph of maximum degree two, even disconnected, and for full shortest paths of connected such graphs. We take edge variables of the complete graph in the unit box, require degree two everywhere, and enforce $x(\delta(S))\ge2$ on proper nonempty cuts. For a polynomial-size extension we choose a root and send two units of flow to each other city separately, with each directed arc bounded by its undirected variable. Conservation gives all cut bounds. Each cyclic order supports these flows along its two directions, independent of the graph.

In the truncated case a Hamiltonian cycle of edges of cost one attains $N$. Otherwise, with $j$ components of the unit graph the optimum is $N+j$: open each cycle component and concatenate all resulting paths and isolated vertices. Every proper component on $l$ vertices has internal mass at most $l-1$ by the cut and degree constraints. If the entire unit graph, the graph of the pairs of cost one, is one path the same bound follows from unit capacities. Thus the fractional objective is at least $N+j$. For connected shortest paths, a cycle again attains $N$. A path metric is the sum of the cut metrics from its $N-1$ edges; each cut has mass at least two, and path order followed by a return to the start attains $2(N-1)$.
 \section{Explicit matroids}\label{app:matroids}
This appendix proves \cref{thm:intro-matroids}. Give a matroid to the greedy algorithm: for every weight vector, sorting followed by one independence query per element finds an optimal basis. A formulation must instead fix one feasible region, one point for each basis or independent set and one affine objective for each weight vector, exact at all these points. We show that for suitable explicit matroids this costs nearly exponential size at every fixed factor below two, although the greedy algorithm runs in polynomial time. At factor $\alpha\ge1$ we require $L_w(p)\le\alpha\max_If_w(I)$ on the feasible region for maximization, and $L_w(p)\ge\min_Bf_w(B)/\alpha$ for minimization. Every assertion concerns this simultaneous guarantee, not the optimization of one given objective.

We put $\budget(N)=(\log N)^{5/2}(\log\log N)^3$ for sufficiently large $N$.
\begin{theorem}[An explicit family of matroids \leanverifiedfor{except running times}]\label{mat-thm:explicit}
There are elementary split matroids $M_N$ on every sufficiently large ground size $N$, with polynomial-time deterministic construction and independence testing, having the following properties.
\begin{enumerate}
\item For each fixed $1\le\alpha<2$, every linear or semidefinite formulation of maximum-weight bases or independent sets at factor $\alpha$ needs size $\exp(\Omega_\alpha(N/\budget(N)))$, even for zero-one weights. At two, $2N+1$ inequalities suffice for all nonnegative weights.
\item For every fixed finite $\alpha\ge1$, minimum-cost bases require size $\exp(\Omega_\alpha(N/\budget(N)))$ for zero-one costs, or for two positive integer costs chosen as a function of $\alpha$ alone.
\item The base and independence polytopes each require at least $\exp(\Omega(N/\budget(N)))$ inequalities in any linear extension and at least this order in any semidefinite lift.
\end{enumerate}
The matroids are chosen before the factors. For zero-one minimum costs and $1\le\alpha\le\kappa_0N^a$, fixed $\kappa_0>0$ and $0\le a<2/3$, the size lower bound is $\exp(\Omega_{\kappa_0,a}(N^{1-3a/2}/\budget(N)))$.
\end{theorem}

\begin{theorem}[A fixed cutoff below two \leanverifiedfor{except running times}]\label{mat-thm:cutoff}
If the sequence may depend on a fixed $1\le b<2$, the explicit construction in \cref{mat-thm:explicit} works simultaneously for maximization factors through $b$ with $\budget(N)$ replaced throughout by $(\log N)^{5/2}$. Without the efficient-oracle requirement, the same assertions hold with $\budget(N)$ replaced by $1$.
\end{theorem}

We prove \cref{mat-thm:explicit} and the explicit part of \cref{mat-thm:cutoff} in \cref{mat-sec:explicit}, and the probabilistic part of \cref{mat-thm:cutoff} in \cref{mat-sec:random}. \Cref{mat-rem:context} at the end of this appendix discusses the scope of the results.

In the terms of \cref{sec:chosen}, the row strings are serialized Reed--Solomon codewords, which are uniform on small sets of bits by \cref{lem:rs}, and the selected solutions are bases built from shifted codewords. The normalized slack of such a basis is the average distance between the inner encodings of corresponding symbols, minus a margin $\eta$; it is a sum of $h$-juntas of the serialized row string (\cref{mat-rem:direct}), and alternatively a change of alphabet reduces it to a shifted Hamming matrix (\cref{mat-prop:change}). We now outline the construction. The matroids are defined by a family of \emph{centers}, sets of elements that are pairwise far apart, and caps on how many elements of each center an independent set may contain (\cref{mat-sec:packing}). The centers come from a Reed--Solomon code over $\F_{2^h}$ whose symbols are written in a smaller alphabet by an inner code. For a center, the objective counts the elements of a basis outside it; on suitable bases this is a Hamming distance between codewords, and \cref{mat-sec:distance} turns it into a lower bound.

Two difficulties remain. First, the description of the matroid needs a code with large distance that can be decoded, whereas the rank bound needs exact uniformity on small sets of coordinates, and a redundant inner code may create very short dependencies among its bits. We therefore represent each field symbol twice: by the redundant inner code for the matroid, and by a bijective binary serialization for the rank bound. A nonnegative correction of polynomial rank connects the two (\cref{mat-prop:change}). Second, the input to an independence oracle is an arbitrary set of elements, not a codeword. We decode distances from sets, allowing every possible number of elements at each coordinate, with the generalized minimum distance method (\cref{mat-sec:gmd}). \Cref{mat-sec:explicit} chooses the parameters and proves \cref{mat-thm:explicit}.

\subsection{The rank bound used in the construction}\label{mat-sec:distance}
The sources of bounded independence here are Reed--Solomon codes (\cref{lem:rs}). We use \cref{cor:distance} in the following form, which is the running example for strings of length $l$. Suppose two lists $u_x,v_y$ of strings of length $l$ carry $2j$-wise uniform distributions, $j\ge1$. If $0<\xi\le1$ and $M_{xy}=\ham(u_x,v_y)/l-\xi\ge0$ for all pairs, then
\begin{equation}\label{mat-eq:distance}
 \xi\exp(c_1j\xi^{3/2})\le c_2\min\{\rankp M,(\psdr M)^2\}.
\end{equation}
If $M$ arises from the slack matrix of a formulation of size $q$ by selecting sound instances and solutions, scaling rows by nonnegative factors and adding nonnegative constants to rows, then $\rankp M\le q+1$ for an LP and $\psdr M\le q+1$ for an SDP (\cref{thm:factorization}); both ranks are subadditive under sums, and $\psdr M\le\rankp M$. We use the field to obtain uniformity, but we do not ask the bits of a redundant codeword to be uniform. Instead we recover the matrix in \cref{mat-eq:distance} from the matroid slack by adding a matrix with a small nonnegative factorization.

\subsection{From a packing to optimization slacks}\label{mat-sec:packing}
Let $E$ be the ground set. We choose $m$-element subsets $A_x$, the \emph{centers}, and an integer $1\le d<m$ such that any two centers share at most $m-2d$ elements:
\begin{equation}\label{mat-eq:packing}
 |A_x\cap A_{x'}|\le m-2d\quad(x\ne x').
\end{equation}
Declare a set independent if it has at most $m$ elements and at most $m-d$ elements in each center:
\begin{equation}\label{mat-eq:matroid}
 I\in\indep\quad\Longleftrightarrow\quad |I|\le m,\quad |I\cap A_x|\le m-d\quad\text{for all }x .
\end{equation}
In every application there is at least one independent set of size $m$. Extra ground elements outside every center are allowed.

\begin{lemma}[Center caps \leanverified]\label{mat-lem:cap}
Suppose that some set of $m$ elements is independent. Then the system in \cref{mat-eq:matroid} is a matroid of rank $m$ and, writing $\bases$ for the bases, for every $x$,
\[
 \max_{I\in\indep}|I\cap A_x|=\max_{B\in\bases}|B\cap A_x|=m-d,
 \qquad \min_{B\in\bases}|B\setminus A_x|=d.
\]
\end{lemma}
\begin{proof}
This is a special case of \citet*[Theorem~6]{BercziKiralySchwarczYamaguchiYokoi2023}. Below size $m$ at most one cap can be tight: two tight intersections would have union of size at least $2(m-d)-(m-2d)=m$. If $|I|<|J|$ for independent sets $I,J$ and no cap is tight at $I$, any new element of $J$ works. Otherwise $J$ contains more elements outside the unique tight center than $I$, and a new one of these works. This proves augmentation; heredity is immediate. Any $m-d$ elements of $A_x$ form an independent set and extend to a basis. This proves all three assertions on the full solution sets.
\end{proof}

We now choose the centers. The ground set is the grid $[m]\times[Q]$ of positions and letters, possibly with some extra elements. A word $z\in[Q]^m$ corresponds to the set $A(z)=\{(j,z_j):1\le j\le m\}$, so $|A(z)\cap A(z')|$ is the number of positions in which $z$ and $z'$ agree. We fix a field $\F_{2^h}$ with $K$ distinct evaluation nodes $v_1,\ldots,v_K$, an inner code $U:\F_{2^h}\to[Q]^L$ with minimum distance at least $D>0$ and an integer $1\le k<K$, and we put $m=KL$. For polynomials $P$ and $P'$ of degree less than $k$ we write
\[
 x(P)=(P(v_i))_{i=1}^K,\qquad y(P')=(v_i^k+P'(v_i))_{i=1}^K.
\]
The centers are the sets $A(U(x(P)))$, where $U$ is applied to each symbol. They index the rows of our lower-bound matrix, and its columns are the sets $B_{P'}=A(U(y(P')))$ of the shifted words $y(P')$. We take
\begin{equation}\label{mat-eq:d}
 1\le d\le\lfloor (K-k)D/2\rfloor .
\end{equation}
Two different centers agree in fewer than $k$ field symbols, and a center and a column agree in at most $k$, because the corresponding differences are nonzero polynomials of degree less than $k$ and of degree $k$, respectively. Each disagreeing symbol gives at least $D$ disagreeing letters after inner encoding. Hence two centers share at most $m-(K-k+1)D\le m-2d$ elements, which is \cref{mat-eq:packing}, and every column meets every center in at most $m-(K-k)D\le m-2d$ elements, so every column is a basis. The columns need not be optimal for any of the row objectives.

\subsubsection{The cost certificate}
On the displayed bases put
\[
 f_P(B)=|B\setminus A_{x(P)}|,\qquad
 \frac{f_P(B_{P'})}{m}=\frac1K\sum_{i=1}^K c(x_i,y_i),\quad c(a,b)=\frac{\ham(U(a),U(b))}{L}.
\]
Here and below $A_{x(P)}$ denotes the center after inner encoding. We consider three objectives at a factor $\alpha$, that is, with the guarantees $C=\alpha\OPT$ and $S=\OPT$ for maximization and with $C=\OPT/\alpha$ and $S=\OPT$ for minimization; with these guarantees every instance is sound. For each objective the slack of the basis $B_{P'}$, suitably normalized, equals $T_{P,P'}=f_P(B_{P'})/m-\eta$, where $\eta$ is given in the following table.
\begin{center}
\begin{tabular}{@{}ll@{}}\toprule
Objective & Subtraction $\eta$\\\midrule
Maximize intersection with the center & $1-\alpha(1-d/m)$\\
Minimize outside cost & $d/(m\alpha)$\\
Minimize $m+t f_P(B)$, $t$ a positive integer & $(d/m-(\alpha-1)/t)/\alpha$\\\bottomrule
\end{tabular}
\end{center}
We verify the table. In the first row the optimum is $m-d$ by \cref{mat-lem:cap}, and we divide the slack $\alpha(m-d)-|B\cap A_{x(P)}|$ by $m$; since $|B\cap A_{x(P)}|=m-f_P(B)$ for a basis $B$, this gives the stated $\eta$. The same computation applies to independent sets, restricted to the basis columns. In the second row we divide the slack $f_P(B)-d/\alpha$ by $m$. In the last row every element costs $1$, the elements outside the center cost $1+t$, the optimum is $m+td$, and we divide the slack $m+tf_P(B)-(m+td)/\alpha$ by $mt$. The lower bound below is useful only when $\eta>0$.

\begin{proposition}[Changing alphabet \leanverified]\label{mat-prop:change}
For every such formulation with $0<\eta\le1$ and $k\ge2$,
\begin{equation}\label{mat-eq:size}
 \frac{\eta}{h}\exp\!\left(c_1 k(\eta/h)^{3/2}\right)
 \le c_2(q+1+K2^h)^2
\end{equation}
with absolute positive constants. For LPs one may omit the square.
\end{proposition}
\begin{proof}
We fix any bijection $\operatorname{bin}:\F_{2^h}\to\{0,1\}^h$, the \emph{serialization}, and let $P,P'$ be independent uniform polynomials of degree less than $k$. By \cref{lem:rs}, with the fixed words $0$ and $(v_i^k)_i$, the words $\operatorname{bin}(x)$ and $\operatorname{bin}(y)$, serialized symbol by symbol, are $k$-wise uniform on bits.

We compare the binary distance with the slack. Since $0\le c(a,a')\le1$ and $c(a,a)=0$, we have $\ham(\operatorname{bin}(a),\operatorname{bin}(a'))-c(a,a')\ge0$ for all symbols $a,a'$, and the exact identity
\begin{align*}
 Kh\left(\frac{\ham(\operatorname{bin}(x),\operatorname{bin}(y))}{Kh}-\frac{\eta}{h}\right)&=K T_{P,P'}+R_{P,P'},\\
 R_{P,P'}&=\sum_{i=1}^K\sum_{a\in\F_{2^h}}
  \big(\ham(\operatorname{bin}(x_i),\operatorname{bin}(a))-c(x_i,a)\big)\ind[y_i=a].
\end{align*}
holds. Each term of $R$ is a nonnegative function of $x_i$ times the indicator of $y_i=a$, so $\rankp R\le K2^h$. The left side is therefore the sum of $K$ times the normalized slack matrix and of a nonnegative matrix of nonnegative rank at most $K2^h$, and by \cref{mat-sec:distance} its nonnegative rank, for a linear formulation, or its positive semidefinite rank, for a semidefinite one, is at most $q+1+K2^h$. Applying \cref{mat-eq:distance} with $j=\lfloor k/2\rfloor$ and $\xi=\eta/h$ proves \cref{mat-eq:size}.
\end{proof}

\begin{remark}[A direct alternative]\label{mat-rem:direct}
When $h\le\lfloor k/2\rfloor$, \cref{thm:chosen} applies directly, without a correction. For a fixed column $y$ and a variable list of $h$-bit blocks $z_i$, use
\[
 F_y(z)=\frac1K\sum_{i=1}^K c(\operatorname{bin}^{-1}(z_i),y_i)-\eta .
\]
This is the slack of the chosen basis on the serialized word $\operatorname{bin}(x)$, and it equals $-\eta$ at $\operatorname{bin}(y)$. Each summand reads $h$ bits and, after division by $K$, has oscillation at most $1/K$. The criterion gives the same exponential term as \cref{mat-eq:size} with no $K2^h$ correction. The distance argument above works also when a symbol has more bits than the available degree.
\end{remark}

\subsection{Decoding subsets, not just words}\label{mat-sec:gmd}
By definition, a set is independent if it has at most $m$ elements and violates no cap. Checking the $2^{hk}$ caps one by one, one for each polynomial, would take exponential time. Instead we decode: if some cap is violated, the set is close to the corresponding center, and the polynomial of that center can be recovered by the generalized minimum distance method of \citet*{Forney1966}. The input set may contain several elements, or none, at a position; the distance $e_i$ below accounts for both.

\begin{lemma}[Independence oracle \leanverifiedfor{correctness}]\label{mat-lem:oracle}
Under \cref{mat-eq:d}, if the field and the inner table are available, independence is decidable deterministically in time polynomial in $N$, $2^h$ and the table size. At most $K+1$ errors-and-erasures decoding attempts suffice.
\end{lemma}
\begin{proof}
We reject if $|I|>m$. Otherwise we partition the grid part of $I$ into $K$ blocks $I_i\subseteq[L]\times[Q]$, one for each node, and ignore the padding. For a symbol $\beta\in\F_{2^h}$ let $V_\beta=A(U(\beta))$ within a block, and measure the distance of the block from $\beta$ by
\[
 e_i(\beta)=\tfrac12|I_i\mathbin{\triangle}V_\beta|.
\]
This is the Hamming distance when $I_i$ is a transversal, that is, has exactly one element at each position. In general $e_i(\beta)$ is a multiple of $\tfrac12$, and $e_i(\beta)+e_i(\beta')\ge D$ for $\beta\ne\beta'$ by the triangle inequality. If $P$ violates its cap, then
\begin{equation}\label{mat-eq:violation}
 \sum_i e_i(P(v_i))=\tfrac12\left(m+\sum_i|I_i|-2|I\cap A_{x(P)}|\right)<d.
\end{equation}

For each block we choose a symbol $\beta_i$ that minimizes $e_i$, with a fixed rule for ties, and give it the \emph{reliability} $w_i=\max\{0,1-2e_i(\beta_i)/D\}$. For a threshold $\theta\in(0,1)$ we retain $\beta_i$ if $\theta<w_i$ and erase it otherwise. We first show that a uniformly random threshold succeeds on average. We charge one for an erasure, two for a retained wrong symbol and zero for a retained correct symbol. At $a=P(v_i)$ the expected charge is at most $2e_i(a)/D$: if $a=\beta_i$, it is $1-w_i\le2e_i(a)/D$; if $a\ne\beta_i$ and $w_i>0$, it is at most $1+w_i=2-2e_i(\beta_i)/D\le2e_i(a)/D$; and if $w_i=0$, the symbol is erased, and every symbol has distance at least $D/2$ from the block, so the charge one is again at most $2e_i(a)/D$. By \cref{mat-eq:violation} the expected total charge is therefore less than $2d/D\le K-k$. Hence some threshold gives $n_0$ erasures and $n_1$ errors with $n_0+2n_1<K-k$. We try one rational threshold in every open interval between consecutive distinct values of $0,1,w_1,\ldots,w_K$. The endpoints have measure zero, so this deterministic list contains a successful threshold whenever a cap is violated.

It remains to decode the retained symbols, as in the decoder of Welch and Berlekamp~\citep*{WelchBerlekamp1986}. Let $l=K-n_0$ be the number of retained positions; we skip trials with $l<k$. We put $\tau=\lfloor(l-k)/2\rfloor$ and solve on the retained positions the linear equations
\begin{equation}\label{mat-eq:welch}
 Q_0(v_i)=\beta_iE_0(v_i),\qquad E_0=X^\tau+E_1,\quad \deg E_1<\tau,\quad \deg Q_0<k+\tau.
\end{equation}
If $n_1\le\tau$, a monic $E_0$ of degree $\tau$ that vanishes at all errors gives the solution $Q_0=PE_0$. Conversely, for every solution the polynomial $Q_0-PE_0$ vanishes at the at least $l-n_1\ge l-\tau\ge k+\tau$ correct retained positions and has degree less than $k+\tau$, so it is zero. Division therefore recovers $P$ on a successful trial. We skip inconsistent systems and inexact divisions, and we reject only after checking directly that the decoded polynomial violates its cap. So there is no false rejection, and by the argument above a violated cap is always found.
\end{proof}

\begin{example}[Missing and repeated positions]\label{mat-ex:gmd}
At one coordinate a missing position contributes $1/2$ to every symbol distance. Two chosen elements contribute $1/2$ to either matching symbol and $3/2$ to a nonmatching symbol. These are exactly the contributions needed for \cref{mat-eq:violation}; replacing a double choice arbitrarily by one letter would not justify that inequality.
\end{example}

\subsection{A deterministic family with a sharp threshold}\label{mat-sec:explicit}
We take the entire field as the set of nodes, so $K=2^h$. For an integer $a\ge2$ we put
\begin{equation}\label{mat-eq:parameters}
 k=\lfloor K/a\rfloor,\qquad L=ah,\qquad Q=16a,\qquad D=L-h,
 \qquad d=\lfloor(K-k)D/2\rfloor .
\end{equation}
The number of grid elements is $N_h=KLQ=16Ka^2h$. We will either fix $a$ or let it grow very slowly. The alphabet $[Q]$ of the inner code need not be a field.

\begin{lemma}[Inner codes \leanverifiedfor{except running time}]\label{mat-lem:inner}
There is a deterministic polynomial-time construction of $K$ words of length $L$ on $[Q]$ with pairwise distance at least $D$.
\end{lemma}
\begin{proof}
We add one word at a time and choose its letters one at a time, by the method of conditional expectations. For a trial word $u$ let its potential be $\sum_z4^{|\{j:u_j=z_j\}|}$, the sum over the previous words $z$. For independent uniform letters its expectation is at most
\[
 K(1+3/Q)^L\le 2^h e^{3h/16}<4^h.
\]
We choose each new letter so that the conditional expectation of the potential, given the letters chosen so far, does not increase. Then the final potential is less than $4^h$, so no previous word agrees with the new one in $h$ positions, and the distance is at least $D=L-h$. At a prefix of length $i$ the conditional expectations share the positive factor $(1+3/Q)^{L-i}$, which may be discarded, so all comparisons are exact integer operations of polynomial bit length.
\end{proof}

We restate the theorem before proving it.
\begin{restated}{mat-thm:explicit}
There are elementary split matroids $M_N$ on every sufficiently large ground size $N$, with polynomial-time deterministic construction and independence testing, having the following properties.
\begin{enumerate}
\item For each fixed $1\le\alpha<2$, every linear or semidefinite formulation of maximum-weight bases or independent sets at factor $\alpha$ needs size $\exp(\Omega_\alpha(N/\budget(N)))$, even for zero-one weights. At two, $2N+1$ inequalities suffice for all nonnegative weights.
\item For every fixed finite $\alpha\ge1$, minimum-cost bases require size $\exp(\Omega_\alpha(N/\budget(N)))$ for zero-one costs, or for two positive integer costs chosen as a function of $\alpha$ alone.
\item The base and independence polytopes each require at least $\exp(\Omega(N/\budget(N)))$ inequalities in any linear extension and at least this order in any semidefinite lift.
\end{enumerate}
The matroids are chosen before the factors. For zero-one minimum costs and $1\le\alpha\le\kappa_0N^a$, fixed $\kappa_0>0$ and $0\le a<2/3$, the size lower bound is $\exp(\Omega_{\kappa_0,a}(N^{1-3a/2}/\budget(N)))$.
\end{restated}
\begin{proof}[Proof of \cref{mat-thm:explicit}]
We take $a=\max(2,\lfloor\log_2 h\rfloor)$ for $h\ge2$. For a requested $N$ we use the largest $h$ with $N_h\le N$ and add $N-N_h$ elements outside all centers. Consecutive grid sizes have bounded ratio, so $N=\Theta(Ka^2h)$, $h=\Theta(\log N)$ and $a=\Theta(\log\log N)$. In particular
\begin{equation}\label{mat-eq:rates}
 \frac{d}{m}=\frac12(1-k/K)(1-1/a)+O(1/m)\longrightarrow\frac12,
 \qquad \frac{k}{h^{3/2}}=\Theta\left(\frac{N}{\budget(N)}\right).
\end{equation}
The field can be constructed by testing the $2^h$ monic binary polynomials of degree $h$ for irreducibility by trial division up to degree $\lfloor h/2\rfloor$, which takes time polynomial in $N$. \Cref{mat-lem:inner,mat-lem:oracle} take deterministic polynomial time, including exact comparisons and Gaussian elimination. Sorting and the greedy algorithm solve maximum-weight basis; negating the weights solves minimum-cost basis, and deleting nonpositive weights suffices for maximum-weight independent sets. These algorithms run in time polynomial in the bit length of rational inputs.

By \cref{mat-eq:rates} the subtraction $\eta$ of the table tends to $1-\alpha/2>0$ for maximization at every fixed $\alpha<2$, and to $1/(2\alpha)>0$ for zero-one minimum costs at every fixed $\alpha$; taking any fixed integer $t>2(\alpha-1)$ keeps the subtraction for two positive costs bounded away from zero as well. In \cref{mat-eq:size} the loss $K2^h=K^2$ is polynomial, and the prefactor and the square change only the constant in the exponent for large $N$. This proves the claimed lower bounds. For $\alpha\le\kappa_0N^{a_0}$ the zero-one subtraction is $\Omega_{\kappa_0}(N^{-a_0})$, so the exponent is $\Omega_{\kappa_0}(N^{1-3a_0/2}/\budget(N))$. For $a_0<2/3$ it still dominates $\log N$.

At factor two we use the constraints $0\le z_e\le1$ and $\sum_e z_e\le m$, and the incidence vectors as points, which give exact values. For nonnegative weights the maximum over these constraints is the sum of the $m$ largest weights. The $m-d$ largest weights belong to an independent set, which extends to a basis, and they capture at least half of this sum, since $d\le m/2$. For the weights of the centers alone, the constraints $z_e\ge0$ and $\sum_ez_e\le m$ suffice, since $m\le2(m-d)$.

Finally, an extension of either polytope gives a common exact maximization formulation: choose a preimage of every incidence vector and compose the weight functions with the projection. More generally, the argument applies to every image that contains the base polytope and is contained in the independence polytope, because the maximum of a nonnegative weight is the same on both. We use the bounds at $\alpha=1$.
\end{proof}

\begin{proof}[Explicit part of \cref{mat-thm:cutoff}]
We fix $a$ so large that $b(1-(1-1/a)^2/2)<1$. The limit of $d/m$ is now $(1-1/a)^2/2$, and $k/h^{3/2}=\Theta_b(N/(\log N)^{5/2})$. The same proof applies, with the cost increment $t$ chosen larger than $2(\alpha-1)/(1-1/a)^2$.
\end{proof}

\subsection{What changes without an efficient oracle?}\label{mat-sec:random}
\begin{proof}[Probabilistic part of \cref{mat-thm:cutoff}]
We choose an integer $\ell\ge3$ with $b\le2\ell/(\ell+2)$ and put $h=4\ell$, $m=128\ell n$, $\kappa=128n$, $r=64(\ell+1)n$ and $d=m-r$. We use a uniformly random binary linear map from $m+1$ bits to $hm$ bits, grouped into $m$ symbols of $h$ bits. The two distributions fix the last input bit to zero and to one, respectively, and make the other input bits uniform.

For a nonzero input, the probability that the output vanishes on a given set of $\kappa$ blocks is $2^{-\kappa h}$. A union bound over the nonzero inputs and the sets of blocks gives at most $2^{m+1+m-\kappa h}\le1/4$. So we may require that any two different words agree in fewer than $\kappa$ symbols. For a fixed nonempty set of at most $2n$ output bits, the probability that its parity has zero coefficient on all of the first $m$ input bits is $2^{-m}$, and the number of such sets satisfies
\[
 \sum_{i=1}^{2n}\binom{hm}{i}\le(4h)^{2n}(1+1/(4h))^{hm}
 \le 2^{8hn+m/2}\le 2^{m-2}.
\]
So this failure has probability at most another $1/4$, and some linear map makes both distributions $2n$-wise uniform on bits while ensuring the stated symbol distance.

We take the first words as centers on the grid $[m]\times[2^h]$ and the second words as basis columns. Since $2r=m+\kappa$, the cap construction applies. The argument of \cref{mat-prop:change} needs only bit uniformity, not polynomials: we use $K=m$, $c(z,z')=\ind[z\ne z']$ and $j=n$ in \cref{mat-eq:distance}, and the correction has at most $m2^h$ terms. For $\alpha\le b$ the maximization subtraction is at least $1/(\ell+2)$, and $d/m\ge1/4$ handles minimization as before. We take $n=\lfloor N/(128\ell\,2^h)\rfloor$ and pad. Since $h$ and $\ell$ are fixed, the exponent is linear for fixed factors. Nothing in this counting argument supplies an efficient independence test.
\end{proof}

\begin{proposition}[Upper bound for the class \leanverified]\label{mat-prop:class}
For any rank-$m$ elementary split presentation $|I|\le m$, $|I\cap H_i|\le r_i$ with $|H_i\cap H_j|+m\le r_i+r_j$ for $i\ne j$, a common factor-two LP for all nonnegative maximization weights has at most $2N+2$ inequalities.
\end{proposition}
\begin{proof}
At most one cap satisfies $r_i<m/2$, since two such caps would give $|H_i\cap H_j|+m\le r_i+r_j<m$. We add only this cap, $z(H)\le r_0$, to the box constraints $0\le z_e\le1$ and the cardinality constraint $\sum_ez_e\le m$, with $H=\varnothing$ and $r_0=0$ if there is no such cap; this gives $2N+2$ inequalities. Every feasible $z$ and every $W\subseteq E$ satisfy
\[
 z(W)\le j=\min\{m,|W\setminus H|+\min(|W\cap H|,r_0)\}.
\]
One can take $j$ elements of $W$ that meet the retained cap, and any $\lceil j/2\rceil$ of them meet every cap, since all other caps are at least $m/2$. So $z(W)\le2\operatorname{rank}_M(W)$. For a nonnegative weight function, the greedy algorithm takes a maximal independent subset of every prefix of the elements sorted by weight, so one independent set attains the ranks of all upper level sets simultaneously. Multiplying the inequalities $z(W)\le2\operatorname{rank}_M(W)$ for these level sets by the successive differences of the weights and summing, that is, integrating over the levels, shows that the weight of $z$ is at most twice the maximum weight of an independent set. A diagonal pencil gives a semidefinite formulation of the same order.
\end{proof}

\subsection{Scope and representability}
\begin{remark}[Context and scope]\label{mat-rem:context}
\citet*{Rothvoss2013} obtained exponential extension complexity for matroids by counting. \citet*{Aprile2022} and \citet*{FerroniSchroeter2025} discuss the question of explicit examples. \Cref{mat-thm:explicit} gives an efficiently optimizable sequence and a nearly exponential lower bound. In contrast, virtual extended formulations, a more general model, do capture polynomial-time optimization \citep*{KolmanKorecekTiwary2026}. It does not establish $2^{\Omega(N)}$ for an explicit family. The exponential part of \cref{mat-thm:cutoff} does not give a polynomial-time oracle. The Lean badges refer only to the indicated parts of the statements. Lean checks the lower bounds of \cref{mat-thm:explicit} and of the explicit part of \cref{mat-thm:cutoff} for every enumeration of the field and every inner code with the required distance, together with the correctness of the independence test, the factor-two formulations, \cref{mat-prop:change,mat-prop:class,mat-prop:repr} and the correctness of the deterministic construction of the inner code; the running times are argued on paper (\cref{sec:verification}). Our matroids are of the elementary split type of \citet*{BercziKiralySchwarczYamaguchiYokoi2023}. They are neither binary nor sparse paving for large parameters. In particular these results do not settle the representable case, the sparse paving question in \citet*{FerroniSchroeter2025}, or the circuit question discussed in \citet*{AprileFiorini2022}. We return to these distinctions below.
\end{remark}

The field is used to index the centers, not to represent the matroid. The following proposition makes the distinctions above precise, for every system \eqref{mat-eq:matroid} with a center and an independent set of $m$ elements, in particular for the matroids of \cref{mat-thm:explicit,mat-thm:cutoff}.
\begin{proposition}[Representability \leanverified]\label{mat-prop:repr}
Let $d\ge2$ and $m\ge d+2$, and let $A$ be a center.
\begin{enumerate}[label=\textnormal{(\arabic*)},leftmargin=*]
\item The restriction of the matroid to $A$ is the uniform matroid $U_{m-d,m}$.
\item Contracting $m-d-2$ elements of $A$ and deleting all elements outside $A$ leaves the uniform matroid $U_{2,d+2}$. In particular the matroid has a $U_{2,4}$ minor.
\item The matroid is not representable over any field with at most $d$ elements. In particular it is neither binary nor regular.
\item The matroid is not paving.
\end{enumerate}
\end{proposition}
\begin{proof}
(1) A subset of $A$ with at most $m-d$ elements meets every other center in at most $m-2d$ elements by \eqref{mat-eq:packing}, so it is independent; larger subsets of $A$ violate the cap of $A$. (2) follows from (1): if $S\subseteq A$ has $m-d-2$ elements, a set $J\subseteq A\setminus S$ is independent after contracting $S$ if and only if $J\cup S$ is independent, that is, if and only if $|J|\le2$; restricting further to four of the $d+2\ge4$ remaining elements gives $U_{2,4}$. (3) Since representability over a field is preserved under minors and a plane over $\F_q$ has only $q+1$ one-dimensional subspaces, $U_{2,d+2}$, and hence the matroid, is not representable over $\F_q$ for $d\ge q$; in particular for $q=2$. A regular matroid is representable over every field, so it is binary. (4) By (1), a subset of $A$ with $m-d+1$ elements is a circuit, and it is smaller than a basis, which has $m$ elements.
\end{proof}
Growing $d$ thus excludes every fixed finite field; this says nothing about representations over larger or infinite fields. The formal proof of (3) avoids minors: in a representation, the vectors of the $d$ remaining elements of $A$ lie, modulo the span of the vectors of $S$, in the plane spanned by the vectors of two further elements, and their two coordinates have pairwise distinct nonzero ratios, so $d\le q-1$.
For comparison, \citet*{AprileFiorini2022} give polynomial extensions for regular matroids, and \citet*[Theorem~1]{Aprile2026} gives $O(rN)$ inequalities at rank $r$.
 \section{Explicit sparse systems}\label{app:expanders}
We prove \cref{lem:explicit}. The matrix is the transpose of the parity-check matrix of an expander code in the sense of \citet*{SipserSpielman1996} and \citet*{Zemor2001}: a dependence among its rows is a codeword on the edges of an expander graph. A local code forbids a small positive number of selected edges at a vertex, and expansion then forbids small nonempty supports. We need only the independence of short sets of rows, not a decoding algorithm. The expander family is the standard square and zig-zag recursion of \citet*{ReingoldVadhanWigderson2002}; see also \citet*{HooryLinialWigderson2006}.

We describe regular graphs as in \citet*{ReingoldVadhanWigderson2002}. In a $D$-regular graph the edges at each vertex $v$ are numbered $1,\ldots,D$, and we call the pair $(v,i)$ the $i$th \emph{port} of $v$. The \emph{rotation map} sends $(v,i)$ to $(w,j)$ if the $i$th edge at $v$ leads to $w$ and is the $j$th edge at $w$; it is an involution on the set of ports. Loops and parallel edges are allowed. Its transition operator averages over the edges at a vertex. We write $\lambda$ for an upper bound on the operator norm of the transition operator on functions of mean zero, in the $L_2$ norm for the uniform distribution.

\begin{lemma}\label{ex:expander}
There is a constant $g>1$ such that for every fixed $\eps>0$ there are regular graphs on $g^i$ vertices, $i\ge0$, of a fixed degree $D_0$ with $\lambda<\eps$. Their rotation maps can be computed deterministically in time polynomial in $g^i$.
\end{lemma}
\begin{proof}
We take $r=2^{112}$ and $g=r^4$. We first need an $r$-regular graph on $g$ vertices with $\lambda\le1/100$. Let $h=2^{16}$ and choose $h$ independent uniform translations of $\F_2^{448}$ as ports of the Cayley graph. Each nonconstant character is an eigenvector whose eigenvalue is the mean of $h$ independent fair signs. By the bound $\cosh t\le e^{t^2/2}$, the probability that one of them exceeds $1/2$ in absolute value is at most $2g\exp(-h/8)<1$. A suitable list can therefore be found by finite search. Taking all walks of seven steps as ports gives degree $h^7=r$ and nonconstant eigenvalues of modulus at most $2^{-7}<1/100$.

We start with a single vertex of degree $r^2$, square the current graph to obtain degree $g$, and replace each vertex by a cloud of $g$ vertices, a copy of the small graph. A new edge takes one step in the cloud, crosses the rotation map of the squared graph, and takes one more step in the new cloud. The new degree is again $r^2$. If the old norm is at most $1/2$, so is the new one. Indeed, we decompose an input of mean zero as $u+v$, where $u$ is constant on clouds and $v$ is orthogonal to such functions. On $u$ the first step in the cloud is the identity. After crossing, the part constant on clouds has norm at most $\nm u_2/4$ by the squaring, and the orthogonal part has norm at most $\nm u_2/100$ after the last step. The contribution of $v$ is at most $\nm v_2/100$ because of the first step. The square of the norm of the sum is at most three times the sum of the squares of these bounds, hence at most $\nm{u+v}_2^2/4$.

Finally square each graph a fixed number $j$ of further times, with $(1/2)^{2^j}<\eps$. The rotation map of a square follows two ports and returns them in reverse order, and the zig-zag rotation map reverses its three moves. Each table entry needs a constant number of lookups in the previous tables, whose sizes grow geometrically, so all tables are computed in polynomial time.
\end{proof}

We now construct the matrices. We fix $k\ge1$ and put
\[
 L=6k,\qquad A_0=1024L^2,\qquad M=LA_0,\qquad \eps=1/M .
\]
We use \cref{ex:expander} with this $\eps$, and repeat each port $M$ times, keeping its copy number under the rotation map; this does not change the transition operator. We put $n=A_0D_0$, so the degree is now $MD_0=Ln$. By \cref{lem:regular} we fix a table of $Ln$ triples on $3n$ variables that is independent through $2D_0$. This table, the order of the ports and all choices at constant size are fixed once and for all, independently of the size.

At level $i$ let $X$ be the set of $g^i$ vertices, and take a left and a right copy of $X$. Each left vertex--port pair is joined to the right vertex--port pair given by the rotation map. Every vertex on either side carries its own $3n$ variables. A row of $A_i$ corresponds to an edge and reads the triple of its left port together with the triple of its right port. Every row therefore has six ones, every variable occurs in $L$ rows, and
\[
 m_i=Ln|X|,\qquad \frac{m_i}k=6n|X|
\]
is the number of variables. The ports at each left vertex are divided into $6n$ blocks of $k$ in a fixed order.

\begin{lemma}[Independence of the array \leanverified]\label{ex:tanner}
If $2Md\le|X|$, the array $A_i$ is independent through $2d$.
\end{lemma}
\begin{proof}
Suppose a nonempty set of at most $2d$ rows sums to zero. At every vertex incident to one of its edges, the selected local triples sum to zero, so more than $2D_0$ of the ports at that vertex are selected. Let $S$ and $T$ be the sets of incident vertices on the two sides, identified with subsets of $X$, and assume $|S|\ge|T|$; the rotation map is an involution, so either side can serve as the starting side. Let $P$ be the transition operator and $\mu=|T|/|X|$. Since at most $2d$ edges are selected and each vertex of $T$ has more than $2D_0$ of them, $\mu\le d/(D_0|X|)\le\eps$. Every $x\in S$ has more than $2D_0$ of its $MD_0$ ports leading into $T$, so $P\ind_T(x)>2/M=2\eps$. On the other hand
\[
 \eps^2\frac{|S|}{|X|}\le\nm{P(\ind_T-\mu)}_2^2\le\lambda^2\mu(1-\mu)<\eps^2\frac{|S|}{|X|},
\]
using $P\ind_T(x)-\mu>\eps$ on $S$ and $\lambda<\eps$, $\mu\le|S|/|X|$. This is a contradiction.
\end{proof}

\begin{proof}[Proof of \cref{lem:explicit}]
We take $g$ from \cref{ex:expander} and $D_1=Ln$, so $m_i=D_1g^i$. By \cref{ex:tanner}, $A_i$ is independent through $2\lfloor|X|/(2M)\rfloor\ge2\lfloor cm_i\rfloor$ with $c=1/(2MLn)$. The blocks are those of the ports, and the computation is polynomial by \cref{ex:expander}.
\end{proof}
 \section{Scope and formal verification}\label{sec:verification}
This appendix discusses what the technique uses and lists the formal proofs. The lower bound of \cref{thm:signed} uses two kinds of information. The two distributions bound the norms of the degree-$d$ projections of the factors through Bessel's inequality, and the polynomials $F_y$ determine the value of the separating functional on the particular matrix. How the polynomials are found and how costly it is to sample the distributions play no role. In particular \cref{thm:seed} and the random constructions are existence results. Bounded independence alone does not imply hardness: at $\eta=0$ the distance matrices \cref{eq:shifted} have small nonnegative rank.

\subsection{Formal proofs}
We use Lean~4.35.0 and Mathlib. All formal proofs of this paper are collected in the Lemmata entry \code{bounded-independence-lower-bounds} \citep*{PelleritiPokutta2026lemmata}, in the namespace \code{Lemmata.BoundedIndependence}. The Lemmata checker compiles its 476 modules, replays 15,951 constants in the kernel and confirms that they depend only on the standard axioms \code{propext}, \code{Classical.choice} and \code{Quot.sound}. The entry consists of the following developments; the first three were also compiled from source and replayed separately, with the same axioms.
\begin{enumerate}[label=\textnormal{(\arabic*)},leftmargin=*]
\item The library \code{FixedHost} by the first author contains the analytic estimates, the sparse systems, the linked families of \cref{cor:linked}, the TSP bounds and the probabilistic matroids. We replayed a pinned snapshot independently: 369 axiom reports and 232 modules.
\item The modules \code{Method}, \code{Stable}, \code{CSP} and \code{HighRate} contain the printed forms of the results of \cref{sec:form,sec:test,sec:chosen,sec:xor,sec:base} and \cref{app:csp,app:stable,app:tsp,app:matroids,app:expanders}. They use \code{FixedHost} for the analytic estimates and the separating functional, the graph modules of \citet*{OpenAI2026uniquegames} for the expander family, and the extended-formulation core of \citet*{Pokutta2026core} for formulations with guarantees, ranks, extension complexity and the stable-set polytope \citep*{Pokutta2026xc}. A combined check, which also covers the bipartite bounds of a separate paper of ours, compiled and replayed 388 modules and passed 164 axiom reports, 141 of them for this paper. A separate check confirms from the actual declaration dependencies that these proofs use the separating functional and no proximity or amplification theorem.
\item The library \code{LPPCP} contains two further explicit matroid families with weaker bounds, greedy optimization, and the decoder of Welch and Berlekamp~\citep*{WelchBerlekamp1986} used by \code{HighRate} (\cref{app:matroids}).
\item The modules \code{Paper} of the entry state the results whose printed form combines several theorems of these libraries: \cref{thm:intro-csp} with one system matrix for all problems, the layered version of \cref{lem:regular}, the absolute constant of \cref{thm:seed}, part~(i) of \cref{cor:linked} for every fixed fraction, \cref{mat-lem:cap} and the probabilistic part of \cref{mat-thm:cutoff}.
\end{enumerate}

The badges have the following meaning. A badge \leanverified{} means that the statement as printed is a theorem of one of these developments, with explicit values in place of the absolute constants and with the asymptotic phrases written out. A badge with a qualifier means that the qualified variant is such a theorem; the table below says how it differs. Results without a badge are proved on paper only. The axiom reports certify the proofs, not the hypotheses: every hypothesis of a stated theorem remains a hypothesis.

\Cref{tab:lean,tab:lean-app} list the main declarations. Names beginning with \code{Proof} are relative to the core library \code{Lemmata.\allowbreak ExtendedFormulations}, and names beginning with \code{BoundedIndependence} are relative to \code{Lemmata}. Names beginning with \code{Method}, \code{Stable}, \code{CSP}, \code{HighRate}, \code{LPPCP} or \code{Paper} are relative to \code{Lemmata.\allowbreak BoundedIndependence}, and all other names are relative to \code{Lemmata.\allowbreak BoundedIndependence.\allowbreak FixedHost.\allowbreak Rank}.
\begin{table}[tbp]
\centering\footnotesize
\begin{tabular}{@{}>{\raggedright\arraybackslash}p{0.17\linewidth}>{\raggedright\arraybackslash}p{0.43\linewidth}>{\raggedright\arraybackslash}p{0.34\linewidth}@{}}\toprule
Result & Lean declarations & Remarks\\\midrule
\Cref{thm:factorization} & \code{Proof.fcLP\_eq}, \code{Proof.fcSDP\_eq}, \code{Method.reduction\_ranks} & core library\\\addlinespace[2.4pt]
\Cref{thm:signed} & \code{Method.rank\_lower\_bound}; block version: \code{Method.block\_rank\_lower\_bound} & from \code{Local.Witness.nonnegative}, \code{.semidefinite}\\\addlinespace[2.4pt]
\Cref{thm:positive} & \code{Method.positive\_approximation} & from \code{PSD.positive\_approx}\\\addlinespace[2.4pt]
\Cref{prop:test} & \code{NNFactors.test}, \code{PSD.factor\_test} & \\\addlinespace[2.4pt]
\Cref{cor:distance} & \code{Method.shifted\_distance}; block version: \code{Method.block\_shifted\_distance} & from \code{separated}, \code{PSD.shift\_power}\\\addlinespace[2.4pt]
\Cref{lem:local-noise} & \code{Method.local\_noise} & from \code{Local.Budget}\\\addlinespace[2.4pt]
\Cref{thm:chosen} & \code{Method.chosen\_solutions} & \\\addlinespace[2.4pt]
\Cref{cor:blocks} & \code{Method.block\_solutions}; second-order cones: \code{Method.socp\_solutions}, \code{Method.soc\_blocks} & from \code{Proof.sdp\_farkas}\\\addlinespace[2.4pt]
\Cref{lem:linear-maps} & \code{evaluate\_uniform}, \code{translate\_uniform} & \\\addlinespace[2.4pt]
\Cref{lem:regular} & \code{Paper.Layered.layered\_supply}; also \code{regular\_supply}, \code{Paired.Layered.supply} & \\\addlinespace[2.4pt]
\Cref{lem:explicit} & \code{BoundedIndependence.explicit\_sparse}, from \code{Stable.Tanner.independent}, \code{Stable.Tanner.explicit} & not the running time\\\addlinespace[2.4pt]
\Cref{lem:rs} & \code{HighRate.rs\_strings}; for \cref{app:matroids}: \code{HighRate.row\_uniform}, \code{.col\_uniform} & \\\addlinespace[2.4pt]
\Cref{thm:seed} & \code{Paper.seed\_absolute}, from \code{Method.seed} & from \code{host\_at\_size}\\\addlinespace[2.4pt]
\Cref{cor:linked} & \code{BoundedIndependence.fixed\_and\_vanishing}, from \code{linked\_families}, \code{near\_41\_44} and their \code{PSD} versions & \\\addlinespace[2.4pt]
\Cref{prop:approximate} & \code{LPPCP.relative\_approximation} & \\\bottomrule
\end{tabular}
\caption{Lean declarations for the results of the main part. The remarks refer to the paragraphs after \cref{tab:lean-app}.}
\label{tab:lean}
\end{table}
\begin{table}[tbp]
\centering\footnotesize
\begin{tabular}{@{}>{\raggedright\arraybackslash}p{0.17\linewidth}>{\raggedright\arraybackslash}p{0.43\linewidth}>{\raggedright\arraybackslash}p{0.34\linewidth}@{}}\toprule
Result & Lean declarations & Remarks\\\midrule
\Cref{thm:intro-csp}, \cref{app:csp} & \code{CSP.csp\_one\_matrix}, one system matrix for all problems, from \code{CSP.xor\_guarantees}, \code{CSP.sat\_guarantees}, \code{CSP.xor\_bounds}, \code{CSP.sat\_bounds}, \code{CSP.stable\_bounds}, \code{CSP.cover\_bounds}, set cover and hitting set: \code{CSP.setcover\_bounds}; thresholds: \code{CSP.xor\_factor\_two}, \code{CSP.sat\_factor\_eight\_sevenths} & guarantees $(c,s)$ and factors\\\addlinespace[2.4pt]
\Cref{st:main,st:exact} & \code{Stable.exponential}, \code{Stable.Tanner.explicit}, \code{Stable.sparse\_graph\_conjecture}, \code{Stable.knapsack\_exponential}, \code{Stable.simultaneous} & not the running time\\\addlinespace[2.4pt]
\Cref{st:shift} & \code{Stable.shift} & \\\addlinespace[2.4pt]
\Cref{st:transfer} & \code{Stable.finite} & constants as for \cref{thm:signed}\\\addlinespace[2.4pt]
\Cref{st:subdivision} & \code{Stable.Odd.monotone}, \code{Stable.Odd.preserve} & \\\addlinespace[2.4pt]
\Cref{tsp-thm:tsp} & \code{BoundedIndependence.tsp\_bounds}, from \code{Paired.sparse\_exponential}, \code{Graphic.exponential\_graphic}; \code{Graphic.fixed\_union} & see below\\\addlinespace[2.4pt]
\Cref{tsp-lem:local} & \code{Method.chosen\_tours}; for $(1,2)$-metrics also \code{Local.TourGap.lp}, \code{Local.TourGap.sdp} & finite form, see below\\\addlinespace[2.4pt]
\Cref{mat-thm:explicit}, \cref{mat-lem:oracle,mat-lem:inner} & \code{HighRate.Family.explicit\_max}, \code{.explicit\_indep}, \code{.explicit\_min}, \code{.explicit\_min\_growing}, \code{.explicit\_pos}, \code{.explicit\_exact}, \code{.explicit\_test}, \code{.explicit\_factor\_two}; \code{HighRate.check\_indep}, \code{HighRate.exists\_words}, \code{HighRate.Greedy.paper\_words} & every inner code with the required distance; correctness of the test and of the greedy inner code; see below\\\addlinespace[2.4pt]
\Cref{mat-thm:cutoff} & \code{HighRate.Family.cutoff\_max}, \code{.cutoff\_indep}, \code{.cutoff\_min}, \code{.cutoff\_min\_growing}, \code{.cutoff\_pos}, \code{.cutoff\_exact}, \code{.cutoff\_test}, \code{.cutoff\_factor\_two}; probabilistic part: \code{Paper.Positive.probabilistic\_all} & not the running times\\\addlinespace[2.4pt]
\Cref{mat-prop:change} & \code{HighRate.alphabet\_max}, \code{.alphabet\_min}, from \code{.alphabet\_lp}, \code{.alphabet\_sdp} & \\\addlinespace[2.4pt]
\Cref{mat-lem:cap} & \code{Paper.Caps.grid\_caps}, from \code{Paper.Caps.center\_caps} & \\\addlinespace[2.4pt]
\Cref{mat-prop:class} & \code{HighRate.class\_upper} & from \code{SplitMatroid.Rules.Keep.weighted}\\\addlinespace[2.4pt]
\Cref{mat-prop:repr} & \code{HighRate.matroid\_representability}; for every system with uniform caps: \code{HighRate.Rules.flat\_indep\_iff}, \code{.uniform\_minor}, \code{.not\_representable}, \code{.not\_paving} & \\\addlinespace[2.4pt]
\Cref{app:matroids} & \code{LPPCP.Bases.RS.minimum\_positive}, \code{LPPCP.Bases.RS.Large.below\_two}, the two \code{polytopes} theorems, the \code{Greedy} namespace & weaker explicit families, see below\\\bottomrule
\end{tabular}
\caption{Lean declarations for the results of the appendices. The remarks refer to the paragraphs after the table.}
\label{tab:lean-app}
\end{table}

Some statements are proved on paper only: the polynomial running times in \cref{lem:explicit,st:main,st:exact} and \cref{mat-thm:explicit,mat-lem:oracle,mat-lem:inner}; the exact formulation at degree two in \cref{tsp-sec:degree2}; the instantiation of the block versions of \cref{thm:signed,cor:distance,thm:chosen} and of their second-order cone versions for the individual problems of the appendices, which gives the sentence on second-order cone formulations after \cref{cor:blocks}; and the extension of \cref{thm:signed} to distributions with unequal probabilities (\cref{rem:laws}).

\subsection{Notes on the formal statements}
\emph{The analytic part.} The declarations in \code{Method} state the results of \cref{sec:form,sec:test,sec:chosen,sec:xor,sec:base} as printed, with the ranks and formulation complexities of the core library and explicit absolute constants, and with uniform index sets, allowing repetitions, as in \cref{sec:uniform}. They are derived from the estimates of \code{FixedHost}. For $\rho=e^{-u}$ these have left side $\delta\exp(v(u)d)$, where for an absolute constant $B$
\[
 v(u)=\frac{1}{4(2B+1)}\left(\frac{1-e^{-u/16}}{1+e^{-u/16}}\right)^{3/2},
\]
and right sides $18r$ for a nonnegative factorization of size $r$ and $54r^2$ for a positive semidefinite factorization of order $r$. The inequality $1-e^{-u/16}\ge(1-e^{-u})/16$ gives $v(u)\ge c_0(1-\rho)^{3/2}$ with $c_0=32^{-3/2}/(4(2B+1))$, the constant $c_1$ of \code{Method.rank\_lower\_bound}. The matrix approximation of \code{FixedHost} bounds the $L_2$ error of each entry by $27e^{-v(u)d}\nm g_2$ for a common pointwise bound $g$ on the largest eigenvalue; summing over the entries gives the factor $r$ in \cref{thm:positive}. The factorization statements of \code{FixedHost} allow a free constant in each row, and free equations are eliminated by working in their affine solution space. \Cref{cor:blocks} is checked for formulations in any real vector space, and \code{Method.socp\_solutions} checks the bound $c_2(1+q+4D)$ for formulations over a product of a nonnegative orthant and Lorentz cones, which \code{Method.soc\_blocks} turns into block-diagonal ones with the added variables of the text after \cref{cor:blocks}. The block versions of \cref{thm:signed,cor:distance} are checked for matrices that are sums of matrices with positive semidefinite factorizations of orders $r_i$ and a matrix with a nonnegative factorization of size $r_0$, with $r_0+\sum_ir_i^2$ in place of the rank; for the slack of a block-diagonal formulation $r_0=1$.

\emph{The applications.} \Cref{app:csp}: the four lower bounds are checked for the far translate, with the exact counts of local assignments and clauses, the conflict graph and its degree bound. \Cref{app:stable}: the recursive construction fixes the finite local table, the port partition and the number of squarings before the order, and the bounds hold for every admissible numbering of the local assignments. \Cref{app:tsp}: \code{Method.chosen\_tours} states \cref{tsp-lem:local} in finite form, for formulations with the guarantees $C=\beta N$ and $S=\alpha\beta N$ on the row metrics and with $\delta=(\beta-\gamma)/M_0$, under the side conditions $\gamma\ge0$ and $\beta-\gamma\le M_0$, which follow from the other hypotheses; \code{Local.TourGap} treats $(1,2)$-metrics in which the price of every pair depends on at most $k$ coordinates. \code{Graphic.fixed\_union} fixes the host before the distance convention, the factor and the formulation, and its instance class requires bridgelessness and detours of at most eleven edges. The formal graphic proofs differ from the text only in bookkeeping. They use the six letters $s_c,t_c$ and label each cycle arc by the word $t_0t_1$ of two link letters instead of a separate cycle letter $u_0$ or $u_1$. They work with twice the cost of an order, counting each leg at both of its ends. And they bound the number of cycles of a 2-factor through its closed sets, the unions of cycles, instead of listing the cycles. An earlier separate proof, \code{GraphicBridge.exponential}, uses eight letters as in the text and proves the two graphic factors without the host restriction. \Cref{app:matroids}: the declarations in \code{HighRate} use the parameters of \cref{mat-sec:explicit}, namely $K=2^h$ nodes, $k=\lfloor K/a\rfloor$, $L=ah$, $Q=16a$, $D=L-h$ and $d=\lfloor(K-k)D/2\rfloor$, with $a=\max(2,\lfloor\log_2h\rfloor)$ for \cref{mat-thm:explicit}, as in its proof, and a fixed $a$ depending on $b$ for \cref{mat-thm:cutoff}. They hold for every enumeration of the field, every serialization and every inner code whose words agree pairwise in fewer than $h$ positions, with constants independent of these choices; Lean obtains such codes by counting, and \code{HighRate.Greedy.paper\_words} checks the deterministic construction of \cref{mat-lem:inner}. The rank bound is applied to the serialized codewords directly, as in the paragraph after \cref{mat-prop:change}, which is possible because $h\le\lfloor k/2\rfloor$ for large $N$. The independence test is the decoder of \cref{mat-sec:gmd}, with the decoder of Welch and Berlekamp from \code{LPPCP}. For two positive costs Lean takes the increment $t=\lfloor4(\alpha-1)\rfloor+1$. At factor two the checked linear formulation has $2N+1$ inequalities and serves all nonnegative weights (\code{HighRate.Family.explicit\_factor\_two}), and \cref{mat-prop:class} is \code{HighRate.class\_upper}, from the formulation with $2N+2$ inequalities of \code{FixedHost}. \Cref{mat-prop:change} is checked as \code{HighRate.alphabet\_max} and \code{HighRate.alphabet\_min}, for the margins of the table; the main theorems use the direct alternative of \cref{mat-rem:direct}. Lean also checks two simpler explicit Reed--Solomon families with weaker estimates. With $K=2^n$, $h=n+2$, $3K$ nodes in $\F_{4K}$, binary inner codes of length $64h$ and distance $24h$, $m=192hK$ and $d=m/16$, the linear bound is $\exp(m^r/8192)$ for minimum-cost bases at every fixed factor, for each fixed $0<r<1/6$. With $\F_{4K}$ as alphabet, $k=\lfloor K/h\rfloor+1$, $m=k+2K$ nodes and $d=K$, one sequence requires $\exp(N^{1/14}/16384)$ inequalities at every fixed maximization factor below two. Exact extension bounds, independence tests and greedy optimality are checked for both, and for the second family also a factor-two linear formulation for the objectives used in the lower bound. Correctness of the algorithms is formal; their running times are argued on paper.
 \end{document}